\documentclass[12pt]{article}
\pdfoutput=1
\usepackage{jheppub}
\usepackage{slashed}
\usepackage{amsmath}
\usepackage{amsfonts}
\usepackage{amssymb}
\usepackage{graphicx}
\usepackage{comment} 
\usepackage{tikz}
\usepackage{array}
\usepackage[export]{adjustbox}
\usepackage{xcolor}

\definecolor{mycyan}{RGB}{0,180,175}
\definecolor{myblue}{RGB}{0,105,215}
\definecolor{mymagenta}{RGB}{225,25,155}
\definecolor{myorange}{RGB}{235,145,10}
\definecolor{mygreen}{RGB}{35,135,40}
\definecolor{myviolet}{RGB}{110,25,145}
\definecolor{myred}{RGB}{205,40,15}

\newcommand{\bmat}{\left(\begin{array}}
\newcommand{\emat}{\end{array}\right)}

\def\yzero{\smash{\hbox{$y\kern-4pt\raise1pt\hbox{${}^\circ$}$}}}

\def\beq{\begin{equation}}
\def\eeq{\end{equation}}
\def\beqa{\begin{eqnarray}}
\def\eeqa{\end{eqnarray}}

\def\-{\hphantom{-}}
\def\ov{\overline}
\def\s2{\frac{1}{\sqrt2}}

\def\beq{\begin{equation}}
\def\eeq{\end{equation}}
\def\beqa{\begin{eqnarray}}
\def\eeqa{\end{eqnarray}}
\def\tr{{\rm tr \,}}

\def\II{\relax{\rm I\kern-.18em I}}

\def\Dsl{\,\raise.15ex\hbox{/}\mkern-13.5mu D} %this one can be subscripted
\def\aD9{{\ov{\rm D9}}}

\def\IS{{\bf {S}}}
\def\IR{{\bf {R}}}
\def\IZ{{\bf {Z}}}
\def\IQ{{\bf{Q}}}

\def\IT{{\bf {T}}}

\def\NN{{\cal {N}}}

\def\Z{{\bf {Z}}}

\def\S{{\bf {S}}}

\catcode`\@=11   
\newdimen\@rotdimen
\newbox\@rotbox  

\def\@vspec#1{\special{ps:#1}}%  passes #1 verbatim to the output
\def\@rotstart#1{\@vspec{gsave currentpoint currentpoint translate
   #1 neg exch neg exch translate}}% #1 can be any origin-fixing transformation
\def\@rotfinish{\@vspec{currentpoint grestore moveto}}% gets back in synch 
\def\@rotr#1{\@rotdimen=\ht#1\advance\@rotdimen by\dp#1%
   \hbox to\@rotdimen{\hskip\ht#1\vbox to\wd#1{\@rotstart{90 rotate}%
   \box#1\vss}\hss}\@rotfinish}
\def\@rotl#1{\@rotdimen=\ht#1\advance\@rotdimen by\dp#1%
   \hbox to\@rotdimen{\vbox to\wd#1{\vskip\wd#1\@rotstart{270 rotate}%
   \box#1\vss}\hss}\@rotfinish}%
\def\@rotu#1{\@rotdimen=\ht#1\advance\@rotdimen by\dp#1%
   \hbox to\wd#1{\hskip\wd#1\vbox to\@rotdimen{\vskip\@rotdimen
   \@rotstart{-1 dup scale}\box#1\vss}\hss}\@rotfinish}%
\def\@rotf#1{\hbox to\wd#1{\hskip\wd#1\@rotstart{-1 1 scale}%
   \box#1\hss}\@rotfinish}%
\def\rotate{\@ifnextchar[{\@rotate}{\@rotate[l]}}
\def\@rotate[#1]#2{\setbox\@rotbox=\hbox{#2}\@nameuse{@rot#1}\@rotbox}

\catcode`\@=12
\begin{document}

%----------------------------------------------------------------------%
%  numbering equations with section number
%----------------------------------------------------------------------%
\makeatletter
\@addtoreset{equation}{section}
\makeatother
\renewcommand{\theequation}{\thesection.\arabic{equation}}
%----------------------------------------------------------------------%
%  title page
%----------------------------------------------------------------------%
\pagestyle{empty}
%\vspace*{0.5in}
\rightline{IFT-UAM/CSIC-26-200 }
\rightline{ZMP-HH/26-48}
\vspace{.5cm}
\begin{center}
\Large{\bf The Art of the Interface:\\ Walls between 10d Heterotic Theories \\from Worldsheet Cobordisms
}
\\%[8mm] 
%}\\

\large{Chiara Altavista${}^1$, Roberta Angius${}^2$, Angel M. Uranga${}^1$, Chuying Wang${}^1$ \\[4mm]}
\footnotesize{${}^1$ Instituto de F\'{\i}sica Te\'orica IFT-UAM/CSIC,\\[-0.3em] 
C/ Nicol\'as Cabrera 13-15, 
Campus de Cantoblanco, 28049 Madrid, Spain}\\ 
\footnotesize{${}^2$ II. Institut f\"ur Theoretische Physik, Universit\"at Hamburg, \\ Notkestrasse 9, 22607 Hamburg, Germany}\\ 
\footnotesize{\href{mailto:chiara.altavista@estudiante.uam.es}{chiara.altavista@estudiante.uam.es}}, \href{mailto:roberta.angius@uni-hamburg.de}{roberta.angius@uni-hamburg.de}, \\
\href{mailto:angel.uranga@csic.es}{angel.uranga@csic.es},  \href{mailto:chuying.wang@ift.csic.es}{chuying.wang@ift.csic.es},

\vspace*{15mm}

\small{\bf Abstract} \\%[5mm]
\end{center}
\begin{center}
\begin{minipage}[h]{\textwidth}
\small{We study 9d walls between 10d heterotic string theories from both the worldsheet and the spacetime viewpoints. For the wall between the $E_8\times E_8$ and $Spin(32)/\Z_2$ theories, the worldsheet theories are separated by a non-invertible 1d $\Z_2$ half-gauging interface. In a dual 3d Abelian Chern-Simons description, this interface is the edge of an invertible 2d duality wall separating two anyon proliferation phases of a common parent theory. We construct dynamical worldsheet realizations of the cobordism, which evade the obstruction posed by the different TMF classes of the two theories by allowing non-compact configurations, and predict the existence of a strong coupling core region of the 9d wall. In spacetime, we study the fate of the 10d fields and heterotic branes at the 9d wall, and relate it to the junction of the three non-tachyonic heterotic theories. This yields the spectrum of heterotic branes in the $SO(16)\times SO(16)$ theory. Finally, we extend the construction to non-supersymmetric heterotic theories, building fermionization interfaces between bosonic and fermionic worldsheet CFTs, and half-gauging interfaces between $\Z_2$-related fermionic ones. For two such 10d tachyonic theories, which lie in the same TMF class, we construct an explicit worldsheet interpolation involving only compact configurations.}

\newpage

\end{minipage}
\end{center}
\newpage
%----------------------------------------------------------------------%
%  Resetting of counters
%----------------------------------------------------------------------%
\setcounter{page}{1}
\pagestyle{plain}
\renewcommand{\thefootnote}{\arabic{footnote}}
\setcounter{footnote}{0}
%----------------------------------------------------------------------%
%  Paper begins
%----------------------------------------------------------------------%

\vspace*{-1cm}

\tableofcontents

\vspace*{1cm}

%\newpage

\section{Introduction}
\label{sec:intro}

The Swampland Cobordism Conjecture \cite{McNamara:2019rup} (see \cite{Delgado:2026oec} for a recent review) implies the existence of non-trivial configurations for consistent quantum theories of gravity, such as end of the world (ETW) boundaries, or domain walls between any two such theories, including in particular the 10d string theories. An increasingly active area in exploring these configurations is their realization in terms of worldsheet interpolations\footnote{For other dynamical realizations of cobordism in a variety of settings see e.g. \cite{Buratti:2021yia,Buratti:2021fiv,Angius:2022aeq,Blumenhagen:2022mqw,Angius:2022mgh,Angius:2023xtu,Blumenhagen:2023abk,Angius:2023uqk,Angius:2024zjv,Delgado:2023uqk,Calderon-Infante:2026ymy,Makridou:2026jzy} for ETW boundaries, and \cite{Heckman:2025wqd,Anastasi:2026cus,Torres:2026vxx} for domain walls.}, by exploiting deformations and up-and-down RG flows of the 2d QFTs defining the UV of the worldsheet theories \cite{Gaiotto:2019asa}. Such worldsheet cobordisms have led to interesting new insights, in particular in the context of the 2d $(0,1)$ worldsheet theories of heterotic strings, where they are related to the incipient mathematical developments in topological modular forms (TMFs)\footnote{For details on physics applications we refer to e.g. \cite{Gaiotto:2018ypj,Gaiotto:2019asa,Gaiotto:2019gef,Tachikawa:2021mvw,Tachikawa:2021mby,Tachikawa:2023nne,Tachikawa:2023lwf,Tachikawa:2024ucm,Saxena:2024eil,Kaidi:2024cbx,Tachikawa:2026jaj,Altavista:2026aaauw}, see \cite{tachikawa-lectures} for a review.}, but the idea extends also to 2d $(1,1)$ theories. This has allowed the construction of new kinds of cobordisms involving junctions of 10d string theories \cite{Altavista:2026edv,Tachikawa:2026jaj,Altavista:2026muc}, or involving subcritical strings \cite{Altavista:2026aaauw}.

Such worldsheet interpolations describe cobordisms which admit a perturbative worldsheet description. Hence, they have difficulties to capture some of the most interesting configurations, such as domain walls between two theories with different chiral field contents. This is because the wall acts as a boundary for each side, at which the mismatched (but non-anomalous) set of chiral fields must be gapped, by some not-yet-understood symmetric mass generation mechanism, which presumably occurs at strong coupling. 

One possible way out is that the junction conditions to break enough symmetry so that the problematic chirality is lost and the obstruction disappears. A bolder alternative was explicitly explored in \cite{Anastasi:2026cus} for the domain wall of the 10d type IIA/IIB theories, as follows. The suggestion to describe this wall from a worldsheet perspective was proposed in \cite{Heckman:2025wqd}. The worldsheet of a string stretched across the wall was characterized at topological level as a 1d interface separating two regions supporting the IIA and IIB worldsheet theories. The interface is an invertible defect associated with stacking of an Arf theory on one of the sides (to implement the flip of the GSO projection). The dynamical realization of this was put forward in \cite{Anastasi:2026cus}\footnote{See \cite{Torres:2026vxx} for an alternative proposal from spacetime perspective.}, by allowing the worldsheet interpolation to pass through non-compact CFTs, in order to overcome the topological obstruction to connect the two topologically different 2d theories. In short, the 2d QFT contains a generically gapped extra 2d Majorana fermion, with varying mass which crosses zero and flips sign at the interface, so that integrating it out produces the Arf theory. The extra gapless mode at the interface makes the CFT non-compact at this point, and triggers the onset of a strongly coupled core at the location of the domain wall in spacetime. Nevertheless, the construction allowed to recover the topological properties of the 1d interface in \cite{Heckman:2025wqd}, as well as the behavior of different spacetime fields and branes of the 10d IIA/IIB theories upon crossing the wall.

In this work we continue the exploration of domain walls\footnote{A word on our naming conventions: in this work, we use the term `domain wall' or `wall' for the 9d interface separating the two different 10d theories, and reserve the term `interface' for the 1d defect separating their two 2d worldsheet theories.} between pairs of 10d string theories using this (generalized, non-compact) worldsheet bordisms. In particular, we study walls between pairs of 10d heterotic strings, with particular focus on the domain wall between the two 10d supersymmetric heterotic strings (which we denote by their even self-dual lattices, $E_8\oplus E_8$ and $D_{16}^+$). Despite the superficial similarity with the type IIA/IIB wall, the system is more complicated, as it involves a non-invertible 1d interface separating the worldsheet theories. We carry out a characterization of the 1d interface in two complementary approaches. First, from the 2d perspective, as a non-invertible $\Z_2$ half-gauging interface, which we describe in detail from the lattice Vertex Operator Algebra (VOA) and Topological Defect Line (TDL) perspectives, providing the line operators that cross the 1d interface or end on it from either side. Second, by regarding this 2d CFT as the edge theory of a 3d TQFT configuration, namely two 3d Abelian Chern-Simons (CS) theories, defined by the $E_8\oplus E_8$ and $D_{16}^+$ lattices, separated by an invertible 2d duality wall. We discuss the interplay of this 2d duality wall and the 1d interface separating the two CFTs, and clarify the appearance of non-invertibility in the latter. A key tool is the realization of the two 3d CS theories as arising from an underlying 3d $D_8\oplus D_8$ CS theory via two different anyon condensation/proliferation transitions.

We subsequently provide a dynamical model describing a worldsheet interpolation between the two theories. In the 3d bulk perspective, the interface is described as a continuous change in the pattern of proliferating anyons, as described using 
the recently developed effective transition theories \cite{Cheng:2026qax,Schafer-Nameki:2026hgx,Cheng:2026dxn}. This is then translated to a 2d version, as a pattern of potentials pinning the 2d bosons parameterizing the VOA lattice. In any description the interface arises as the region where the extra degrees of freedom become gapless, in analogy with the IIA/IIB interface.

We carry out a spacetime discussion of the domain wall, and describe the behavior of the different 10d fields as they reach it. We also describe that the different non-supersymmetric heterotic branes \cite{Kaidi:2023tqo,Kaidi:2024cbx} of the two 10d heterotic theories cannot cross the domain wall and hence end on it. We study the interplay of this domain wall configuration with the junction of the three 10d non-tachyonic heterotics \cite{Altavista:2026edv,Tachikawa:2026jaj}, which may be regarded as the domain wall configuration with an extra 10d $SO(16)\times SO(16)$ branch attached (considered either non-compact or capped off by an ETW boundary). This picture allows us to extract the existence of non-trivially charged heterotic 0-, 4-, 6- and 7-branes in the latter theory (see \cite{Altavista:2026aaauw} for related work).

Finally, we emphasize that these tools allow to explore the much more general zoo of domain wall configurations between 10d supersymmetric and non-supersymmetric heterotics, or pairs of the latter, as interfaces of the corresponding left-moving bosonic and fermionic CFTs, in the sense of \cite{BoyleSmith:2023xkd}. This is done by the introduction of fermionization interfaces between bosonic and fermionic CFTs, as well as $\Z_2$ gauging interfaces relating different fermionic CFTs. We provide an explicit discussion of the corresponding 1d interfaces using the 2d CFT perspective, and indicate some aspects of the 3d and spacetime viewpoints. In addition, we show that there exist worldsheet cobordisms interpolating between pairs of tachyonic heterotic theories, involving exclusively compact configurations, which is allowed in this case because both theories are in the same topological sector, i.e. the same (trivial) TMF class. We build these explicit worlsheet cobordisms for 10d tachyonic theories whose worldsheet CFTs are related by a $\Z_2$ gauging, in terms of a capped off version of the junctions of 10d tachyonic heterotics in \cite{Altavista:2026aaauw}. These constructions provide explicit dynamical models of the corresponding 1d $\Z_2$-gauging interface between the two worldsheet theories.

The paper is organized as follows. In Section \ref{sec:heterotic-review} we review the construction of the 10d heterotics from different viewpoints, including the 2d introductory and VOA perspectives (sections \ref{sec:heterotic-review-textbook} and \ref{sec:heterotic-review-voa}) and the 3d Abelian CS view (section \ref{sec:heterotic-review-textbook-cs}). In Section \ref{sec:interface-topological-algebraic} we discuss the 1d interface between the worldsheet theories of the two supersymmetric heterotics from the topological and algebraic viewpoint, in the 2d CFT view (section \ref{sec:interface-topoalg-voa}) and the 3d CS perspective (section \ref{sec:interface-topoalg-cs}). In Section \ref{sec:interface-dynamics} we study dynamical realizations, including the description using 3d anyon proliferation transitions in section \ref{sec:interface-dynamics-cs}, and its 2d edge theory realization in section \ref{sec:interface-dynamics-bosons}. In Section \ref{sec:spacetime} we turn to the spacetime view of the 9d wall, and the crossing (or not) of 10d fields (section \ref{sec:spacetime-10dfields}) and branes, including the non-supersymmetric heterotic branes (section \ref{sec:spacetime-branes}). In Section \ref{sec:junction} we explain the interplay of the domain wall with the junction of the three 10d non-tachyonic heterotics (section \ref{sec:so16so16-branch-wall}), and with the ETW boundary of the 10d $SO(16)\times SO(16)$ heterotic (section \ref{sec:so16so16-branch-etw}). In Section \ref{sec:interface_non-susy} we start the exploration of domain walls involving one or two 10d non-supersymmetric heterotic theories, in terms of the 1d interfaces between their 2d worldsheet theories. In section \ref{sec:fermionization-interface} we describe the 1d interface between a bosonic CFT and any of its fermionizations, and in section \ref{sec:interface-two-fermionic} we describe $\Z_2$-gauging interfaces between two fermionic theories. In section \ref{sec:walls-trivial-tmf} we construct explicit compact worldsheet cobordisms between $\Z_2$-related fermionic CFTs with decoupled fermions, which describe cobordisms between two different 10d tachyonic theories, with no strongly coupled core. We offer some final remarks in Section \ref{sec:conclusions}. In order to make this work self-contained, we include Appendix \ref{app:cs} on 3d CS theories and their interplay with 2d CFTs, in Appendix \ref{app:boson-pinning} we discuss a model for the 1d interface using localized boson-pinning potentials, and Appendix \ref{app:junctions} reviews the construction of junctions of 10d heterotic theories and TMF classes.

\section{The 10d heterotics from different perspectives}
\label{sec:heterotic-review}

In this Section we overview the 10d supersymmetric heterotic string theories from different perspectives, useful for their discussion in this work, with special focus on the two 10d supersymmetric heterotics.

\subsection{The 2d view: first contact}
\label{sec:heterotic-review-textbook}

The heterotic string theories in the light-cone gauge are described by a 2d $(0,1)$ theory with 8 bosons $X^i$ and 8 right-moving fermions ${\tilde \psi}^i$,  and, in the fermionic formulation, 32 current algebra fermions $\lambda_a$, $a=1,\ldots, 32$. There is a sum over the overall (left plus right) spin structure, i.e. a $\IZ_2$ gauge symmetry generated by $(-1)^{F+\tilde F}$, with $F$, ${\tilde F}$ being the left- and right-moving worldsheet fermions numbers. The different 10d heterotics are organized according to the consistent left-moving sectors, i.e. $c_L=16$ chiral CFTs. 

In the free fermion formulation, they can be characterized by the possible additional $\IZ_2$ gauge symmetries acting on this left-moving CFT. The supersymmetric theories involve gauging a $\IZ_2=\langle (-1)^{F}\rangle$ symmetry. This sum over the left-moving spin structure makes the CFT independent of it, so it is a bosonic CFT in the sense of \cite{BoyleSmith:2023xkd}. The $Spin(32)/\Z_2$ and $E_8\times E_8$ are distinguished because the latter has an additional gauge $\Z_2$ generated by an element $g$ flipping a set of 16 fermions. Hence, denoting these bosonic theories by $B$ and $B'$ respectively,  the latter is a $\IZ_2$ orbifold of the former $B'=B/\langle g\rangle$. Denoting by $\langle \tilde g\rangle$ the dual (or quantum) symmetry, with $\tilde g$ acting as $-1$ on the spinors in the decomposition $E_8\to SO(16)$, we conversely have $B=B'/\langle \tilde g\rangle$.

These CFT have a bosonized lattice description, in terms of the two different even and self-dual lattices in 16 dimensions\footnote{We use additive notation for lattices and algebras, and multiplicative for groups and current algebras.}, $E_8\oplus E_8$ or $D_{16}^+$. For convenience, we introduce the $D_n$ root lattice 
\beqa
D_n =\{ (v_1,\ldots,v_n)\in \IZ^n\,|\, \sum_i v_i=0\, {\rm mod}\, 2\},
\eeqa
and the spinor, conjugate spinor and vector representation weights
\beqa
s_n=\frac 12 (1,1,\ldots, 1) \quad ,\quad c_n=\frac 12 (1,-1,\ldots, -1)\quad ,\quad v_n=s_n+c_n=(1,0\ldots,0).\quad
\label{dn-weights}
\eeqa
Using them for $D_8$, the $E_8\oplus E_8$ lattice is
\beqa
E_8\oplus E_8&=& (D_8\oplus D_8)\cup (\, (D_8\oplus D_8)+(s_8,0)\,) \nonumber \\
& & \cup \, (\, (D_8\oplus D_8)+(0,s_8)\, )\cup (\, (D_8\oplus D_8)+ (s_8,s_8)\,).
\label{decomp-e8e8-d8d8}
\eeqa
The $Spin (32)/\IZ_2$ theory is associated to the lattice $D_{16}^+$, 
\beqa
D_{16}^+=D_{16}\cup (D_{16}+s_{16}),
\label{decomp-d16}
\eeqa
(so the $+$ in $D_{16}^+$ indicates the inclusion of the spinor weight). For future use, this can also decomposed in terms of an underlying $D_8\oplus D_8$ as
\beqa
D_{16}^+&=&(D_8\oplus D_8)\cup (\, (D_8\oplus D_8)+(v_8,v_8)\,)\nonumber\\
&& \cup \,(\, (D_8\oplus D_8)+(s_8,s_8)\,)\cup (\, (D_8\oplus D_8)+(c_8,c_8)\,).
\label{decomp-d16-d8d8}
\eeqa
For the non-supersymmetric heterotics, the left-moving CFT has no sum over its overall spin structure, so it is a fermionic CFT in the sense of \cite{BoyleSmith:2023xkd}. They can be constructed in the free fermion description in terms of $\Z_2$ gauged symmetries \cite{Polchinski:1998rr}. There are six 10d tachyonic heterotics, obtained by gauging a $(\IZ_2)^r$, with $r=0,\ldots, 5$, with generators $\omega_r$ such that they, and all the products they generate, flip different sets of 16 fermions. They always include a sector of fermions invariant under all symmetries, hence decoupled from the rest of the CFT. In the full theory their spin structures are only correlated with the right-moving one, and they lead to spacetime tachyons. We denote these CFTs by their current algebra and the number of decoupled fermions, similar to the notation in \cite{BoyleSmith:2023xkd}. The theories for $r=0,\ldots, 5$ correspond\footnote{All current algebras are level 1, except for $(E_8)_2$ whose level 2 is explicitly indicated as a subindex. Also note that the full theories contains additional characters beyond that associated to the root lattice (additional modules beyond the vacuum one, in vertex operator algebra (VOA) terms) to achieve modular invariance, as indicated by an overline over the current algebra. This is essentially analogous to the inclusion of the spinor weight in $ D_{16}^+\equiv{\overline{D_{16}}}$.} to $32\psi$, $E_8\times 16\psi$, ${\overline{D_{12}}}\times 8\psi$, ${\overline{(E_7)^2}}\times 4\psi$, ${\overline{A_{15}}}\times 2\psi$, ${\overline{(E_8)_2}}\times\psi$, where $\psi$ indicates the decoupled fermions, with multiplicity indicated by its prefactor. In addition, there is the 10d non-supersymmetric non-tachyonic $SO(16)\times SO(16)$ theory, which can be obtained using a discrete torsion variant of the gaugings used for the $E_8\times E_8$, and whose CFT is denoted by ${\overline{(D_8)^2}}$. 

The construction (and classification) of these fermionic CFTs described in \cite{BoyleSmith:2023xkd} was carried out by fermionization. Namely, starting with a bosonic theory $B$ with a non-anomalous $\IZ_2=\langle h\rangle$ symmetry with generator $h$, one can define a fermionic CFT $F(B,\langle h\rangle)$ by using the $\Z_2$ holonomies on the worldsheet Riemann surface to define an effective spin structure, on which the amplitude of the new theory $F$ depends. The relation between the two theories is
\beqa
F=(B\times q)/\IZ_2\quad ,\quad B=F/(-1)^F,
\eeqa
where $q$ is a spin invertible CFT, and $F$ is the fermion number as defined by  the corresponding fermionization.

Using the notation in \cite{BoyleSmith:2023xkd} for the $\Z_2$ symmetries of the bosonic CFTs, we have
\beqa
& 32\psi =F(D_{16}^+,\langle 0\rangle_1) & \quad E_8\times 16\psi =F((E_8)^2,\langle a_2\rangle) \nonumber \\
& {\overline{D_{12}}}\times 8\psi =F(D_{16}^+,\langle 4\rangle) & \quad {\overline{(E_7)^2}}\times 4\psi =F((E_8)^2,\langle b_1b_2\rangle) \nonumber \\
& {\overline{A_{15}}}\times 2\psi =F(D_{16}^+,\langle 0,16\rangle_0) & \quad {\overline{(E_8)_2}}\times \psi =F((E_8)^2,\langle \sigma\rangle) \nonumber \\
& {\overline{(D_8)^2}}\times {\rm Arf} =F(D_{16}^+,\langle 8\rangle) & \quad {\overline{(D_8)^2}} =F((E_8)^2,\langle a_1a_2\rangle)\quad, 
\eeqa
where Arf is the spin invertible $\IZ_2$ topological QFT $(-1)^{\rm Arf}$, where the Arf invariant in the exponent is the mod 2 number of fermion zero modes for a given spin structure (see e.g. \cite{Karch:2019lnn} for details).

The fermionic CFTs admit a bosonized lattice description, in terms of odd unimodular lattices $\Lambda$. This implies that the elements $v\in\Lambda$ have a $\IZ_2$-grading, depending on the parity of $v^2$, which allows to correlate them with the right-moving sector in a spin structure dependent way. We leave the detailed structure of these theories for the examples where they are needed.

\subsection{The 2d Vertex Operator Algebra (VOA) view}
\label{sec:heterotic-review-voa}

The left-moving sector of the supersymmetric heterotic string admits a natural and mathematically precise formulation in terms of vertex operator algebras (VOAs), see e.g. \cite{Dolan:1994st,Kac:1996wd,Frenkel:1998} for more detailed overviews. This perspective nicely packages the information of the chiral CFT and of the gauge symmetries that distinguish the two heterotic theories.

In general, a vertex operator algebra $(V,Y,\mathbf{1},\omega)$ consists of a graded vector space
\beqa
V = \bigoplus_{n \geq 0} V_n\, ,
\eeqa
equipped with a map $Y(\cdot,z): \, V \, \mapsto \, End \left( V \right) \left[[ z, z^{-1} \right]]$, a distinguished vacuum vector $\mathbf{1} \in V_0$, and a conformal vector $\omega \in V_2$. In the present context, $V$ is identified with the space of left-moving states, the grading corresponds to the eigenvalues of $L_0$, and the map $Y(v,z) = \sum_{n \in \Z} v_n z^{-n-h_v}$ associates each state $v \in V$ of conformal weight $h_v$ with the mode expansion of the corresponding vertex operator. The conformal vector $\omega$ is mapped to the stress-energy tensor $T(z)= \sum_{n \in \Z} L_n z^{-n-2}$ whose modes furnish a representation of the Virasoro algebra on $V$.

The chiral and the anti-chiral algebra of a generic 2d CFT admit a description in terms of a chiral and anti-chiral VOA, respectively. The Hilbert space of the theory decomposes in the standard way into sectors labelled by the primary states of the theory. Each of these sectors provides a representation of the (anti-)chiral algebra, that in the language of the corresponding VOA is called $V$-module. If these modules, i.e. representations of $V$, contain no proper non-trivial submodules, they are called irreducible. The VOA $V$ itself is naturally a $V$-module called the vacuum module. If the vacuum module is irreducible, $V$ is said to be simple. In rational VOAs every module decomposes as a finite direct sum of irreducible modules.

In this work, we will focus on chiral lattice VOAs, or orbifolds thereof. A lattice VOA $V_\Lambda$ corresponds to a chiral CFT of $r$ compact free bosons $\phi^a$ (hence $c=r$), whose allowed momenta take values in a (positive-definite) lattice $\Lambda \subset \IR^r$. The theory contains the $r$ commuting $U(1)$ currents $j^a=i \partial \phi^a$, as well as the vertex operators $\mathcal{V}_{\alpha} (z)= : e^{i \alpha \cdot \phi}$, of conformal weight $h_{\alpha}= \frac{\alpha^2}{2}$, for each $\alpha \in \Lambda$. If the lattice is even, i.e. $\alpha^2 \in 2 \Z$ for all $\alpha\in\Lambda$, then $h_{\alpha} \in \Z$, and $V_\Lambda$ is an ordinary bosonic VOA. For more general lattices, the same construction naturally gives a vertex operator superalgebra, with a $\Z_2$-grading associated to the parity of $\alpha^2$ for $\alpha\in\Lambda$. Lattice VOAs are rational and the irreducible modules are classified by the elements of the discriminant group $\Lambda^{\ast} /\Lambda$, where $\Lambda^{\ast}$ is the dual lattice. If $\Lambda$ is even and unimodular, then $V_\Lambda$ is self-dual (or holomorphic, in the VOA sense), and it has a unique irreducible module, namely itself. 

The left-moving internal sector of 10d heterotic string theory, with central charge $c_L=16$, admits a consistent description in terms of a lattice VOA associated with an even unimodular lattice of rank $16$. Up to isomorphism, there are only two such lattices, $E_8\oplus E_8$ and $D_{16}^+$, corresponding to the two supersymmetric heterotics. If one also allows odd lattices, the same framework can be extended to include the internal left-moving sectors of non-supersymmetric heterotics. As shown in \cite{BoyleSmith:2023xkd} and discussed in the previous section, their classification coincides with the classification of chiral fermionic CFTs with $c_L=16$ (except for the 10d $(E_8)_2$ theory, which arises in the lattice formulation only after  orbifolding). A crucial point for our analysis is that these theories are connected to one another through a web of orbifolding and bosonization/fermionization operations. 

\subsection{The 3d Abelian Chern-Simons view}
\label{sec:heterotic-review-textbook-cs}

An alternative and conceptually powerful description of the left-moving sector of the heterotic string is provided by 3d Abelian Chern-Simons (CS) theory, see Appendix \ref{app:cs} for details. This approach realizes the 2d chiral worldsheet CFT as the edge theory of a 3d topological quantum field theory (TQFT) \cite{Witten:1988hf}. Let $M_3$ be a 3-manifold with boundary $\partial M_3 = \Sigma_2$, where $\Sigma_2$ is identified with the string worldsheet. We consider a $U(1)^{N}$ CS theory with action
\[
S_{\mathrm{CS}} = \frac{1}{4\pi} \int_{M_3} K_{IJ} \, A^I \wedge dA^J,
\]
where $A^I$ are Abelian gauge fields and $K_{IJ}$ is a symmetric, nondegenerate matrix, which defines a lattice $\Lambda\subset \IR^N$ (by choosing its columns as lattice generators). We will focus on the case of even lattices, which produce 2d bosonic CFTs (which, if also unimodular, yield the left-moving sector of the 10d supersymmetric heterotics). The general case corresponds to spin CS theories \cite{Belov:2005ze}, associated to 2d fermionic CFTs (if also unimodular, the left-moving sector of the 10d non-supersymmetric heterotics). 

The matrix $K$ defines a presentation of the CS theory particularly suitable to describe the boundary degrees of freedom. Concretely, the boundary theory is given the lattice CFT associated to $\Lambda$, and hence with the VOA $V_\Lambda$ introduced in the previous section, as follows. The 3d bulk theory is topological, but it supports Wilson line operators
\beqa
W_\alpha(\gamma) = \exp\left(i \oint_\gamma \alpha_I A^I \right),\qquad
\alpha\in\Lambda^*,
\eeqa
For a positive-definite $\Lambda$, a Wilson line ending on the boundary $\partial M_3=\Sigma_2$ creates a vertex operator of the chiral boundary theory,
\beqa
W_\alpha \;\longrightarrow\; {\cal V}_\alpha(z) = {:}e^{i\alpha\cdot X(z)}{:}\, ,
\qquad h_\alpha=\tfrac12\alpha^2\, .
\eeqa
For $\alpha\in\Lambda$, the line $W_\alpha$ is trivial in the bulk, and ${\cal V}_\alpha$ is a genuine local operator of the boundary. These operators, together with the currents $i\partial X$, generate the lattice VOA $V_\Lambda$. For $\alpha\in\Lambda^*\setminus\Lambda$, $V_\alpha$ is not a genuine local operator but the endpoint of a non-trivial bulk line. It generates the module $V_{\Lambda+\alpha}$, which depends only on the class $[\alpha]\in\Lambda^*/\Lambda$. The non-trivial anyons of the bulk are thus in one-to-one correspondence with the non-trivial irreducible modules of $\mathcal V_\Lambda$.

The Hilbert space of the CS theory on a spatial slice with boundary can be identified with the space of conformal blocks of the associated chiral algebra \cite{Witten:1988hf}, morally the theta functions of the lattice $\Lambda$, and its modular properties are governed by the quadratic form defined by $K$. In the heterotic case the bosonic CFT describing the left-moving sector of the 10d supersymmetric heterotics are associated the 3d Abelian CS theories of the even and self-dual lattices $E_8\oplus E_8$ or $D_{16}^+$. The unimodular nature of the lattices, $\Lambda^*/\Lambda=1$, implies that the CS theory has no non-trivial anyons, as explained in Appendix \ref{app:cs}. For the 10d non-supersymmetric heterotics, the left-moving fermionic CFT sectors are associated to 3d spin Abelian CS theories of odd unimodular lattices. Again, the absence of non-trivial anyons is directly linked to the modular invariance of the full theory. Despite the fact of the seemingly trivial structure of the resulting theories, these CS will provide a useful tool in the analysis of interfaces between different 2d theories.

\section{The interface between the two supersymmetric heterotics: Topological and algebraic view}
\label{sec:interface-topological-algebraic}

In this section we start considering the description of the 9d domain wall between the two 10d supersymmetric heterotics as a 1d interface in the worldsheet of a string stretched across the spacetime domain wall, in the spirit of \cite{Heckman:2025wqd,Anastasi:2026cus} for the IIA/IIB domain wall (see \cite{Altavista:2026edv,Tachikawa:2026jaj, Altavista:2026aaauw} for a similar strategy for junctions of 10d string theories). In this section we focus on topological and algebraic aspects, leaving the discussion of dynamical realizations for Section \ref{sec:interface-dynamics}. We use different viewpoints, in particular the 2d perspective and the 3d CS viewpoint.

A standard tool which we use in our discussion is the folding trick, in which an interface between two theories, $T_1$ and $T_2$, can be folded to turn it into a boundary of the combined theory $T_1\otimes {\overline T}_2$, where the overline indicates the spacetime parity flip. We will implicitly use this picture, in both the 3d and 2d pictures, to exploit results on boundary conditions in the literature to the corresponding ones for interfaces.

\subsection{The 2d view}
\label{sec:interface-topoalg-voa}

Let us start by describing the 1d interface interpolating between the 2d worldsheet theories underlying the two supersymmetric heterotic string theories. In both cases, the matter sector of the worldsheet theory can be formulated as the tensor product of two sectors,
\begin{equation}
    \mathcal{T}_{Het} = \mathcal{T}_{10d} \otimes \mathcal{T}_{int}\, ,
\end{equation}
where $\mathcal{T}_{10d}$ is the $\mathcal{N}=(0,1)$ supersymmetric sigma model describing the 10d non-compact spacetime, which contributes $(c_L,c_R)=(10,15)$ to the central charges, while $\mathcal{T}_{int}$ is the internal sector, described by a purely left-moving bosonic CFT with central charges $(c_L,c_R)=(16,0)$. The two supersymmetric heterotic theories share the same 10d sector and differ only in their internal CFT $\mathcal{T}_{int}$. Hence, without loss of generality, we can restrict our analysis to the latter and construct an interface interpolating between the two chiral CFTs. The full worldsheet interface is then obtained by extending its action trivially to the remaining degrees of freedom. 

As discussed in the previous sections, the two internal CFTs, $V^{D^+_{16}}$ and $V^{E_8 \oplus E_8}$, underlying the 
$Spin(32)/\Z_2$ and $E_8 \times E_8$ heterotic string theories, are described by the lattice VOAs  associated with the even unimodular lattices $D^+_{16}$ and $E_8 \oplus E_8$, introduced in \eqref{decomp-d16} and \eqref{decomp-e8e8-d8d8}, respectively.

The key observation for constructing an interface between the two theories is that they are related by a $\Z_2$ orbifold 
construction: gauging a suitable $\Z_2$ symmetry of $V^{D_{16}^+}$ yields $V^{E_8 \oplus E_8}$, and vice versa. Let us first consider the gauging from $V^{D_{16}^+}$ to $V^{E_8 \oplus E_8}$, namely
\begin{equation}
    V^{D_{16}^+}/\Z_2 \simeq V^{E_8 \oplus E_8} \, .
\end{equation}
The $\Z_2$ symmetry implementing this transition is generated by the element denoted by $\langle 8 \rangle$ in the classification\footnote{Note that the same symmetry $\langle 8 \rangle$ is used in \cite{BoyleSmith:2023xkd} for a different purpose, namely defining a fermionization of the bosonic theory $D_{16}^+$, while here it is used to orbifold it to get another bosonic theory, the $E_8\oplus E_8$.} of \cite{BoyleSmith:2023xkd}. This symmetry acts trivially of the Cartan currents and by multiplication by a $U(1)$ phase $e^{2 \pi i x_{\langle 8 \rangle} \cdot k}$, defined in terms of the shift vector
\begin{equation}
    x_{\langle 8 \rangle} \, = \, \frac{1}{2} \left( 1,1,1,1,1,1,1,1,0,0,0,0,0,0,0,0 \right) \, ,
\end{equation}
on the vertex operators of the theory:
\begin{equation}
    \mathcal{V}_k \, \, \, \longmapsto \, \, \, e^{2 \pi i x_{\langle 8 \rangle} \cdot k} \mathcal{V}_k \quad , \quad k \, \in \, D^+_{16} \, . 
    \label{e:<8>_action_VOs}
\end{equation}
The symmetry $\langle 8 \rangle$ preserves a subalgebra\footnote{In this and other sections in which we wish to emphasize the distinction between the group and the algebra, we use upper and lowercases for them, respectively.} of $so(32)_1$ isomorphic to
\begin{equation}
    so(16)_1 \, \oplus \, so(16)'_1.
\end{equation}
It is convenient to decompose the spectrum of $V^{D^+_{16}}$ and that of its $\langle 8 \rangle$-twisted sector into irreducible representations of the preserved subalgebra, and to use \eqref{e:<8>_action_VOs} to determine the eigenvalue of $\langle 8 \rangle$ on each of the modules appearing in these decompositions. The results are summarized in Table \ref{tab:VD+16/Z2} (from here on we leave implicit the module subindex $8$ in (\ref{decomp-e8e8-d8d8}), (\ref{decomp-d16-d8d8}))
\begin{table}[h!]
    \centering
    \begin{tabular}{|c|c|c|}
    \multicolumn{3}{c}{\textbf{Theory $V^{D^+_{16}}$}} \\
\hline
       $\langle 8 \rangle$  & $so(16)_1 \oplus so(16)'_1$ & Lattice \\
       \hline
        + & $(0,0) \oplus (s,s)$  & $\left( D_8 \oplus D_8 \right) \cup \left[\, \left( D_8 +s \right) \oplus \left( D_8 +s \right)\,\right]$ \\
        \hline
        - & $(v,v) \oplus (c,c)$ & $\left[\,\left( D_8 +v \right) \oplus \left(D_8+v \right)\,\right] \cup \left[\,\left( D_8 +c \right) \oplus \left( D_8 +c \right)\,\right]$ \\
        \hline
    \end{tabular}

        \begin{tabular}{|c|c|c|}
    \multicolumn{3}{c}{\textbf{$\langle 8 \rangle$-twisted}} \\
\hline
       $\langle 8 \rangle$  & $so(16)_1 \oplus so(16)'_1$ & Lattice \\
       \hline
        + & $(s,0) \oplus (0,s)$  & $ \left[\,D_8 \oplus \left( D_8 +s\right)\,\right] \cup \left[\,\left( D_8 +s \right) \oplus  D_8 \,\right]$ \\
        \hline
        - & $(c,v) \oplus (v,c)$ & $\left[\,\left( D_8 +c \right) \oplus \left(D_8+v \right)\,\right] \cup \left[\,\left( D_8 +v \right) \oplus \left( D_8 +c \right)\,\right]$ \\
        \hline
    \end{tabular}
    \caption{Decomposition of the untwisted and $\langle 8 \rangle$-twisted spectra of $V^{D^+_{16}}$ into irreducible modules of the $\Z_2$-preserved subalgebra $so(16)_1 \oplus so(16)'_1$, together with their eigenvalues under $\langle 8 \rangle$ and the corresponding lattice cosets.}
    \label{tab:VD+16/Z2}
\end{table}

By implementing the orbifold projection in both the untwisted and twisted sectors, the surviving modules are
\begin{equation}
    V^{D^+_{16}}/ \Z_2 \, = \, \underbrace{(0,0) \, \oplus \, (s,s)}_{Untwisted} \, \oplus \, \underbrace{(0,s)\, \oplus \, (s,0)}_{Twisted} \, . 
\end{equation}
The weight-one states in the surviving twisted modules extend the $so(16)_1 \oplus so(16)'_1$ current algebra to $e_{8,1} \oplus e'_{8,1}$. The resulting orbifold theory thus reproduces the full spectrum of $V^{E_8 \oplus E_8}$, and we obtain
\begin{equation}
    V^{D^+_{16}}/ \Z_2 \, \simeq \, V^{E_8 \oplus E_8} \, . 
\end{equation}

\begin{figure}[h!]
    \centering
    \includegraphics[width=0.7\linewidth]{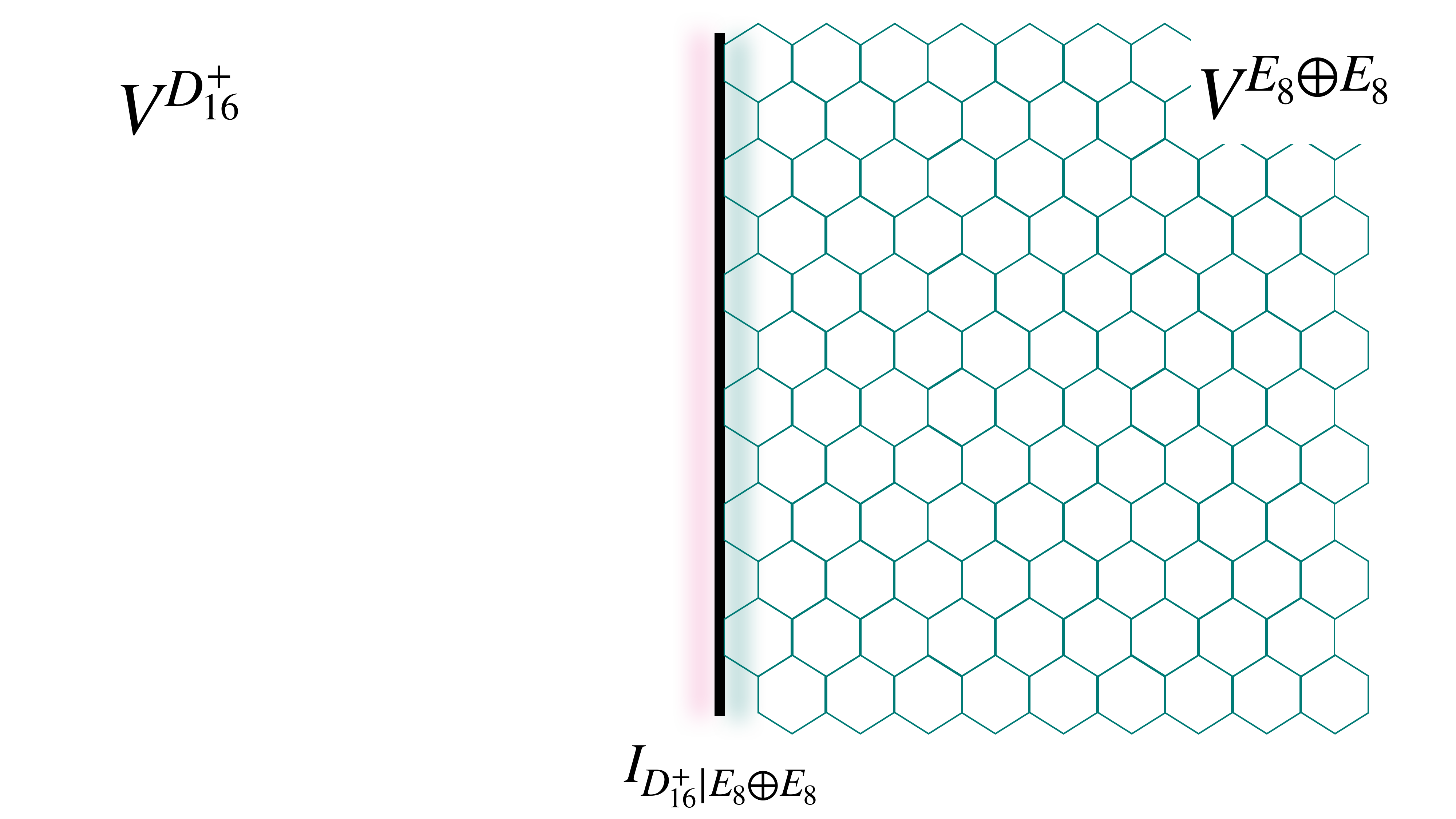}
    \caption{Topological gauging interface obtained by half-space gauging using the algebra object $A= \mathcal{L}_e + \mathcal{L}_{\langle 8 \rangle}$.}
    \label{fig:half_gauging}
\end{figure}

The fact that the two theories are related by gauging a non-anomalous $\Z_2$ symmetry implies the existence of a topological interface $\mathcal{I}_{V^{D^+_{16}} \vert V^{E_8 \oplus E_8}}$ interpolating between them. Such an interface can be understood as the boundary condition separating the theory $V^{D^+_{16}}$, defined on the left half of the 2d worldsheet, from the theory $V^{E_8 \oplus E_8}$, defined on the right half, as represented in Figure \ref{fig:half_gauging}. The construction of this interface thus amounts to gauging the $\Z_2$ symmetry of $V^{D^+_{16}}$ on only one half of the worldsheet. This half-space gauging procedure admits a particularly transparent description in terms of topological defect lines (TDLs). In the modern language of symmetries, the $\Z_2$ symmetry of $V^{D^+_{16}}$ is encoded in the existence of two topological defect lines, $\mathcal{L}_e$ and $\mathcal{L}_{\langle 8 \rangle}$, associated with the identity and the symmetry generator $\langle 8 \rangle$, respectively. These lines implement the corresponding symmetry transformations on local operators of the theory as they are moved across them. Gauging the symmetry on one half of the worldsheet corresponds to filling this region with a sufficiently fine network of topological defect lines supporting the algebra object
\begin{equation}
    A \, = \, \mathcal{L}_e \oplus \mathcal{L}_{\langle 8 \rangle} \, ,
\end{equation}
given by the direct sum of the two symmetry lines, with junctions implementing their fusion rules. To understand why this procedure implements the gauging, it is convenient to think of the construction of the network in two steps. In the first step, we consider a network of topological defect lines $\mathcal{L}_g$, with $g \in \Z_2$, whose labels satisfy the appropriate group multiplication rules at each junction. The insertion of such a network into the correlation functions of the original theory can be interpreted as coupling the theory to a flat background gauge field for the $\Z_2$ symmetry. In the second step, we sum over all admissible configurations of the network. This is achieved by choosing a sufficiently fine tessellation of the worldsheet and inserting the direct sum of the two symmetry lines along each edge. Performing this sum amounts to promoting the background gauge field to a dynamical one. When this procedure is restricted to one half of the worldsheet, the boundary of the resulting network defines the topological interface between the original theory and its orbifold. 
The topological boundary conditions at the interface are dictated by the requirement that the defect $A$, inserted on the right side, can terminate on it.

Notice that here we are allowing for the existence of multiple topological interfaces interpolating between the two theories $V^{D^+_{16}}$ and $V^{D^+_{16}}/\Z_2 \cong V^{E_8 \oplus E_8}$. Indeed, starting from a given interface, further interfaces can be obtained by fusing it with TDLs of $V^{D^+_{16}}$ from the left and decomposing the resulting objects into simple ones. 
Let us denote the simple interfaces in such a family by $\mathcal{I}^a_{D^+_{16} \vert E_8 \oplus E_8}$, labelled by the index $a$. The fusion of the TDLs with the interfaces is encoded in the topological three-point junction operators
\begin{equation}
    w \, \in \, \operatorname{Hom}_{\mathcal{M}}
    \left( \mathcal{L} \otimes \mathcal{I}^a ,
    \mathcal{I}^b \right) \, ,
\end{equation}
where $\mathcal{M}$ is the category whose simple objects are the interfaces $\mathcal{I}^a$. Introducing the fusion category $\mathcal{C}$ of symmetries of $V^{D^+_{16}}$, the category $\mathcal{M}$, equipped with the left action of the TDLs in $\mathcal{C}$ and the corresponding topological junction data, defines a left $\mathcal{C}$-module category.

Similarly, denoting by $\mathcal{C}'$ the fusion category of symmetries of $V^{E_8 \oplus E_8}$, we can also fuse the interfaces with TDLs in $\mathcal{C}'$ from the right. The compatibility of the left and right actions endows $\mathcal{M}$ with the structure of a $(\mathcal{C},\mathcal{C}')$-bimodule category. The category $\mathcal{C}$ must necessarily contain the two lines $\mathcal{L}_e$ and $\mathcal{L}_{\langle 8 \rangle}$. Then, the minimal choice for $\mathcal{C}$ is $\mathcal{C}=\mathrm{Vec}_{\Z_2^{\langle 8 \rangle}}$, whose only simple objects are these two symmetry lines. On the other hand, the symmetry category $\mathcal{C}'$ need not coincide with the full category of symmetries of $V^{E_8 \oplus E_8}$, but is rather the dual category of $\mathcal{C}$. In particular, it describes the TDLs of $V^{E_8 \oplus E_8}$ that can be constructed from the objects of $\mathcal{C}$ through the gauging procedure. More precisely, $\mathcal{C}'$ is the category of $A$-$A$ bimodules in $\mathcal{C}$, whose objects are equipped with compatible left and right $A$-module structures. At the level of defect networks, these structures encode the consistent termination of a mesh of $A$ lines on both sides of the defect.

In the simplest case, in which  $\mathcal{C}=\mathrm{Vec}_{\Z_2^{\langle 8 \rangle}}$, we have
\begin{equation}
    \mathcal{C}' \simeq \mathrm{Rep}(\Z_2)
    \simeq \mathrm{Vec}_{\Z_2^Q} \, ,
\end{equation}
where $\Z_2^Q$ denotes the quantum symmetry emerging from the gauging procedure. In the classification of \cite{BoyleSmith:2023xkd}, this symmetry is generated by an element belonging to the conjugacy class $[\langle a_1a_2\rangle]$. In this case, the module category $\mathcal{M}$ contains a single simple interface $\mathcal{I}_{V^{D^+_{16}} \vert V^{E_8 \oplus E_8}}$, since fusing it with the non-trivial symmetry lines of $\mathcal{C}$ and $\mathcal{C}'$ from the left and right, respectively, yields an isomorphic interface.

We may, however, enlarge the category $\mathcal{C}$ by including further symmetry lines. For instance, we may consider $\mathcal{C}=\mathrm{Vec}_{G}^{\nu}$, where
\begin{equation}
    G = \left\langle 
    \langle 0 \rangle_1, \langle 4 \rangle, 
    \langle 8 \rangle, \langle 0,16 \rangle_0
    \right\rangle \simeq \Z_2^4,
\end{equation}
is the group generated by the four representatives of non-anomalous $\Z_2$ symmetries of $V^{D^+_{16}}$, identified in \cite{BoyleSmith:2023xkd}, and $\nu$ encodes its anomaly structure. The corresponding dual category can be written as $\mathcal{C}' \simeq \mathrm{Vec}_{\hat{G}}^{\nu'}$, where $\hat{G}$ is the central extension
\begin{equation}
    1 \longrightarrow \Z_2^Q
    \longrightarrow \hat{G}
    \longrightarrow 
    G/\Z_2^{\langle 8 \rangle}
    \longrightarrow 1 \, .
\end{equation}
The structure of this extension, as well as the anomaly $\nu'$ of the resulting symmetry group, is determined by the anomaly structure of the original symmetry group $G$. In this case, the module category $\mathcal{M}$ contains eight inequivalent simple interfaces obtained by fusing the elementary interface $\mathcal{I}_{V^{D^+_{16}} \vert V^{E_8 \oplus E_8}}$ with the non trivial lines in $\mathcal{C}$ from the left:
\begingroup
\allowdisplaybreaks[4]
\begin{align}
    & \mathcal{I}^1_{V^{D^+_{16}} \vert V^{E_8 \oplus E_8}}
    \, \equiv \, \mathcal{I}_{V^{D^+_{16}} \vert V^{E_8 \oplus E_8}}
    \notag \\
    & \mathcal{I}^2_{V^{D^+_{16}} \vert V^{E_8 \oplus E_8}}
    \, \equiv \, \mathcal{L}_{\langle 0 \rangle_1}
    \otimes \mathcal{I}^1_{V^{D^+_{16}} \vert V^{E_8 \oplus E_8}}
    \notag \\
    & \mathcal{I}^3_{V^{D^+_{16}} \vert V^{E_8 \oplus E_8}}
    \, \equiv \, \mathcal{L}_{\langle 4 \rangle}
    \otimes \mathcal{I}^1_{V^{D^+_{16}} \vert V^{E_8 \oplus E_8}}
    \notag \\
    & \mathcal{I}^4_{V^{D^+_{16}} \vert V^{E_8 \oplus E_8}}
    \, \equiv \, \mathcal{L}_{\langle (0,16)_0 \rangle}
    \otimes \mathcal{I}^1_{V^{D^+_{16}} \vert V^{E_8 \oplus E_8}}
    \notag \\
    & \mathcal{I}^5_{V^{D^+_{16}} \vert V^{E_8 \oplus E_8}}
    \, \equiv \, \mathcal{L}_{\langle 0 \rangle_1 \langle 4 \rangle}
    \otimes \mathcal{I}^1_{V^{D^+_{16}} \vert V^{E_8 \oplus E_8}}
    \notag \\
    & \mathcal{I}^6_{V^{D^+_{16}} \vert V^{E_8 \oplus E_8}}
    \, \equiv \, \mathcal{L}_{\langle 0 \rangle_1 \langle (0,16)_0 \rangle}
    \otimes \mathcal{I}^1_{V^{D^+_{16}} \vert V^{E_8 \oplus E_8}}
    \notag \\
    & \mathcal{I}^7_{V^{D^+_{16}} \vert V^{E_8 \oplus E_8}}
    \, \equiv \, \mathcal{L}_{\langle 4 \rangle \langle (0,16)_0 \rangle}
    \otimes \mathcal{I}^1_{V^{D^+_{16}} \vert V^{E_8 \oplus E_8}}
    \notag \\
    & \mathcal{I}^8_{V^{D^+_{16}} \vert V^{E_8 \oplus E_8}}
    \, \equiv \, \mathcal{L}_{\langle 0 \rangle_1 \langle 4 \rangle
    \langle (0,16)_0 \rangle}
    \otimes \mathcal{I}^1_{V^{D^+_{16}} \vert V^{E_8 \oplus E_8}}\; .
    \label{e:interfaces}
\end{align}
\endgroup
Before analyzing the action of these interfaces on the spectrum of $V^{D^+_{16}}$, let us consider the orientation reversal of the gauging interface, $\mathcal{I}_{V^{E_8 \oplus E_8} \vert V^{D^+_{16}}}$, which interpolates between $V^{E_8 \oplus E_8}$ and $V^{D^+_{16}}$. This can be understood as the gauging interface associated with the gauging of the quantum symmetry $\Z_2^Q$, with $Q \in \left[ \langle a_1a_2\rangle \right]$, which recovers the original theory $V^{D^+_{16}}$. The fusion of this interface with its orientation reversal yields the algebra object $A = \mathcal{L}_e \oplus \mathcal{L}_{\langle 8 \rangle}$ in $\mathcal{C}$:
\begin{equation}
    \mathcal{I}_{V^{D^+_{16}} \vert V^{E_8 \oplus E_8}} 
    \otimes 
    \mathcal{I}_{V^{E_8 \oplus E_8} \vert V^{D^+_{16}}} 
    \, \simeq \, A \, .
    \label{e:fusion_interfaces}
\end{equation}
Fusion in the opposite order,
\begin{equation}
    \mathcal{I}_{V^{E_8 \oplus E_8} \vert V^{D^+_{16}}} 
    \otimes 
    \mathcal{I}_{V^{D^+_{16}} \vert V^{E_8 \oplus E_8}} 
    \, \simeq \, A^{\ast} \, ,
    \label{e:fusion_interfaces_Astar}
\end{equation}
yields the dual gauging algebra object $A^{\ast} = \mathcal{L}_e \oplus \mathcal{L}_Q$ in the fusion category $\mathcal{C}'$ of $V^{E_8 \oplus E_8}$. From these fusion rules, and using the fact that the quantum dimension is invariant under orientation reversal, we deduce
\begin{equation}
    \langle \mathcal{I}_{V^{D^+_{16}} \vert V^{E_8 \oplus E_8}} \rangle 
    \, = \, 
    \langle \mathcal{I}_{V^{E_8 \oplus E_8} \vert V^{D^+_{16}}} \rangle 
    \, = \, 
    \sqrt{\langle A \rangle} \, = \, \sqrt{2} \, .
\end{equation}
Let us now explicitly describe the orbifold construction $V^{E_8 \oplus E_8}/\Z_2^Q \simeq V^{D^+_{16}}$ underlying the gauging interface $\mathcal{I}_{V^{E_8 \oplus E_8} \vert V^{D^+_{16}}}$. The quantum symmetry $Q$ can be identified, up to conjugation, with the symmetry $\langle a_1a_2\rangle$ in the classification of \cite{BoyleSmith:2023xkd}. In our lattice basis, the associated shift vector is given by
\begin{equation}
    x_Q = \left( 1,0,0,0,0,0,0,0, 1,0,0,0,0,0,0,0 \right) \, . 
\end{equation}
The symmetry acts trivially on the Cartan currents and by multiplication by a $U(1)$ phase on the vertex operators,
\begin{equation}
    \mathcal{V}_k \quad \longmapsto \quad e^{2 \pi i x_Q \cdot k} \, \mathcal{V}_k \quad , \quad k \in E_8 \oplus E_8 \, . 
\end{equation}
As in the previous orbifold construction, the symmetry-preserved subalgebra is isomorphic to $so(16)_1 \oplus so(16)'_1 \subset e_{8,1} \oplus e'_{8,1}$. We can therefore use this common subalgebra to decompose the untwisted and $\langle Q\rangle$-twisted spectra of $V^{E_8 \oplus E_8}$ into irreducible modules and determine the eigenvalues of $\langle Q\rangle$ on each of them. The results are summarized in Table \ref{tab:VE8+E8/Z2}.
\begin{table}[h!]
    \centering
    \begin{tabular}{|c|c|c|}
    \multicolumn{3}{c}{\textbf{Theory $V^{E_8 \oplus E_8}$}} \\
\hline
       $\langle Q \rangle$  & $so(16)_1 \oplus so(16)'_1$ & Lattice \\
       \hline
        + & $(0,0) \oplus (s,s)$  & $\left( D_8 \oplus D_8 \right) \cup \left[\left( D_8 +s \right) \oplus \left( D_8 +s \right)\right]$ \\
        \hline
        - & $(0,s) \oplus (s,0)$ & $\left[ D_8  \oplus \left(D_8+s \right)\right] \cup \left[\left( D_8 +s \right) \oplus  D_8 \right]$ \\
        \hline
    \end{tabular}

        \begin{tabular}{|c|c|c|}
    \multicolumn{3}{c}{\textbf{$\langle Q \rangle$-twisted}} \\
\hline
       $\langle Q \rangle$  & $so(16)_1 \oplus so(16)'_1$ & Lattice \\
       \hline
        + & $(v,v) \oplus (c,c)$  & $ \left[\, \left( D_8 +v \right) \oplus \left( D_8 +v\right)\,\right] \cup \left[\,\left( D_8 +c \right) \oplus  \left( D_8 +c\right)\,\right] $ \\
        \hline
        - & $(c,v) \oplus (v,c)$ & $\left[\,\left( D_8 +c \right) \oplus \left(D_8+v \right)\,\right] \cup \left[\,\left( D_8 +v \right) \oplus \left( D_8 +c \right)\,\right]$ \\
        \hline
    \end{tabular}
    \caption{Decomposition of the untwisted and $\langle Q \rangle$-twisted spectra of $V^{E_8 \oplus E_8}$ into irreducible modules of the $\Z_2$-preserved subalgebra $so(16)_1 \oplus so(16)'_1$, together with their eigenvalues under $\langle Q \rangle$ and the corresponding lattice cosets.}
    \label{tab:VE8+E8/Z2}
\end{table}

\begin{figure}[h!]
    \centering
    \includegraphics[width=0.7\linewidth]{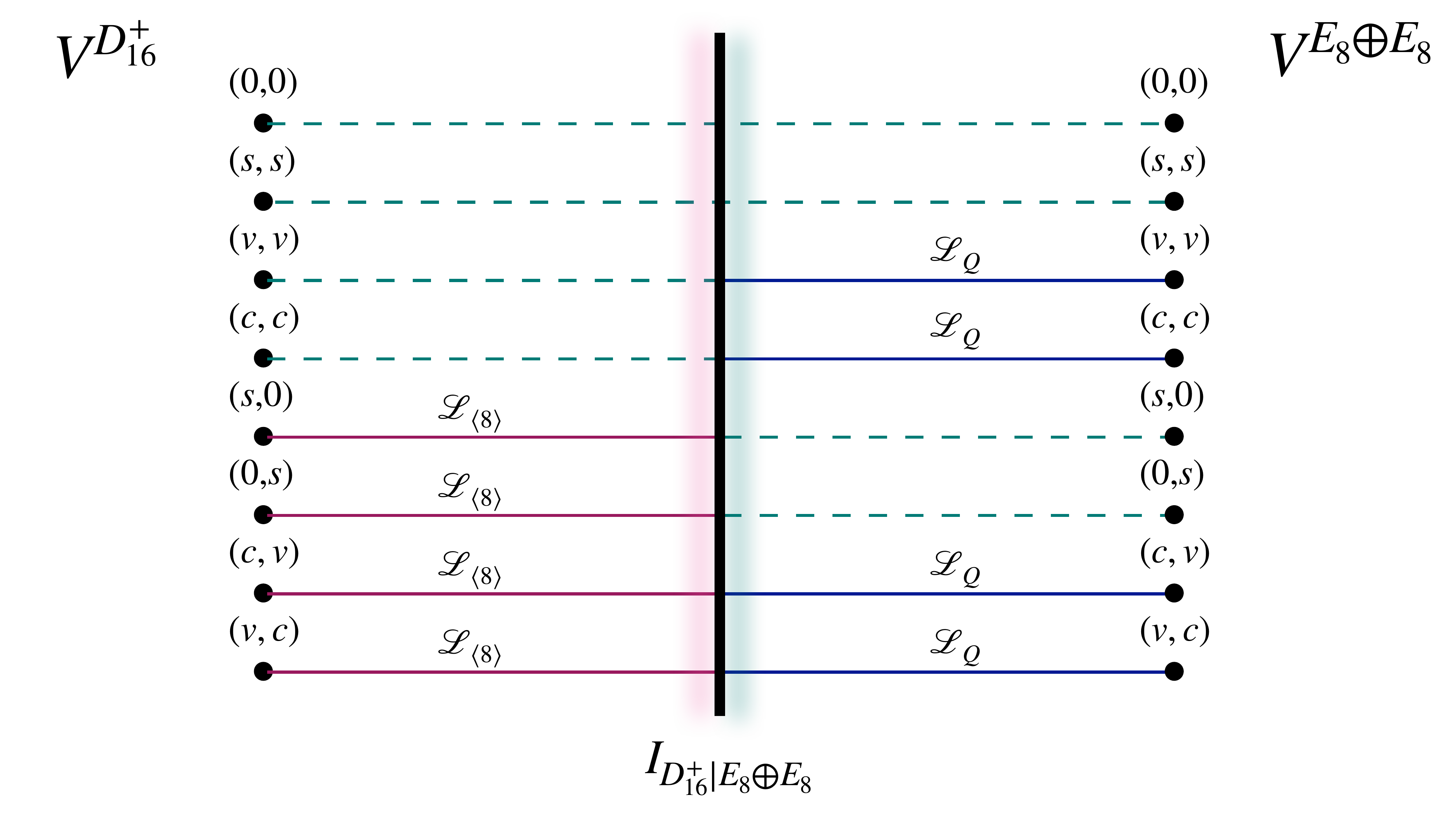}
    \caption{Reorganization of the local and twisted operator 
    spectra across the gauging interface. Dotted lines represent 
    the trivial defects, while operators attached to the TDLs 
    $\mathcal{L}_{\langle 8 \rangle}$ and $\mathcal{L}_Q$ 
    belong to the corresponding twisted sectors of 
    $V^{D^+_{16}}$ and $V^{E_8 \oplus E_8}$, respectively.}
    \label{fig:interface_local_ops}
\end{figure}

By implementing the orbifold projection, the surviving modules are
\begin{equation}
    V^{E_8 \oplus E_8}/ \Z_2^Q = \underbrace{(0,0) \oplus (s,s)}_{Untwisted} \, \oplus \, \underbrace{(v,v)\oplus (c,c)}_{Twisted} \, . 
\end{equation}
The weight-one states coming from the twisted module $(v,v)$ extends the $so(16)_1 \oplus so(16)'_1$ algebra to $so(32)_1$. The orbifold model exactly reproduces the spectrum of $V^{D^+_{16}}$:
\begin{equation}
    V^{E_8 \oplus E_8}/ \Z_2^Q \simeq V^{D^+_{16}}\, . 
\end{equation}
Notice that the two orbifold constructions make manifest how the two bosonic theories arise as distinct extensions of the common chiral algebra $so(16)_1 \oplus so(16)'_1$. This observation will provide the starting point for the CS perspective developed in the next subsection. Let us first make this observation more 
precise from the 2d perspective. \\
Consider the two orbifold constructions relating $V^{D^+_{16}} \leftrightarrow V^{E_8 \oplus E_8}$ from the perspective of the common chiral subalgebra $so(16)_1 \oplus so(16)'_1$, preserved by the symmetries $\Z_2^{\langle 8 \rangle}$ and $\Z_2^Q$, respectively. If we take into account the full untwisted and twisted spectra of each theory we observe that the same set of irreducible representations of the common chiral algebra appears on both sides. What changes is their organization into untwisted and twisted sectors or, equivalently, the distinction between local and non-local operators in the two theories. In the language of TDLs, the latter are realized as endpoint operators attached to the symmetry lines $\mathcal{L}_{\langle 8 \rangle}$ and $\mathcal{L}_Q$ in $V^{D^+_{16}}$ and $V^{E_8 \oplus E_8}$, respectively. A schematic representation of this reorganization of the operator spectra is given in Figure \ref{fig:interface_local_ops}.

\begin{figure}[h!]
    \centering
    \includegraphics[width=0.8\linewidth]{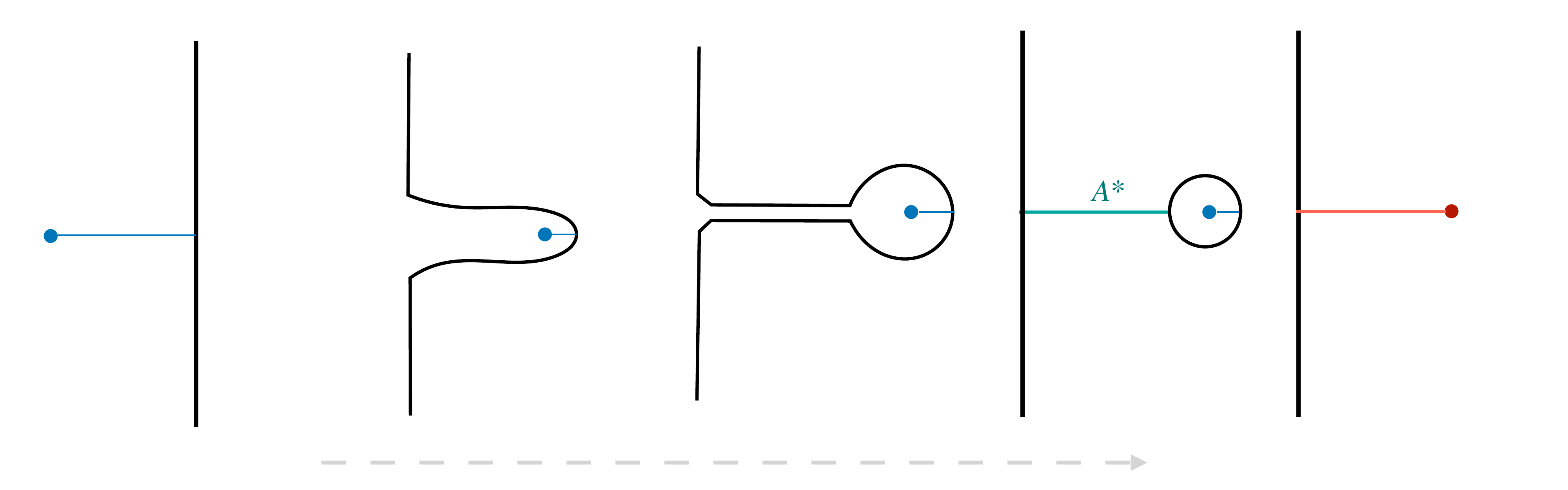}
    \caption{Topological deformations describing the 
    transmission of a local/twisted operator across the gauging 
    interface and its resolution into the two local and non-local 
    contributions.}
    \label{fig:crossing_interface}
\end{figure}

Let us now understand how this reorganization is implemented by the gauging interface. Consider first a local operator $\mathcal{O}(z)$ on the left-hand side of the interface and the sequence of topological deformations shown in Figure \ref{fig:crossing_interface}. The fusion of the interface with its orientation reversal on the right-hand side gives rise to the dual algebra object $A^{\ast}=\mathcal{L}_e \oplus \mathcal{L}_Q$, which gives rise to two contributions to the crossing process. The first corresponds to have a local operator on the orbifold side, given by
\begin{equation}
    \frac{1}{\langle \mathcal{I}_{V^{D^+_{16}} \vert V^{E_8 \oplus E_8}} \rangle} \,
    \widehat{\mathcal{I}}^1_{V^{D^+_{16}} \vert V^{E_8 \oplus E_8}}(\mathcal{O}) \, ,
    \label{e:first_contribution}
\end{equation}
where $\widehat{\mathcal{I}}^1_{V^{D^+_{16}} \vert V^{E_8 \oplus E_8}}(\mathcal{O})$ denotes the operator 
obtained by shrinking a circular line supporting the interface around $\mathcal{O}(z)$. The second contribution corresponds to a 
non-local operator attached to the interface through the 
quantum symmetry line $\mathcal{L}_Q$.

To determine the first contribution, we make use of the 
fusion rule \eqref{e:fusion_interfaces}, from which we deduce
\begin{equation}
    \widehat{\mathcal{I}}^{1,\dagger}_{V^{D^+_{16}} \vert V^{E_8 \oplus E_8}}\widehat{\mathcal{I}}^1_{V^{D^+_{16}} \vert V^{E_8 \oplus E_8}}
    = \widehat{\mathcal{L}}_e
    + \widehat{\mathcal{L}}_{\langle 8 \rangle}
    = 2 P_{\langle 8 \rangle}^{+} \, ,
\end{equation}
where $P_{\langle 8 \rangle}^{+}$ denotes the projector onto the $\langle 8 \rangle$-invariant subspace. The gauging interface identifies this subspace with the corresponding untwisted invariant subspace of the orbifold theory, with a normalization factor given by its quantum dimension. Its action on the local vertex operators of $V^{D^+_{16}}$ is therefore given by
\begin{equation}
    \widehat{\mathcal{I}}^1_{V^{D^+_{16}} \vert V^{E_8 \oplus E_8}}
    (\mathcal{V}_k) =
    \begin{cases}
        \sqrt{2}\,\mathcal{V}'_k \, , &
        e^{2\pi i x_{\langle 8 \rangle}\cdot k}=+1 \, , \\[2pt]
        0 \, , &
        e^{2\pi i x_{\langle 8 \rangle}\cdot k}=-1 \, ,
    \end{cases}
    \qquad k\in D^+_{16} \, ,
    \label{e:action_interface_VOs}
\end{equation}
where $\mathcal{V}'_k$ denotes the corresponding vertex operator in $V^{E_8 \oplus E_8}$.

For the $\langle 8 \rangle$-invariant vertex operators, belonging to the modules $(0,0)$ and $(s,s)$, only the first contribution survives. Since $\langle \mathcal{I}_{V^{D^+_{16}} \vert V^{E_8 \oplus E_8}} \rangle =\sqrt{2}$, these operators cross the interface as local operators $\mathcal{V}'_k$, with no additional normalization factor. For the $\langle 8 \rangle$-odd vertex operators, belonging to the modules $(v,v)$ and $(c,c)$, the first contribution vanishes and the transmission is entirely encoded in the second contribution. These operators thus become non-local on the orbifold side, appearing as endpoint operators of the quantum symmetry line $\mathcal{L}_Q$.

A similar analysis applies to the operators in the $\langle 8 \rangle$-twisted sector, initially attached to an outgoing symmetry line $\mathcal{L}_{\langle 8 \rangle}$. The two contributions to the crossing process are again distinguished by the $\langle 8 \rangle$-charge of the operator. The even twisted operators, belonging to the modules $(s,0)$ and $(0,s)$, become local operators charged under the quantum symmetry. By contrast, the odd twisted operators, belonging to the modules $(c,v)$ and $(v,c)$, remain non-local, with the original outgoing symmetry line replaced by $\mathcal{L}_Q$.
The full transmission of operators across the gauging interface can thus be understood as an exchange between the symmetry charge and the twist, as shown in Figure \ref{fig:interface_local_ops}. More precisely, denoting by $\mathcal{O}_{a,b}$ an operator in the $\langle 8 \rangle^a$-twisted sector with eigenvalue $(-1)^b$ under $\langle 8 \rangle$, where $a,b\in\Z_2$, the crossing of the interface implements the correspondence
\begin{equation}
    \mathcal{O}_{a,b}
    \quad \longmapsto \quad
    \mathcal{O}'_{b,a} \, ,
\end{equation}
where the indices on the right-hand side specify the twist and charge with respect to the quantum symmetry $Q$, respectively. For example, let us consider the operators belonging to the module $(v,v)$. In the initial theory $V^{D^+_{16}}$, as shown in Table \ref{tab:VD+16/Z2}, they belong to the untwisted sector and have eigenvalue $-1$ under $\langle 8 \rangle$, corresponding to the labels $a=0,\,b=1$. Upon crossing the interface, they become operators $\mathcal{O}'_{1,0}$ belonging to the $\langle Q \rangle$-twisted sector and having eigenvalue $+1$ under $\langle Q \rangle$, in agreement with Table \ref{tab:VE8+E8/Z2}. The same procedure applies to the operators belonging to the other modules contributing to the spectrum.  

In the case of a non-trivial family of interfaces $\left\lbrace \mathcal{I}^a_{V^{D^+_{16}} \vert V^{E_8 \oplus E_8}}\right\rbrace$, such as the one in \eqref{e:interfaces}, the same reasoning can be applied. The only difference is that the interfaces with $a\neq 1$ implement an additional symmetry transformation, specified by the TDL $\mathcal{L}_a$, before the gauging. Denoting by $x_a$ the shift vector associated with this symmetry, the action in \eqref{e:action_interface_VOs} generalizes to
\begin{equation}
    \widehat{\mathcal{I}}^a_{V^{D^+_{16}} \vert V^{E_8 \oplus E_8}}
    (\mathcal{V}_k) =
    \begin{cases}
        \sqrt{2}\,e^{2\pi i x_a\cdot k}\,\mathcal{V}'_k \, , &
        e^{2\pi i x_{\langle 8 \rangle}\cdot k}=+1 \, , \\[2pt]
        0 \, , &
        e^{2\pi i x_{\langle 8 \rangle}\cdot k}=-1 \, ,
    \end{cases}
    \qquad k\in D^+_{16} \, .
\end{equation}
The different interfaces in the family thus transmit the same set of local vertex operators, but differ in the momentum-dependent phases acquired by these operators upon crossing the interface.

\subsection{The 3d Chern-Simons view}
\label{sec:interface-topoalg-cs}

\begin{figure}[htb]
\begin{center}
\includegraphics[scale=.35]{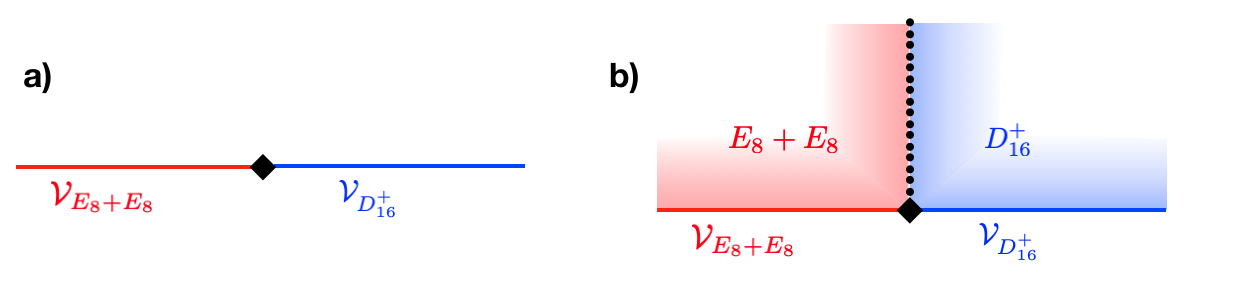}
\caption{\small a) The 1d interface between the two 2d heterotic worldsheet theories. b) The two 3d CS theories with $E_8\oplus E_8$ and $D_{16}^+$ lattices, separated by a 2d interface (vertical dotted line). The boundary of the configuration should reproduce the physics of the 1d interface between the two 2d edge theories in a).}
\label{fig:cs-interface-naive}
\end{center}
\end{figure}

Let us now consider the description of the interface using the 3d CS perspective reviewed in section \ref{sec:heterotic-review-textbook-cs}. In the 2d worldsheet $\Sigma_2$ we have a 1d line interface ${\cal I}$ separating two 2d chiral $c=16$ theories defined by the two lattices $E_8\oplus E_8$ and $D_{16}^+$, see Figure \ref{fig:cs-interface-naive}a. The whole configuration should then be regarded as the edge theory of a 3d theory on a 3-manifold $M_3$ with boundary $\partial M_3=\Sigma_2$, on which we have the two 3d CS theories (associated to the two lattices) separated by a 2d interface $N_2$, whose boundary $\partial N_2={\cal I}$ is the 1d interface, see Figure \ref{fig:cs-interface-naive}b. The aim is to recover the physics of the interface ${\cal I}$ between the two CFTs in the previous section, as the edge physics of this combined 3d CS theories.

%%%%%%%%%%%%
%%%%%%%%%%%%

There are two (related) issues that seemingly make this 2d/3d relation difficult. First, the two 3d CS theories have trivial topological order, with no non-trivial anyons in the 3d bulk, hence it seems difficult to recover the structure of lines ending on the 1d interface in the 2d CFT view in the previous section, which should arise as a pure edge effect. Second, the classification of 3d CS theories in \cite{Belov:2005ze,Kapustin:2010hk}, see appendix \ref{app-cs-equiv}, implies the topological equivalence of the 3d $E_8\oplus E_8$ and $D_{16}^+$ CS theories, i.e. they are different presentations of the same 3d TQFT. Hence, the 2d interface between them is a topological duality wall, which is invertible. It is hence unclear how to recover a 1d non-invertible gauging interface in the 2d edge CFT. In the following subsection we address these questions by opening an extra layer near the 2d boundary so as to better understand the relation of the bulk 3d CS picture with the 2d edge theory.

\subsubsection{The two heterotics as two anyon condensation phases of $D_8\oplus D_8$}
\label{sec:interface-topoalg-cs-d8d8}

The two 3d CS theories have been described using different lattices, so a direct comparison is not automatic. However, the analysis can be made more transparent by focusing on a common framework, based on the lattice $D_8\oplus D_8$ (this is analogous to decomposing the two theories with respect to the common subalgebra $so(16)^2$, as done in the 2d viewpoint in section \ref{sec:interface-topoalg-voa}). Namely, the two lattices are two different extensions of the $D_8\oplus D_8$ lattice. This implies that the CS theories of $E_8\oplus E_8$ and $D_{16}^+$ are different `anyon condensation'\footnote{\label{foot:proliferation}In more precise terminology, this should be termed `anyon proliferation' \cite{Cheng:2026qax,Cheng:2026dxn}. We will use the condensed matter terminology in the topological characterization, and turn to the proliferation terminology for the dynamical models in section \ref{sec:interface-dynamics-cs}.} 
phases of a common underlying $D_8\oplus D_8$ CS theory (see appendix \ref{app:cs-anyon-condensation} for details).

Indeed, let us recall the decomposition of the $E_8\oplus E_8$ lattice (\ref{decomp-e8e8-d8d8}). We now describe the anyon condensation process relating the 3d $D_8\oplus D_8$ and $E_8\oplus E_8$ theories. The  $D_8\oplus D_8$ CS theory is defined by a double copy of the lattice $D_8$. Since $|D_8^*/D_8|=4$, each copy of $D_8$ provides 4 different anyons, labeled by the representations $1,s,c,v$\footnote{We use multiplicative notation for the anyons in the discriminant group, hence use $1$ for the trivial anyon.} (where we now drop the subindices $8$ for simplicity), associated to the weights (\ref{dn-weights}). From the square of these vectors, we see that $s$, $c$ are bosonic anyons (integer spin), while $v$ is a fermionic anyon (spin 1/2). The discriminant group is $\IZ_2\times\IZ_2$ with the fusion rules\footnote{For elements of discriminant groups we use multiplicative notation, in contrast with the addition notation for lattice vectors in previous sections. We hope that this context will solve any notational ambiguity.} $s^2=c^2=v^2=1$, $s\times c=v$, etc. In the $D_8\oplus D_8$ CS theory, we therefore have 16 anyons $(R_1,R_2)$, with $R_i=1,s,c,v$, and a discriminant group $(\IZ_2\times \IZ_2)^2$. 

We now consider the  condensation subalgebra given by the mutually bosonic anyons $(1,1)$, $(s,1)$, $(1,s)$, $(s,s)$, hence generated by e.g. $(s,1)$, $(1,s)$. This results in a lattice extension precisely given by (\ref{decomp-e8e8-d8d8}). The disappearance of the anyons (and hence of any non-trivial topological order) in the final theory is reproduced as follows: the condensed anyons become trivial, while the 12 remaining ones become identified into three classes, with non-trivial braiding with the condensed ones, so thery are confined. These 3 classes are $(c,1)\sim (v,1)\sim (c,s)\sim (v,s)$, $(1,c)\sim (s,c)\sim (1,v)\sim (s,v)$ and $(c,c)\sim (v,c)\sim (c,v)\sim (v,v)$. Therefore we are left with no non-trivial anyons, in agreement with the self-duality property of the resulting $E_8\oplus E_8$ lattice.

Similarly, using the decomposition (\ref{decomp-d16-d8d8}) of the $D_{16}^+$ lattice, the CS theory of the $D_{16}^+$ lattice is an anyon condensation phase of an underlying $D_8\oplus D_8$ theory. The condensation subalgebra contains the alternative choice of bosonic anyons $(1,1)$, $(s,s)$, $(c,c)$, $(v,v)$, and results in the above lattice extension to $D_{16}^+$. The disappearance of the anyons (and hence of any non-trivial topological order) in the final theory is reproduced as follows: the condensed anyons become trivial, while the 12 remaining ones become identified into three (ultimately confined) classes, namely $(s,1)\sim (1,s)\sim (v,c)\sim (c,v)$, $(c,1)\sim(1,c)\sim (v,s)\sim (s,v)$, $(v,1)\sim (c,s)\sim (s,c)\sim (1,v)$. We are left with no non-trivial anyons, matching the self-duality of the resulting $D_{16}^+$ lattice.

Actually, there is an even simpler description. Since both of the above condensation subalgebras include $(1,1)$ and $(s,s)$, it is useful to consider first a common condensation by this anyon subalgebra, to a CS theory with the lattice 
\beqa
L_0=(D_8\oplus D_8)\cup (\, (D_8\oplus D_8)+(s,s)\,)\, .
\label{lzero}
\eeqa
This theory has $|L_0^*/L_0|=4$ anyons, with discriminant group $\Z_2\times \Z_2$, with algebra identical to a toric code (TC) theory. Following TC jargon, we denote them by $1=(1,1)\sim (s,s)$, $e=(s,1)\sim(1,s)$, $m=(v,v)\sim (c,c)$, $f=(v,c)\sim (c,v)$ (all other $D_8\oplus D_8$ anyons have non-trivial braiding with $(s,s)$ and are confined). Clearly $e$ and $m$ are bosonic anyons, while $f$ is a fermionic anyon, and any two have braiding $-1$.

Then, the $E_8\oplus E_8$ theory is a further condensation of this $L_0$ theory by $e$, while the $D_{16}^+$ theory is a condensation of $L_0$ by $m$. Hence the two theories correspond to the choice of two independent order-2 anyon condensation patterns of the $L_0$ theory\footnote{Condensation of $f$ leads to a fermionic theory, which in fact corresponds to the ${\overline{ (D_8)^2}}$ theory, the left-moving sector of the 10d $SO(16)\times SO(16)$ theory. The roles of $e$, $m$ and $f$ in producing the  3d CS theories associated to the worldsheet theories of the three 10d non-tachyonic heterotics tantalizingly suggests a relation with the junction in of these three theories \cite{Tachikawa:2026jaj}, see Section \ref{sec:junction}.\label{foot:emf}}. 

This can be turned into the Symmetry Topological Field Theory (SymTFT) description in appendix \ref{app:cs-anyon-condensation-symtft} (see  \cite{Gaiotto:2014kfa,Gaiotto:2020iye,Ji:2019jhk,Apruzzi:2021nmk,Freed:2022qnc} for further information on the SymTFT construction). We essentially have a 3d slab of an untwisted $\Z_2$ Dijkgraaf-Witten theory\footnote{This is equivalent to a CS theory with signature $(1,1)$ and $K$-matrix $\sigma_x$, so to reproduce the actual $L_0$ theory we must tensor with a 3d gravitational (spin) CS theory, corresponding to the anomaly theory of  the chiral $c=16$  theory.} with $\Z_2$ gauge fields $b$, $c$, with lagrangian $2\pi {\cal L}=2 b\,dc$ (so that the equations of motion read $2b=2c=0$, making $b,c$ $\Z_2$-valued). The corresponding anyons $e$ and $m$ (with $f=e\times m$) are line operators coupling to them, and stretching between the topological and physical boundaries of the 3d SymTFT slab. The two heterotic theories correspond to choosing different Dirichlet/Neumann gapped boundary conditions for the $\Z_2$ gauge fields $b$, $c$ in the topological boundary.

Going back to the $D_8\oplus D_8$ theory, we have a similar structure, in which the SymTFT of the $L_0$ theory is further dressed with an extra spectator TC theory. The SymTFT can be split as the tensor product of two TC theories, one associated to the above mentioned TC, with anyons $\{(1,1),(1,s),(c,c),(c,v)\}$, and one implicitly included in the $L_0$ theory, with anyons $\{(1,1),(s,s),(c,1),(v,s)\}$. The latter behaves exactly in the same way in the anyon condensation to both heterotics, i.e. there is no change in the boundary conditions of the associated $\Z_2$ Dijkgraaf-Witten theory, so it will be a mere spectator in the discussion of the interface in the next section. In what follows, we mostly use the $D_8\oplus D_8$ language, but our arguments will often implicitly refer to the simpler description in terms of the $L_0$ theory.

\subsubsection{The interface}
\label{sec:interface-topoalg-cs-interface}

In this section we study the 1d interface between the two 2d worldsheet theories as the edge of a 2d interface between the two different anyon condensation phases of the $D_8\oplus D_8$ (or alternatively, $L_0$) CS theory, described in the previous section.

%%%%%%%%%%%%
\begin{figure}[htb]
\begin{center}
\includegraphics[scale=.30]{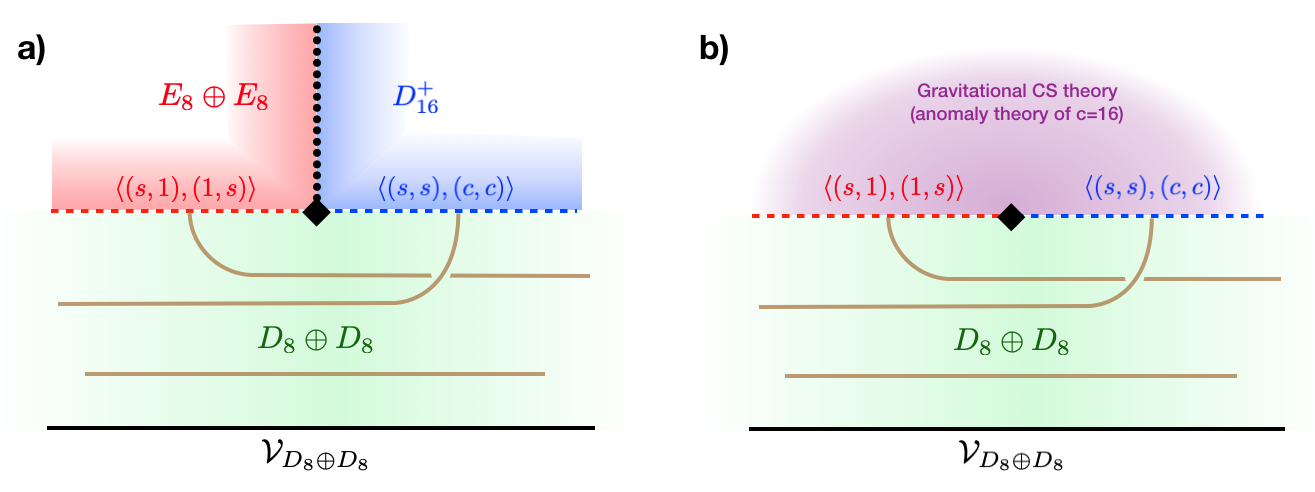}
\caption{\small a) Resolving the 1d interface between the two 2d heterotic worldsheet theories in Figure \ref{fig:cs-interface-naive} by adding a layer of 3d $D_8\oplus D_8$ theory. Its bottom boundary supports a 2d $D_8\oplus D_8$ VOA CFT, with no 1d interface, and its top 2d boundary corresponds to two independent condensation interfaces, separated by a 1d interface (diamond), to the 3d $E_8\oplus E_8$ and $D_{16}^+$ CS theories. b) The SymTFT version of the same 3d picture, where the condensation interfaces are replaced by boundary conditions for the bulk 3d SymTFT, beyond which lies the 3d gravitational CS anomaly theory. Upon collapsing the 3d slab in either picture, we recover Figure \ref{fig:cs-interface-naive}b. The brown lines in the slab turn into line defects of the 2d theory crossing the 1d interface or ending on it from either side.}
\label{fig:cs-interface-improved}
\end{center}
\end{figure}
%%%%%%%%%%%%

We proceed as follows (see \cite{Long:2023rst} for this kind of construction in a simpler setup with no interfaces). Consider resolving the boundary of Figure \ref{fig:cs-interface-naive} by adding a layer of the 3d $D_8\oplus D_8$ theory (in analogy with Figure \ref{fig:app-symtft-slab} in appendix \ref{app:cs-anyon-condensation}), as shown in Figure \ref{fig:cs-interface-improved}. This simplifies the bottom 2d CFT boundary, because it now does not have any 1d interface whatsoever, and may be regarded as a 2d $D_8\oplus D_8$ VOA CFT. All the non-trivial physics of the 1d interface has now moved into the 2d top boundary of the $D_8\oplus D_8$ layer. Its physics can be discussed in two equivalent pictures, as follows.

The first description is illustrated in Figure \ref{fig:cs-interface-improved}a, in which the $D_8\oplus D_8$ layer has a top boundary given by condensation interfaces connecting it to the 3d $E_8\oplus E_8$ and $D_{16}^+$ CS theories. Upon collapse of the $D_8\oplus D_8$ layer, the condensation interfaces are stacked with the 2d physical boundary and yield the $E_8\oplus E_8$ and $D_{16}^+$ VOA CFTs. The 1d interface between the 2d condensation surfaces is stacked with the 2d physical boundary, and yields the 1d interface of the two different heterotic CFTs. 

The advantage of the picture is that the two 2d condensation interfaces provide boundaries on which different sets of anyons (brown lines in Figure \ref{fig:cs-interface-improved}) of the 3d $D_8\oplus D_8$ CS theory can end. The two 2d condensation surfaces are separated by an 1d interface whose physics is the transition between the two condensation subalgebras. Namely, in terms of a similar picture with 3d $L_0$ lattice CS theory slab (instead of the $D_8\oplus D_8$), the 1d interface changes from condensation of $e$ to condensation of $m$ in toric code terminology. In the picture with the 3d $D_8\oplus D_8$ theory slab, which corresponds to anyons in a two toric code description,  we have a similar $e/m$ flip in the only active factor. Or more explicitly, the 1d interface flips from condensation of $\langle (s,1),(1,s)\rangle$ to condensation of $\langle (s,s), (c,c)\rangle$, as depicted in Figure \ref{fig:cs-interface-improved}a. Upon collapse of the $D_8\oplus D_8$ layer, the different brown lines become the line defects of the 2d CFTs which end on it from either side (or cross unaffected). 

We note that the 1d interface between the 2d condensation surfaces is the boundary of a 2d interface between the two 3d CS theories (vertical dotted line in Figure \ref{fig:cs-interface-improved}a). As already mentioned, this is a 2d invertible duality wall relating the two different presentations of the same TQFT, c.f. appendix \ref{app-cs-equiv}. This is however compatible with the non-invertibility of the 1d $\Z_2$ gauging interface between the 2d CFTs. The non-invertibility arises as an edge defect out of an otherwise invertible bulk duality defect. This will become more explicit in the dynamical model in Section \ref{sec:interface-dynamics}. 

The second description is depicted in Figure \ref{fig:cs-interface-improved}b and provides a SymTFT perspective. The $D_8\oplus D_8$ layer is the 3d SymTFT slab (which at the symmetry level actually corresponds to a $\Z_2$ Dijkgraaf-Witten $2\pi {\cal L}=2b\, dc$ theory\footnote{Actually, there is a single DW theory for the 3d $L_0$ lattice CS theory. For the $D_8\oplus D_8$ theory, we have the tensor product of two such DW theories, but one of them is an spectator in what regards the interface.}). The top condensation interfaces are traded for a topological boundary, split into two halves, at which we have two different choices of gapped boundary conditions. The 1d interface is a boundary-changing defect which separates the two choices of Lagrangian boundary conditions for the $\Z_2$ gauge fields $b$, $c$ from Dirichlet to Neumann, and viceversa. Beyond the top boundary, we have the anomaly theory of the 2d $c=16$ relative CFT, which can be taken to be a 3d (spin) gravitational CS theory. The topological boundary conditions allow some line defects of the 3d SymTFT bulk to end (brown lines in Figure \ref{fig:cs-interface-improved}). Upon collapse of the 3d slab, they reproduce the different line defects of the 2d CFTs which end on it from either side (while others cross unaffected). The appearance of non-invertible 1d interface as a boundary effect in the 2d duality defect is analogous to similar phenomena in e.g. \cite{Kaidi:2022cpf}.

\begin{figure}[htbp]
\centering

\begin{tikzpicture}[
    x=1cm,
    y=1cm,
    every node/.style={font=\small},
    dot/.style={circle,fill=black,inner sep=2.2pt},
    dashedline/.style={
        draw=mycyan,
        line width=0.9pt,
        dashed,
        dash pattern=on 5pt off 5pt
    },
    blueline/.style={
        draw=myblue,
        line width=0.9pt
    },
    magentaline/.style={
        draw=mymagenta,
        line width=0.9pt
    },
     orangeline/.style={
        draw=myorange,
        line width=0.9pt
    }, 
    violetline/.style={
        draw=myviolet,
        line width=0.9pt
    },  
    greenline/.style={
        draw=mygreen,
        line width=0.9pt
    },
     redline/.style={
        draw=myred,
        line width=0.9pt
    }  
]

% ---------------------------------------------------------
% Coordinates
% ---------------------------------------------------------

\def\xL{0}
\def\xI{4}
\def\xR{8}

\def\yA{7}
\def\yB{6.3}
\def\yC{5.6}
\def\yD{4.9}
\def\yE{4.2}
\def\yF{3.5}
\def\yG{2.8}
\def\yH{2.1}
\def\yI{1.4}
\def\yL{0.7}
\def\yM{0}
\def\yN{-0.7}
\def\yO{-1.4}
\def\yP{-2.1}
\def\yQ{-2.8}
\def\yR{-3.5}

% ---------------------------------------------------------
% Titles
% ---------------------------------------------------------

\node[font=\Large] at (-1.35,7.75)
    {$V^{E_8\oplus E_8}$};

\node[font=\Large] at (9.35,7.75)
    {$V^{D_{16}^{+}}$};

% ---------------------------------------------------------
% Central interface: coloured glow + black line
% ---------------------------------------------------------

% magenta glow on the left
\draw[
    mymagenta,
    opacity=0.05,
    line width=18pt
]
(\xI-0.13,-3.85) -- (\xI-0.13,7.85);

\draw[
    mymagenta,
    opacity=0.10,
    line width=9pt
]
(\xI-0.08,-3.85) -- (\xI-0.08,7.85);

% cyan glow on the right
\draw[
    mycyan,
    opacity=0.05,
    line width=18pt
]
(\xI+0.13,-3.85) -- (\xI+0.13,7.85);

\draw[
    mycyan,
    opacity=0.10,
    line width=9pt
]
(\xI+0.08,-3.85) -- (\xI+0.08,7.85);

% interface
\draw[
    black,
    line width=3pt
]
(\xI,-3.85) -- (\xI,7.85);

% Interface label
\node[below=8pt,font=\large]
    at (\xI,-3.85)
    {$I_{E_8\oplus E_8\vert D_{16}^{+}}$};

% ---------------------------------------------------------
% Horizontal lines
% ---------------------------------------------------------

% (0,0)
\draw[dashedline]
    (\xL,\yA) -- (\xR,\yA);

% (s,s)
\draw[dashedline]
    (\xL,\yB) -- (\xR,\yB);

% (s,0)
\draw[dashedline]
    (\xL,\yC) -- (\xI,\yC);
\draw[blueline]
    (\xI,\yC) -- (\xR,\yC);

% (0,s)
\draw[dashedline]
    (\xL,\yD) -- (\xI,\yD);
\draw[blueline]
    (\xI,\yD) -- (\xR,\yD);

% (v,0)
\draw[orangeline]
    (\xL,\yE) -- (\xI,\yE);
\draw[violetline]
    (\xI,\yE) -- (\xR,\yE);

% (c,0)
\draw[orangeline]
    (\xL,\yF) -- (\xI,\yF);
\draw[greenline]
    (\xI,\yF) -- (\xR,\yF);

% (v,s)
\draw[orangeline]
    (\xL,\yG) -- (\xI,\yG);
\draw[greenline]
    (\xI,\yG) -- (\xR,\yG);

% (c,s)
\draw[orangeline]
    (\xL,\yH) -- (\xI,\yH);
\draw[violetline]
    (\xI,\yH) -- (\xR,\yH);

% (0,v)
\draw[magentaline]
    (\xL,\yI) -- (\xI,\yI);
\draw[violetline]
    (\xI,\yI) -- (\xR,\yI);
    
% (0,c)
\draw[magentaline]
    (\xL,\yL) -- (\xI,\yL);
\draw[greenline]
    (\xI,\yL) -- (\xR,\yL);

% (s,v)
\draw[magentaline]
    (\xL,\yM) -- (\xI,\yM);
\draw[greenline]
    (\xI,\yM) -- (\xR,\yM);

% (s,c)
\draw[magentaline]
    (\xL,\yN) -- (\xI,\yN);
\draw[violetline]
    (\xI,\yN) -- (\xR,\yN);

% (c,v)
\draw[redline]
    (\xL,\yO) -- (\xI,\yO);
\draw[blueline]
    (\xI,\yO) -- (\xR,\yO);

% (v,v)
\draw[redline]
    (\xL,\yP) -- (\xI,\yP);
\draw[dashedline]
    (\xI,\yP) -- (\xR,\yP);

% (c,c)
\draw[redline]
    (\xL,\yQ) -- (\xI,\yQ);
\draw[dashedline]
    (\xI,\yQ) -- (\xR,\yQ);

% (v,c)
\draw[redline]
    (\xL,\yR) -- (\xI,\yR);
\draw[blueline]
    (\xI,\yR) -- (\xR,\yR);

% ---------------------------------------------------------
% Endpoint dots
% ---------------------------------------------------------

\foreach \yy in {
    \yA,\yB,\yC,\yD,\yE,\yF,\yG,\yH,\yI,\yL,\yM,\yN,\yO,\yP,\yQ,\yR
}{
    \node[dot] at (\xL,\yy) {};
    \node[dot] at (\xR,\yy) {};
}

% ---------------------------------------------------------
% Left labels
% ---------------------------------------------------------

\node[above=3pt] at (\xL,\yA) {$(1,1)$};
\node[above=3pt] at (\xL,\yB) {$(s,s)$};
\node[above=3pt] at (\xL,\yC) {$(s,1)$};
\node[above=3pt] at (\xL,\yD) {$(1,s)$};
\node[above=3pt] at (\xL,\yE) {$(v,1)$};
\node[above=3pt] at (\xL,\yF) {$(c,1)$};
\node[above=3pt] at (\xL,\yG) {$(v,s)$};
\node[above=3pt] at (\xL,\yH) {$(c,s)$};
\node[above=3pt] at (\xL,\yI) {$(1,v)$};
\node[above=3pt] at (\xL,\yL) {$(1,c)$};
\node[above=3pt] at (\xL,\yM) {$(s,v)$};
\node[above=3pt] at (\xL,\yN) {$(s,c)$};
\node[above=3pt] at (\xL,\yO) {$(c,v)$};
\node[above=3pt] at (\xL,\yP) {$(v,v)$};
\node[above=3pt] at (\xL,\yQ) {$(c,c)$};
\node[above=3pt] at (\xL,\yR) {$(v,c)$};

% ---------------------------------------------------------
% Right labels
% ---------------------------------------------------------

\node[above=3pt] at (\xR,\yA) {$(1,1)$};
\node[above=3pt] at (\xR,\yB) {$(s,s)$};
\node[above=3pt] at (\xR,\yC) {$(s,1)$};
\node[above=3pt] at (\xR,\yD) {$(1,s)$};
\node[above=3pt] at (\xR,\yE) {$(v,1)$};
\node[above=3pt] at (\xR,\yF) {$(c,1)$};
\node[above=3pt] at (\xR,\yG) {$(v,s)$};
\node[above=3pt] at (\xR,\yH) {$(c,s)$};
\node[above=3pt] at (\xR,\yI) {$(1,v)$};
\node[above=3pt] at (\xR,\yL) {$(1,c)$};
\node[above=3pt] at (\xR,\yM) {$(s,v)$};
\node[above=3pt] at (\xR,\yN) {$(s,c)$};
\node[above=3pt] at (\xR,\yO) {$(c,v)$};
\node[above=3pt] at (\xR,\yP) {$(v,v)$};
\node[above=3pt] at (\xR,\yQ) {$(c,c)$};
\node[above=3pt] at (\xR,\yR) {$(v,c)$};

\end{tikzpicture}
\caption{The dashed lines denote the condensed anyons, the continuous ones denote the confined anyons. The continuous lines of the same colors denote confined anyons which are part of the same orbit i.e. they are identified due to the condensation pattern. 
}
\label{fig:interface}
\end{figure}
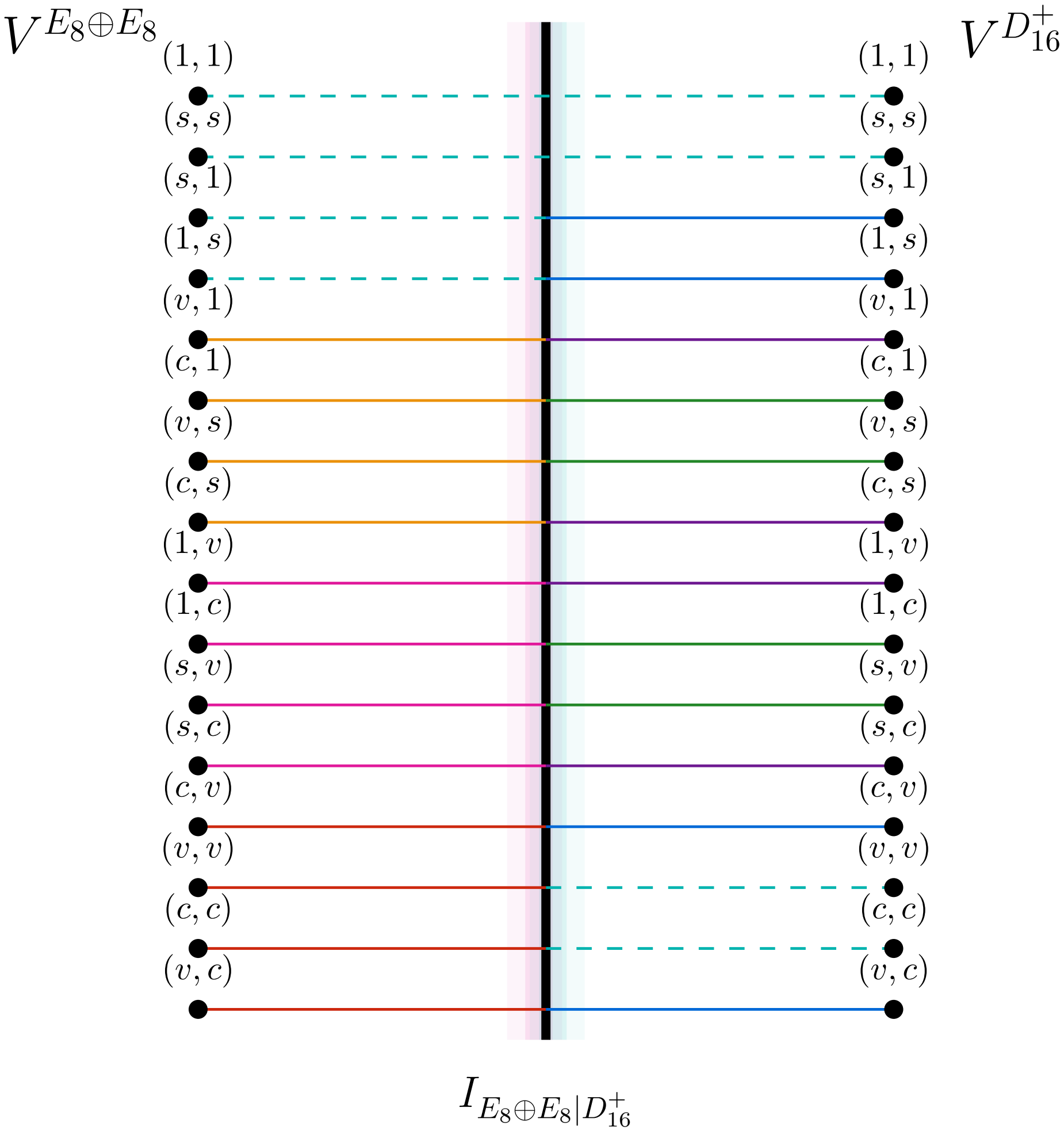

It is straightforward to work out the behavior of the different $D_8\oplus D_8$ anyons in either of these pictures. We skip their detailed discussion and give the result in Figure \ref{fig:interface}. Let us simply emphasize that we can recover the properties of the 1d gauging interface discussed in section \ref{sec:interface-topoalg-voa}, including its quantum dimension.

\section{The interface between the two supersymmetric heterotics: Dynamical models}
\label{sec:interface-dynamics}

In this section we provide dynamical models realizing the above interface between the two supersymmetric heterotics in a generalization of deformations changing couplings or going up and down the RG flow\footnote{For some related discussion in the condensed matter literature, see e.g. \cite{Plamadeala:2013zva}.}. Let us emphasize that, as reviewed in appendix \ref{app:tmf}, the two 2d theories are in different TMF classes (see \cite{Tachikawa:2024ucm,Tachikawa:2026jaj,Altavista:2026aaauw} for details), hence it is not possible to have a complete worldsheet interpolation between them\footnote{Interpolations admitting a complete worldsheet description exist between theories in the same TMF class, as we explore in section \ref{sec:walls-trivial-tmf} for the 10d tachyonic heterotics.}. Indeed our interpolations secretly involve passing through a configuration where the field space of the 2d theory becomes non-compact, i.e. some generically massive extra degrees of freedom become massless. This is in analogy with the case of the type IIA/IIB domain wall in \cite{Anastasi:2026cus}. The constructions however encode interesting information, and have a close interplay with the topological realizations of the interface in previous sections. We carry out the discussion in terms of the 3d CS bulk perspective, and subsequently describe the realization directly in 2d terms.

\subsection{The Chern-Simons view: the anyon proliferation transition theory}
\label{sec:interface-dynamics-cs}

The 2d interface between the two 3d CS theories can be regarded as the stacking of two different condensation surfaces between these theories and the $D_8\oplus D_8$ (or alternatively, the $L_0$) theory. For some references on these transitions, see \cite{Bais:2008ni,Burnell:2017otf,Long:2023rst} for the condensed matter perspective, and e.g. \cite{Cheng:2025ube,Cheng:2026qax,Schafer-Nameki:2026hgx,Cheng:2026dxn,Buican:2026kwv} for a modern QFT viewpoint. In our discussion we will follow \cite{Cheng:2026qax}, which provides a general effective field theory (dubbed transition theory) to describe them as transitions out of a topological phase driven by the proliferation of anyons (hence, they are named ``anyon proliferation transitions'').

To make the discussion simpler, we will base it on the common underlying 3d $L_0$ CS theory, where we recall that
\begin{equation}
    L_0 = (D_8\oplus D_8)\,\cup\,\big((D_8\oplus D_8) + (s,s)\big)\,,
\end{equation}
Recall also, that in terms of the underlying $D_8\oplus D_8$, and in toric code notation, the four anyons of the $L_0$ theory are $1\equiv \{(1,1),(s,s)\}$, $e\equiv \{(s,1),(1,s)\}$, $m\equiv \{(v,v),(c,c)\}$, and $f\equiv \{(v,c),(c,v)\}$. The $e$ and $m$ anyons are bosons, while $f=e\times m$ is a  $h=1/2$ fermionic anyon, and any two of them  braid with $-1$. In this language the two heterotic theories are the two
bosonic condensations of the $L_0$ theory by $e$ or $m$, namely $L_0\cup(L_0+e)=E_8\oplus E_8$ and $L_0\cup(L_0+m)=D_{16}^+$.

The braiding with the anyon lines defines a $\Z_2\times \Z_2$ 1-form symmetry, for which we pick the generators
\begin{equation}
\begin{array}{c|cccc}
 & 1 & e & m & f \\
\hline
\Z_{2,e}^{(1)} & +1 & +1 & -1 & -1 \\
\Z_{2,m}^{(1)} & +1 & -1 & +1 & -1
\end{array}
\end{equation}
In the topological phase, lines are topological, hence they are deconfined, so the full $\Z_{2,e}^{(1)}\times\Z_{2,m}^{(1)}$ is spontaneously broken. The order parameter for $\Z_{2,e}^{(1)}$ is the charged line $W_m$ (and $W_f$), and that for $\Z_{2,m}^{(1)}$ is $W_e$ (and $W_f$). The two symmetries have a mixed anomaly, since $e$ and $m$ braid nontrivially. As a result they cannot both be unbroken in a gapped phase, which is why they cannot condense simultaneously.

Let us recall that \cite{Cheng:2026qax} studies the transition driven by proliferation of an Abelian anyon $a$  (namely $a^n=1$ in the discriminant group ${\cal A}$) and spin $h(a)=p/2n$ mod 1, by introducing a dynamical scalar field $\Phi_a$ coupling to the anyon line. Note that, although the TQFT depends only on $p$ mod $2n$, the full transition theory depends on the integer $p$. In a presentation of the CS theory with a lattice $\Lambda$, in which the anyon has charge vector $\alpha$, we have $p=n\alpha^2$. The outcome in  \cite{Cheng:2026qax} is that the $p\neq0$ case produces a transition to the Abelian hierarchy theory $\mathcal T'=(\mathcal T\boxtimes U(1)_{-pn})/\Z_n$ (where the crossed box indicates stacking of theories), while only for $p=0$ the transition implements the gauging $\mathcal T\to\mathcal T/\Z_n$, i.e.\ the anyon condensation we are interested in. For this case one must also add an extra operator to gap a $U(1)$ direction which has no CS coupling and would have remained otherwise gapless.

In our context, the dynamical model to describe the interpolation between the two heterotics must include two complex scalar fields $\Phi_e$, $\Phi_m$ whose worldlines are anyon lines of type $e$, $m$, respectively. The naive choice would be to couple $\Phi_e$, $\Phi_m$ to e.g. the charge vectors
\beqa
\alpha_e=e_0\equiv(0^8;\tfrac12^8)\quad,\quad  \alpha_m=m_0\equiv(1,0^7;1,0^7),
\eeqa
which are representatives of the classes $(1,s)$ and $(v,v)$, respectively. However, they have $e_0^2=2$, $m_0^2=2$, hence $p_e,p_m\neq 0$. In fact, we cannot get $p=0$ using the lattice $L_0$, because it has no null vectors. But it can be done by replacing the same 3d CS theory by a different (but topologically equivalent) presentation, including an extra zero signature unimodular lattice. For instance, we add a trivial 3d CS sector with the (zero signature unimodular) hyperbolic lattice $\Lambda_{1,1}$, which has $K_{\Lambda_{1,1}}=\sigma_x$. As discussed in appendix \ref{app-cs-equiv}, and also mentioned in section \ref{sec:interface-topoalg-cs} this leaves the theory unchanged \cite{Belov:2005ze,Kapustin:2010hk}. In $L_0\oplus \Lambda_{1,1}$ the anyons $e$ and $m$ have null representatives
\beqa
    \tilde e = (e_0;1,-1)\,,  \qquad
    \tilde m = (m_0;1,-1)\,, \qquad
  \label{extended-anyons}
\eeqa
with $\tilde e^2=\tilde m^2=0$, while still
$\tilde e\cdot\tilde m=\tfrac12$ mod 1. With these ingredients, the transition theory \cite{Cheng:2026qax} is schematically
\begin{equation}
    \mathcal{L}=\frac{K_{IJ}}{4 \pi} A^I \wedge dA^J + \sum_{a=e,m}|D_{\mu} \Phi_{a}|^2
    - V(\Phi_e,\Phi_m)\,, \qquad
    D_{\mu} \Phi_{a}= (\partial_{\mu}-i\, \tilde a\cdot A_{\mu}) \Phi_{a}\,,\quad
\end{equation}
where the gauge fields and their $K$-matrix are associated to the lattice $L_0\oplus \Lambda_{1,1}$. The scalar potential has a general structure
\beqa
&    V=\mu_e^2|\Phi_e|^2 + \mu_m^2|\Phi_m|^2 + u_1 |\Phi_e|^4 + u_2 |\Phi_m|^4 + w\, |\Phi_e|^2|\Phi_m|^2
    - \kappa\,\big(\mathcal O_e+\mathcal O_m+\mathrm{h.c.}\big)+ \dots , \; & \nonumber \\
 &   \mu_e^2=\Delta+r\,,\qquad \mu_m^2=\Delta-r\,,\qquad     \mathcal O_a=\Phi_a^2\,\mathcal M_{2\tilde a}\,,&
\eeqa
Here we take $u_1,u_2>0$, and we take the masses $\mu_e$, $\mu_m$ to depend on a dialing parameter $r$. We have also introduced the parameter $\Delta\geq 0$ to keep the two single-anyon transitions (at $\mu^2_e=0$ and $\mu^2_m=0$, i.e. $r=\mp \Delta$, respectively) separated. The dots denote higher-order gauge-invariant terms. Finally the operator $\mathcal O_a$ is necessary to lift the left-over $U(1)$ with no CS term \cite{Cheng:2026qax}.

Let us analyze the phases of this transition theory. The anyon line $W_e$ can now end on $\Phi_e$ insertions, so lines that braid nontrivially with $e$, namely $W_m$ and $W_f$, are no longer topological. Hence $\Phi_e$ preserves $\Z_{2,e}^{(1)}$, but explicitly breaks $\Z_{2,m}^{(1)}$. Likewise, $\Phi_m$ preserves $\Z_{2,m}^{(1)}$ and explicitly breaks $\Z_{2,e}^{(1)}$. Neither scalar respects the fermionic line $W_f$, in agreement with the fact that $f$ cannot be condensed here. The theory has three
phases: 

\begin{itemize}

\item For $r<-\Delta$, $\Phi_m$ is massive and decouples, so the breaking of $\Z_{2,e}^{(1)}$ is irrelevant in the IR and the symmetry is emergent. $\Phi_e$ condenses and Higgses the null direction $\tilde e\cdot A$; with the deformation $\mathcal O_e$ this phase is gapped. The line $W_e$ can end on the condensate and becomes trivial, while $W_m$ and $W_f$ are confined. The emergent $\Z_{2,e}^{(1)}$ is therefore unbroken, since its charged lines are confined. The resulting theory is the CS theory of $\tilde e^\perp/\Z\tilde e\simeq L_0\cup(L_0+e)=E_8\oplus E_8$.
    
\item For $r>\Delta$ we have the reverse situation. $\Phi_m$ condenses and $W_m$ becomes trivial, while $W_e$ and $W_f$ are confined, and $\Z_{2,m}^{(1)}$ is unbroken. The resulting theory is the CS theory of $\tilde m^\perp/\Z\tilde m\simeq L_0\cup(L_0+m)=D_{16}^+$.
    
\item $|r|<\Delta$: both scalars are massive and the IR is the topological phase of the 3d $L_0(\oplus \Lambda_{1,1})$ CS theory, with both 1-form symmetries emergent and spontaneously broken.
\end{itemize}

In fact, the configuration we would be interested in corresponds to setting $\Delta=0$. This implies that the interpolation between the theories by changing $r$ passes through a point where both mutually non-local fields $\Phi_e$ and $\Phi_m$ are massless, a case not covered by the analysis in \cite{Cheng:2026qax}. Hence, we will maintain $\Delta\neq 0$ as a regulator for the interface region. We expect the subtle nature of the interface region to be related to our observation at the beginning of this section, regarding the impossibility to have a full worldsheet description of the interpolation between the two supersymmetric heterotic theories.

The actual interface is obtained by making the transition dynamical, letting $r$ vary along one spatial
direction, $r=r(x)$, from $r<-\Delta$ at $x\to-\infty$ to $r>\Delta$ at $x\to+\infty$. This produces a 2d wall between the $E_8\oplus E_8$ and $D_{16}^+$ CS theories. For $\Delta>0$ the wall is a strip of the $L_0$ CS theory of width $\simeq 2\Delta/|r'|$, bounded by $e$- and $m$-condensation walls. From the long distance perspective, the strip collapses to the invertible duality wall between the two equivalent CS theories \cite{Kapustin:2010hk}. As explained from the topological perspective in previous sections, the wall reaches the 2d physical boundary and ends on the 1d interface of the two $E_8\times E_8$ and $Spin(32)/\Z_2$ chiral CFTs.
In the next section we turn to a direct discussion of this 1d interface in terms of the edge description of the construction in this section.

\subsection{A 2d non-compact worldsheet interpolation from boson pinning}
\label{sec:interface-dynamics-bosons}

In this section we propose a worldsheet realization of the dynamical transition of Section~\ref{sec:interface-dynamics-cs}. The aim is a 2d counterpart of the 3d proliferation transition between the $e$- and $m$-condensed phases of $L_0(\oplus\Lambda_{1,1})$ theory, and its promotion to a configuration describing a wall in spacetime. Some of the ingredients are similar to the boson-pinning description of the interface, reviewed in Appendix~\ref{app:boson-pinning}. 

The starting point is the 2d theory with lattice $L_0\oplus\Lambda_{1,1}$, i.e.\ the 16 chiral bosons of $L_0$ together with one non-chiral boson $Y$ (and extra right- and left-moving fermions ${\tilde \psi}_Y$, $\lambda_Y$) from the stabilizing lattice $\Lambda_{1,1}$. We regard the latter fields not describing an $\IS^1$ compactification to 9d, but as an extra sector in the worldsheet theory. It can be given a geometric  interpretation as a supercritical $\S^1$ coordinate, although this is not strictly necessary. The important point is that the fermion $\lambda_Y$ is decoupled, i.e. it is invariant under all the GSO $\Z_2$'s of the theory and can hence be used to turn on 2d $(0,1)$ superpotential couplings (which would be interpreted as tachyon backgrounds in the supercritical theory interpretation).

Let us note that $L_0\oplus\Lambda_{1,1}$ is not unimodular, so this theory is not a proper heterotic worldsheet theory. In order to solve this, we include extra 2d interactions which provide an additional pinning for the bosons, so that their lattice is extended to either $E_8\oplus E_8$ or $D_{16}^+$ (plus the $\Lambda_{1,1}$ pieces). This is done by using a correspondence between anyon condensation in the 3d bulk and gapping cosines on the 2d edge theory (see e.g. \cite{Haldane_1995,Wang:2012am,Levin_2013,Cano:2013ooa} for  the condensed matter side, which we follow, as it is well-suited for our dynamical model applications), in a 2d bulk analogue of the localized boson-pinning potential in Appendix \ref{app:boson-pinning}. 

The strategy is that given an anyon $\boldsymbol\ell$ of the 3d theory, the extension of the lattice associated to the anyon proliferation/condensation is reproduced in the 2d theory by the extra identifications implied by a pinning scalar potential $\cos (\boldsymbol\ell\cdot \phi)$, arising from the insertion of the vertex operator ${\cal V}_{\boldsymbol\ell}$ plus its hermitian conjugate. The condition for a consistent pinning (in general, of simultaneous pinning vectors) is (\ref{eq:null-criterion}), which we repeat for clarity
\beqa
\boldsymbol\ell\circ\boldsymbol\ell'\equiv\ell_L\cdot\ell'_L-\ell_R\cdot\ell'_R
=0\, ,
\qquad\text{for all pinned }\boldsymbol\ell,\boldsymbol\ell'\, , \text{including }\; \boldsymbol\ell=\boldsymbol\ell'\, .
\label{eq:null-criterion-bis}
\eeqa
In our case, the proliferation of $e$ and $m$ is reproduced in 2d by pinning the null vectors $\tilde e$ and $\tilde m$ of (\ref{extended-anyons}), each of which satisfies the criterion (\ref{eq:null-criterion-bis}). The $\mathcal N=(0,1)$ potentials would arise from superpotentials
\beqa
\int d\theta\,\lambda_Y\,\cos\big(\tfrac12\tilde e\cdot\Phi\big)\, ,\qquad
\int d\theta\,\lambda_Y\,\cos\big(\tfrac12\tilde m\cdot\Phi\big)\, ,
\label{eq:pinning-superpotentials}
\eeqa
Here $\Phi$ denotes the set of bosons in the $L_0\oplus \Gamma_{1,1}$ lattice, and with some abuse of notation we used $\lambda_Y$ to denote the full left-moving Fermi multiplet in $\Gamma_{1,1}$. The scalar potential is $V\sim \big(1+\cos(\tilde e\cdot\Phi)\big)$ and similarly for $\tilde m$. These interactions pin the bosons, and define extra identifications, which extend the bosonic lattice. Concretely, pinning $\tilde e$ gaps the $\Lambda_{1,1}$ pair and extends the chiral algebra to $\tilde e^\perp/\Z\tilde e\simeq E_8\oplus E_8$, and pinning $\tilde m$ yields $D_{16}^+$. 

Let us now note an important fact. The factor $1/2$ in the argument in (\ref{eq:pinning-superpotentials}) is necessary to ensure that there is a single supersymmetric vacuum per period. However, $\cos(\tfrac12\tilde e\cdot\Phi)$ changes sign under the half-shift symmetry $\tilde e\cdot\Phi\to\tilde e\cdot\Phi+2\pi$, and this requires $\lambda_Y$ to be odd under it. This is problematic, because the symmetry acts chirally and is anomalous. To solve this, we can introduce a further $Z$ coordinate and left-moving fermion $\lambda_Z$, transforming as $Z\to -Z$, $\lambda_Z\to \lambda_Z$ under the $\Z_2$, so the anomaly is cancelled. Now we must modify the superpotentials with extra terms to gap $Z,\lambda_Z$ simultaneously with $Y,\lambda_Y$.

For the ${\tilde e}$ pinning, the superpotential and potential are
\beqa
\begin{aligned}
W&=\int d\theta\,\Big(\lambda_Y\cos\big(\tfrac12\tilde e\cdot\Phi\big)
+\lambda_Z\,Z\,\sin\big(\tfrac12\tilde e\cdot\Phi\big)\Big)\, ,\\
V&=\tfrac12\cos^2\big(\tfrac12\tilde e\cdot\Phi\big)
+\tfrac12Z^2\sin^2\big(\tfrac12\tilde e\cdot\Phi\big)\, ,
\end{aligned}
\eeqa
(and similarly for $\tilde m$, with the twist set by $\tilde m\cdot\Phi$). There is a single vacuum, $\tilde e\cdot\Phi=\pi$ and $Z=0$, at which all the extra fields are massive. In particular $Z$ is gapped by the same term that implements the pinning, and its potential grows at large $|Z|$, so the new extra non-compact direction is gapped.

In order to build a dynamical model, we now let the coefficients of the pinning interactions depend on a spacetime coordinate $X^9$, so that the $\tilde e$-pinning is switched on for $X^9<0$ and the $\tilde m$-pinning for $X^9>0$. Hence, we obtain a configuration describing a 9d domain wall between the two configurations. 

For a string stretching across the wall, this becomes a profile along a worldsheet coordinate $r$. The mass $M(X^9)$ of all the 2d fields gapped by the pinning, including $Z$, ${\tilde\psi}_Z$, $\lambda_Z$ and those in $E_8\oplus E_8\oplus \Lambda_{1,1}$ or $D_{16}^+\oplus \Lambda_{1,1}$ (including $\lambda_Y$) is set by these couplings. They are generically gapped except at the location of the 1d interface $r=0$, where they are gapless. In particular the new extra non-compact coordinate $Z$ becomes massless and a new spacetime direction opens up, so the 2d worldsheet theory becomes non-compact. This is completely analogous to the case of the IIA/IIB domain wall in \cite{Anastasi:2026cus} (see also \cite{Altavista:2026edv}). Integrating out $Z$, ${\tilde\psi}_Z$, $\lambda_Z$, whose mass $M(X^9)$ vanishes at the core, produces one-loop corrections of the metric and dilaton background. They push the core to infinite distance (in the string frame) and drive it to strong coupling. 

This implies that in the spacetime picture the core of the 9d domain wall is strongly coupled, and the worldsheet theory is predicting the breakdown of its own regime of validity. As already discussed, this is expected from the fact that the two theories are in different TMF classes, so there is an obstruction to the existence of proper worldsheet cobordisms between the two theories. Hence, this is not just an accident of our model, but a deeply-rooted obstruction to the existence of any worldsheet interpolation involving only compact 2d theories. Our construction is hence as good a dynamical description as any worldsheet theory can provide for the interface. In section \ref{sec:walls-trivial-tmf} we will construct proper worldsheet cobordisms relating different 10d tachyonic heterotics, which are allowed since they are all in the same (trivial) TMF class.

\section{Spacetime view and non-supersymmetric heterotic branes}
\label{sec:spacetime}

In this section we discuss some aspects of the spacetime behavior of the 9d domain wall between the two 10d supersymmetric heterotic theories, relating them to the previous sections. In particular we focus on topological aspects, which are therefore fairly insensitive to the microscopic description of the system. We describe how the different 10d fields should propagate (or not) across the domain wall, in particular focusing on 10d chiral fields. We also discuss the fate of diverse (supersymmetric or not) branes of the heterotic theories when moved across the domain wall.

\subsection{Propagation of 10d fields across the domain wall}
\label{sec:spacetime-10dfields}

Let us consider the boundary conditions of the different massless 10d fields at the 9d domain wall separating the two theories. Clearly, a quantitative computation would require a more complete microscopic description, so we will focus on the most robust and model-independent aspects of the problem. 

The massless spectrum of the two 10d heterotic theories is very similar. For instance, both have the 10d $\NN=1$ gravity multiplet, so we expect those fields to propagate across the domain wall, with junction conditions determined by the properties of the 9d domain wall, like its tension and its possible coupling to the dilaton. 

Regarding the 10d $\NN=1$ vector multiplets, there is a common $SO(16)\times SO(16)$ in both theories, so that the corresponding gauge bosons and gauginos can propagate across the domain wall. On the other hand the remaining fields to complete the $E_8\times E_8$ or $SO(32)$ gauge algebras exist in one of the sides but not of the other. These correspond to vector multiplets in the $({\bf 128},1)+(1,{\bf 128})$ of the $SO(16)\times SO(16)\subset E_8\times E_8$, and in the $({\bf 16},{\bf 16})$ of the $SO(16)\times SO(16)\subset SO(32)$. The corresponding fields cannot propagate across the domain wall, so they must be gapped at the interface. This is particularly subtle on the chiral fermions, which require some symmetric mass generation mechanism, whose details are not presently known and require strong coupling in spacetime, as indicated at the end of the previous section (in analogy with the  IIA/IIB domain wall in \cite{Anastasi:2026cus}). Those fields are therefore effectively ending at the domain wall, which behaves as an ETW boundary for them.

\begin{figure}[htb]
\begin{center}
\includegraphics[scale=.4]{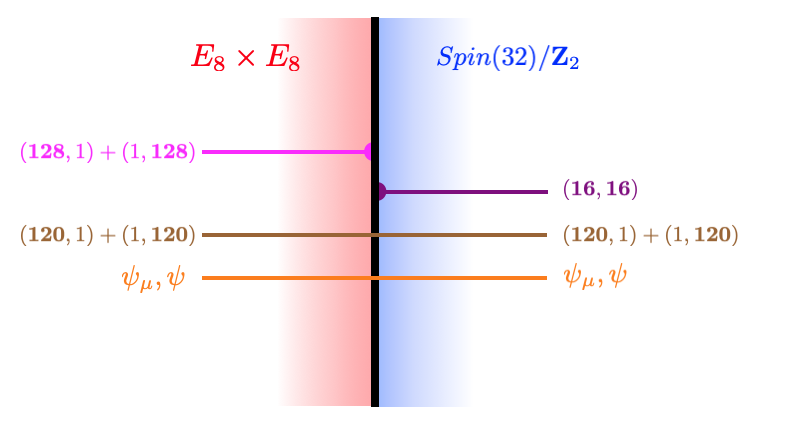}
\caption{\small Depiction of the boundary conditions for the chiral 10d fields across the domain wall between the two supersymmetric heterotics.}
\label{fig:truncated-chiral-flow}
\end{center}
\end{figure}

The situation is depicted in Figure \ref{fig:truncated-chiral-flow}, which is a spacetime counterpart of the similar picture for the 1d interface on the worldsheet, c.f. Figure \ref{fig:interface_local_ops}. We will come back to this picture, and an alternative interpretation for it in Section \ref{sec:junction}.

%%%%%%%%%%%%
%%%%%%%%%%%%

\subsection{Moving branes across the domain wall}
\label{sec:spacetime-branes}

In this section we discuss the behavior of branes of the heterotic theories as they try to cross the 9d domain wall. We briefly recall some aspects for NS5-branes, and subsequently focus on the non-supersymmetric heterotic branes of the 10d supersymmetric heterotics in \cite{Kaidi:2023tqo,Kaidi:2024cbx} (see also \cite{Altavista:2026aaauw} for a recent discussion).

\subsubsection{The NS5-brane}

Let us start with a brief discussion of the NS5-brane. This brane exists in both theories, so it should be able to cross the domain wall. This is also supported by the fact that this is the magnetic dual of the fundamental string, and our analysis in the previous sections tacitly assumes that the worldsheet of a fundamental string can stretch across the 9d domain wall. 

In principle the crossing of the NS5-brane looks straightforward. In both sides it carries magnetic charge under $B_2$, so the $H_3$ flux is conserved. Actually, one should check something more subtle: the presence of $B_2X_8$ couplings in the 10d action implies an anomaly inflow on the 6d worldvolume with anomaly polynomial $X_8$. In \cite{Anastasi:2026cus} it was argued, for the 10d IIA/IIB domain wall, that a mismatch in this term on both sides implied that NS5-branes cannot cross. In the present heterotic case, however, the anomaly polynomials of the two NS5-branes (equivalently the 10d Green-Schwarz couplings) agree when restricted to the common gauge subgroup $SO(16)\times SO(16)$. Hence, there seems to be no anomaly obstruction to the NS5-brane crossing. On the other hand, as determined in \cite{Tachikawa:2024ucm}, the above is true at the level of local anomalies, but not for global anomaly. There is a $\IZ_3$ phase which implies that the NS5-brane crossing does not leave the 9d domain wall unaffected. We will not study this any further and leave this as an open question. 

\subsubsection{The non-supersymmetric branes}
\label{sec:spacetime-branes-nonsusy}

A recent insight into the structure of the 10d supersymmetric heterotic theories is that they have a spectrum of stable non-supersymmetric branes \cite{Kaidi:2023tqo,Kaidi:2024cbx}. In this section we study the fate of those branes as they try to move across the 9d domain wall between the two theories. As we will discuss later on, this is closely related to the process of sliding branes in \cite{Altavista:2026aaauw}.

The non-supersymmetric branes of the 10d susy heterotics are nicely characterized in terms of the global structure of their gauge groups, which are $Spin(32)/\IZ_2$ and $(E_8\times E_8)\rtimes \IZ_2$, where the $\IZ_2$ factor in the latter corresponds to exchange of the two $E_8$ factors. This is as follows:

\begin{itemize}

\item The $(E_8\times E_8)\rtimes \IZ_2$ theory has a non-supersymmetric $\IZ_2$-valued 7-brane, defined by the fact that the monodromy in the $\IS^1$ around it is the $\IZ_2$ exchanging the two $E_8$ factors. Such brane is absent in the $Spin(32)/\IZ_2$ theory, which does not have such a $\IZ_2$.

\item There is a $\IZ_2$-valued non-supersymmetric 6-brane in the $Spin(32)/\IZ_2$ theory, corresponding to the magnetic monopole of the $\IZ_2$ in the quotient. Namely, there is a non-trivial $Spin(32)/\IZ_2$ bundle over the $\IS^2$ surrounding the 6-brane (i.e. there is a non-trivial $\IZ_2$ transition function between the two hemispheres of the $\IS^2$). This brane is absent in the $(E_8\times E_8)\rtimes \IZ_2$ theory.

\item There is a $\IZ_2$-valued non-supersymmetric  4-brane in the $(E_8\times E_8)\rtimes \IZ_2$ theory, described by a gauge bundle over the $\IS^4$ around it with instanton numbers $(+1,-1)$. The 4-brane is mapped by the anti 4-brane by the exchange $\Z_2$ gauge symmetry, so it is actually $\Z_2$-valued (rather than $\Z$-valued). The 4-brane can be regarded as an instanton-anti instanton pair of different $E_8$'s, i.e. an $E_8$ instanton in a Horava-Witten wall turning into an M5-brane which travels through the interval and turns into an $E_8$ instanton in the second HW wall (see \cite{Bergshoeff:2006bs} for a supergravity solution and \cite{Angius:2024pqk} for a recent discussion). This brane is absent in the $Spin(32)/\IZ_2$ theory.

\item The $Spin(32)/\IZ_2$ has a $\IZ$-valued non-supersymmetric 0-brane, described by a non-trivial bundle over the $\IS^8$ surrounding it, such that $\int_{\IS^8}\tr F^4=n\in\IZ$. This brane can be regarded as the endpoint of an open fundamental $Spin(32)/\IZ_2$ heterotic string \cite{Polchinski:2005bg}. This brane does not exist in the 10d $(E_8\times E_8)\rtimes \IZ_2$ heterotic theory, because the quartic Casimir for this gauge group vanishes identically.

\end{itemize}

We now consider the fate of these branes in the presence of the 9d domain wall between the two supersymmetric heterotics. Clearly, from the above discussion we see that each kind of non-supersymmetric branes exists in one theory, but not in the other. Hence, when any of these branes in the corresponding theory is directed towards the domain wall, it cannot cross to the other theory, as it does not exist there.

%%%%%%%%%%%%
\begin{figure}[htb]
\begin{center}
\includegraphics[scale=.37]{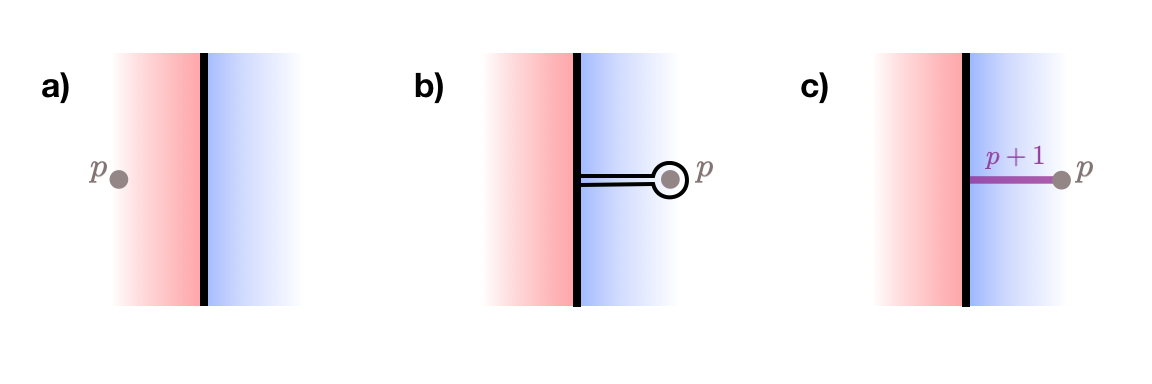}
\caption{\small Depiction of the possible behavior of a non-supersymmetric $p$-brane as it crosses the domain wall between the two supersymmetric heterotics. We start with one brane on the left side of the domain wall (a). Since the brane does not exist in the theory on the right side, it can only cross with an extra `dressing' (b), namely as a relative defect with a one-higher dimensional brane defect attached to it (c).}
\label{fig:crossing-brane1}
\end{center}
\end{figure}
%%%%%%%%%%%%

\begin{figure}[htb]
\begin{center}
\includegraphics[scale=.37]{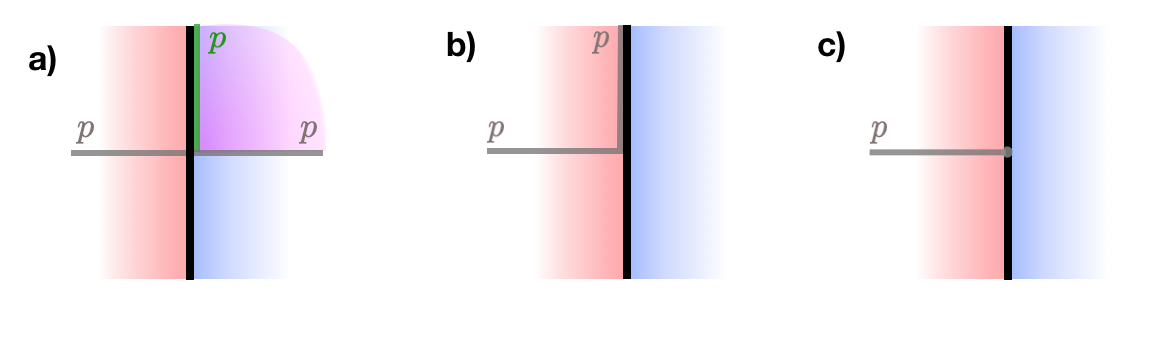}
\caption{\small Depiction of possible behaviors of a non-supersymmetric $p$-brane directed towards the domain wall between the two supersymmetric heterotics. Figure (a) depicts the $p$-brane (in blue) in the left side crosses to the right side as a relative defect, i.e. with an attached $(p+1)$-brane defect (in pink). The boundary of the latter defines a $p$-brane defect (in green) on the domain wall. In the second case (b), the $p$-brane in the left side does not cross to the right side, but is rather deflected (as a $p$-brane defect) in some directions along the domain wall volume. Figure (c) depicts a $p$-brane which simply ends on the domain wall.}
\label{fig:crossing-brane2}
\end{center}
\end{figure}

There are two possible kinds of behavior for such a $p$-brane (see \cite{Anastasi:2026cus} for similar arguments in a different context). One possibility is that it crosses to the other theory only as a relative defect, i.e. with the creation of a $(p+1)$-brane defect attaching it to the domain wall, see Figure \ref{fig:crossing-brane1}. This implies that the boundary of the $(p+1)$-brane on the domain wall looks like a $p$-brane defect in its volume. An effectively equivalent variant of this mechanism is to declare that the original $p$-brane, when directed to the domain wall, simply does not cross to the other side, but is rather deflected in some direction as a $p$-brane on the volume of the domain wall, see Figures \ref{fig:crossing-brane2}a, b.

%%%%%%%%%%%%
%%%%%%%%%%%%

Alternatively, a $p$-brane directed towards the 9d domain wall can end on it, see Figure \ref{fig:crossing-brane2}c. This implies that there must be a corresponding defect and gauge fields on the domain wall volume associated to the corresponding ($\IZ$- or $\IZ_2$-valued) charges. 

The determination of which of these possibilities is realized for each of these branes in principle can depend on the specific microscopic description of the domain wall. We will approach this question from a different viewpoint in the next section.

\section{Interplay with the junction of the three 10d non-tachyonic heterotics}
\label{sec:junction}

In this section we discuss the interplay of the domain wall studied in the previous sections with a different kind of configuration: the junction of the three 10d non-tachyonic heterotic strings, proposed in \cite{Altavista:2026edv} and constructed in \cite{Tachikawa:2026jaj}. This is reviewed in Appendix \ref{app:junctions}.

\begin{figure}[htb]
\begin{center}
\includegraphics[scale=.5]{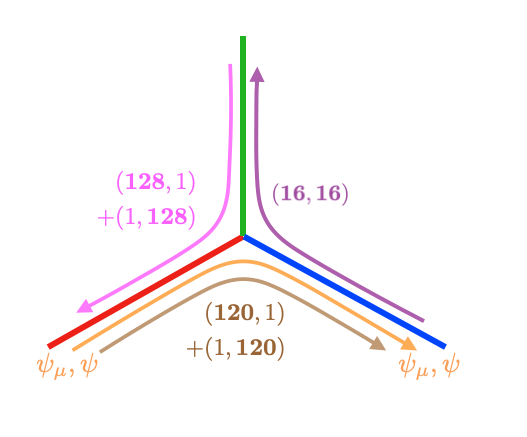}
\caption{\small The trivalent junction of the three 10d non-tachyonic heterotic theories, and its chiral flow (adapted from \cite{Altavista:2026edv}).}
\label{fig:bouquet-chiral-flow}
\end{center}
\end{figure}

This junction is built from the worldsheet perspective using a generalization of the moving up and down the RG flow strategy \cite{Gaiotto:2019asa} (see \cite{Altavista:2026muc,Altavista:2026aaauw} for related discussions), and the modern understanding of fermionization \cite{BoyleSmith:2023xkd}. As explained in \cite{Tachikawa:2026jaj}, the junction defines a relation between the TMF classes of the three non-tachyonic heterotics (see \cite{Tachikawa:2024ucm,Tachikawa:2026jaj} for further references), meaning that the cobordism it defines admits a complete worldsheet description, without need of spacetime strong coupling effects. This fits with the earlier observation in \cite{Altavista:2026edv} that this junction displays a consistent chiral flow: the 10d chiral fermions of each theory are not gapped when they reach the junction, but rather continue across the junction into some other theory, see Figure \ref{fig:bouquet-chiral-flow}. 

Let us also mention that there seems to be a nice description of the worldsheet construction of the junction as the edge theory of a common underlying 3d $L_0$ CS theory, with the three branches corresponding to  the condensation of the anyons $e$, $m$ and $f=e\times m$, as mentioned in footnote \ref{foot:emf}. We leave the exploration of this construction and its possible realization in terms of a dynamical model for future work.

%%%%%%%%%%%%
%%%%%%%%%%%%

From the spacetime perspective, the heterotic junction looks like the domain wall between the two 10d supersymmetric heterotics, with an extra branch attached to the domain wall, supporting a 10d $SO(16)\times SO(16)$ theory. Hence, there are several interesting interplays between these two configurations, which we now explore.

\subsection{The $SO(16)\times SO(16)$ branch as effective domain wall}
\label{sec:so16so16-branch-wall}

The 9d junction locus together with the whole 10d $SO(16)\times SO(16)$ branch effectively mimics a domain wall between the two supersymmetric heterotic theories, and can hence serve to address questions raised in the previous sections, such as the propagation of 10d fields and branes across the domain wall. We explore this in two (related) approaches. 

\subsubsection{Non-compact $SO(16)\times SO(16)$ branch}

We start with the junction configuration {\em as is}, namely with a non-compact 10d $SO(16)\times SO(16)$ branch, and explore the relation of its $SO(16)\times SO(16)$ branch with the domain wall between the two 10d supersymmetric heterotics. 

Let us start by considering the 10d fields. There is a sector common to the three theories in the heterotic junction, namely the 10d graviton, 2-form field and dilaton, and the $SO(16)\times SO(16)$ gauge fields. These fields can propagate across the junction. This reproduces the fact that these fields can propagate across the domain wall between the two 10d supersymmetric heterotics. The remaining fields are essentially those which have a non-trivial chiral flow in the heterotic junction, c.f. Figure \ref{fig:bouquet-chiral-flow}. Consider the gravitino, the dilatino and the gauginos of $SO(16)\times SO(16)$. In the junction configuration they propagate only on the two 10d supersymmetric heterotics. This reproduces the fact that, in the domain wall configuration, they propagate between the two theories. On the other hand, consider the gauginos in the $({\bf 128},1)+(1,{\bf 128})$ of $SO(16)\times SO(16)$ in the $E_8\times E_8$ side, and those in the $({\bf 16},{\bf 16})$ in the $Spin(32)/\IZ_2$ side. In the junction configuration they escape to the $SO(16)\times SO(16)$ branch. This reproduces the fact that, in the domain wall configuration, they end on the domain wall. Overall we recover our description in section \ref{sec:spacetime-10dfields}, c.f. Figure \ref{fig:truncated-chiral-flow}.

Let us now consider the fate of the different branes of the theories, focusing in particular on the non-supersymmetric branes of the 10d supersymmetric heterotics, considered in section \ref{sec:spacetime-branes-nonsusy}. We begin by considering the behavior of these non-supersymmetric branes in the junction, see \cite{Altavista:2026aaauw} for a recent discussion. 

\begin{figure}[htb]
\begin{center}
\includegraphics[scale=.38]{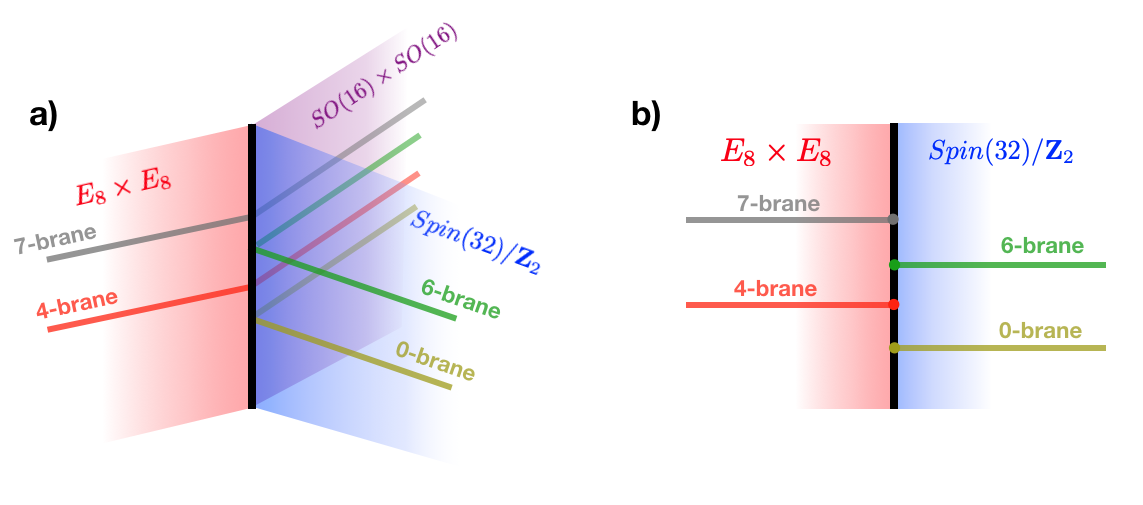}
\caption{\small (a) Depiction of the crossing of the different non-supersymmetric branes across the heterotic junction. (b) The corresponding picture when the junction is regarded as a domain wall between the two supersymmetric heterotics. The branes end on the domain wall, and the corresponding boundaries describe defects on the domain wall volume.}
\label{fig:crossing-brane-several}
\end{center}
\end{figure}

Let us consider a non-supersymmetric brane in the 10d susy heterotic branch in which it exists (namely, the 0- and the 6-brane in the $Spin(32)/\Z_2$ and the 4- and the 7-brane in the $E_8\times E_8$ theory). Given their non-trivial charge\footnote{More precisely, the charges are closely related to non-trivial TMF classes of the non-tachyonic subcritical heterotic theories describing their near horizon regime \cite{Kaidi:2023tqo,Kaidi:2024cbx}. Such charges cannot disappear within the TMF context, i.e. configurations admitting a worldsheet cobordism description, such as the junction of the three 10d non-tachyonic heterotic theories.}, when such a brane is directed to the 9d junction, it cannot just disappear at the junction, and must continue into another branch. Now, since the corresponding brane does not exist in the other supersymmetric heterotic theory, it must escape into the additional $SO(16)\times SO(16)$ branch, as illustrated in Figure \ref{fig:crossing-brane-several}a. 

This proposal can be subject to a concrete test, because it requires that the 10d $SO(16)\times SO(16)$ theory has a non-trivial spectrum of (obviously non-supersymmetric) stable branes including the 0-, 4-, 6-, and 7-brane, with their corresponding non-trivial charges. This has indeed been recently shown in \cite{Altavista:2026aaauw}, which we now follow. The existence of these branes can be established easily by their construction as non-trivial gauge bundles, in analogy with those of the 10d supersymmetric theories, as follows. The complete global structure of the gauge group of the theory is \cite{Fraiman:2023cpa}
\beqa
\frac{Spin(16)\times Spin(16)}{\IZ_2}\rtimes \IZ_2\, .
\eeqa
The $\IZ_2$ in the quotient removes the $Spin(16)\times Spin(16)$ bi-spinors of one given overall chirality, and the $\IZ_2$ in the semidirect product exchanges the two $Spin(16)$ factors.
  
This shows that the theory contains a $\IZ_2$-valued 7-brane, with monodromy on the $\S^1$ around it given by the $\IZ_2$ exchanging the two $Spin(16)$ factors (in analogy with the 7-brane of the $E_8\times E_8$ theory). Also, it contains a $\IZ_2$-valued 6-brane, which is the $\Z_2$-monopole bundle on the $\IS^2$ around it, for the $\IZ_2$ in the quotient of the gauge group (in analogy with the 6-brane of the $Spin(32)/\IZ_2$ theory). There is also a $\IZ_2$-valued 4-brane, described by an $SO(16)\times SO(16)$ gauge bundle over the $\IS^4$ around it with instanton numbers $(+1,-1)$ (in analogy with the 4-brane of the $E_8\times E_8$ theory). Finally there is a $\IZ$-valued 0-brane, described by a gauge bundle over the $\IS^8$ around it with $\int_{\IS^8}\tr F^4=n$, possible because the $SO(16)$ gauge factors\footnote{Because of the $\IZ_2$ exchanging both factors, there is only one kind of such 0-brane.} have non-trivial quartic Casimir. The 0-brane is the boundary of the fundamental string, by arguments isomorphic to those in \cite{Polchinski:2005bg} for the $Spin(32)/\IZ_2$ theory.

This result supports our proposal that a charged non-supersymmetric $p$-brane of the 10d supersymmetric heterotic theory, upon reaching the heterotic junction, turns into the corresponding $p$-brane of the $SO(16)\times SO(16)$ theory, and escapes through the corresponding branch. 

Let us now consider the implications for the heterotic domain wall, when effectively described in terms of this junction. The fact that in the junction the $p$-brane of a 10d supersymmetric heterotic escapes into the $SO(16)\times SO(16)$ branch, implies that in the domain wall picture the $p$-brane ends in the domain wall, as in Figure \ref{fig:crossing-brane2}c. This is depicted in Figure \ref{fig:crossing-brane-several}b. The boundary of the $p$-brane of the $SO(16)\times SO(16)$ branch effectively works as the $(p-1)$-brane defect on the domain wall volume, because it corresponds to the boundary of the $p$-brane in the corresponding supersymmetric heterotic branch.

%%%%%%%%%%%%
%%%%%%%%%%%%

Hence we have a satisfactory picture of the heterotic domain wall in terms of the heterotic junction, providing insights regarding the propagation of 10d fields and branes across the wall. One may object that the junction actually does not describe a cobordism between the two supersymmetric heterotic theories, because of the non-compactness of the additional $SO(16)\times SO(16)$ branch. This is actually correct, but our discussion above is a good warmup for a more precise version of the correspondence between the junction and domain wall which will be discussed in the next section. 

\subsubsection{Compact $SO(16)\times SO(16)$ branch}
\label{sec:capped-junction}

\begin{figure}[htb]
\begin{center}
\includegraphics[scale=.37]{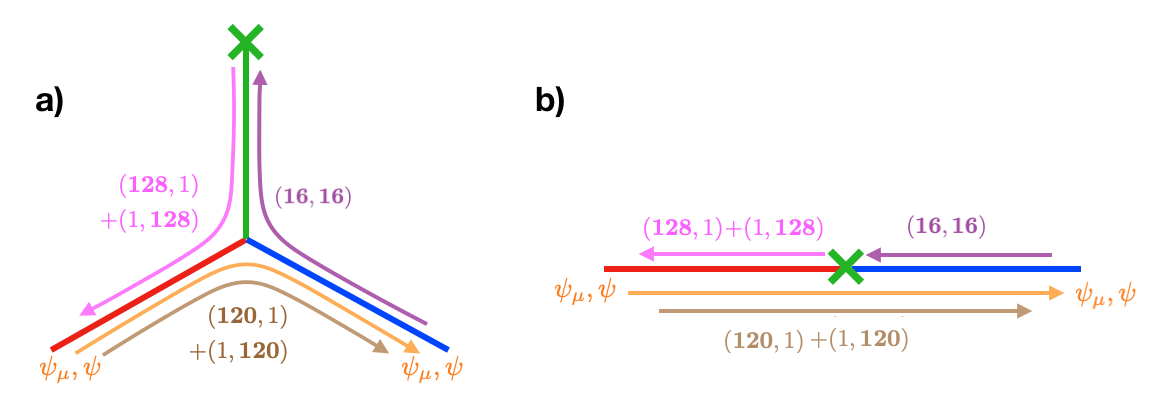}
\caption{\small (a) The heterotic junction with an ETW boundary (green cross) on the $SO(16)\times SO(16)$ branch, effectively putting the latter on an interval. The 10d chiral fields have a consistent chiral flow until they hit the ETW boundary, which gaps the chiral non-anomalous set of fields of the $SO(16)\times SO(16)$ theory. (b) After shrinking the $SO(16)\times SO(16)$ interval and stacking the ETW boundary with the 9d junction, the configuration describes a domain wall (green cross) between the two 10d supersymmetric heterotics.}
\label{fig:junction-variant}
\end{center}
\end{figure}

In this section we consider a modification of the heterotic junction in which we consider the 10d $SO(16)\times SO(16)$ branch to be described by an interval, i.e. it is bounded by an ETW boundary, see Figure \ref{fig:junction-variant}a. We will refer to this as a `capped heterotic junction'. The motivation to consider this setup is to allow for the junction configuration to actually correspond to a cobordism between just the two 10d supersymmetric heterotics. This becomes manifest by collapsing the interval in which the $SO(16)\times SO(16)$ lives to stack the ETW boundary with the 9d junction configuration, see Figure \ref{fig:junction-variant}b. Hence, the capped heterotic junction provides a definition of a heterotic domain wall.

%%%%%%%%%%%%
%%%%%%%%%%%%

We should note that, even though the ETW boundary for the $SO(16)\times SO(16)$ theory is a prediction of the cobordism conjecture, its microscopic description is not known. This is clearly due to the fact that it does not correspond to a BPS configuration, and that the need to gap 10d chiral field content requires it to be at strong coupling (so its description is beyond the TMF context, where in fact worldsheet cobordisms for this theory are obstructed by a non-trivial $\Z_3$ TMF charge \cite{Tachikawa:2024ucm}). We will therefore mainly focus on  model-independent topological properties of such ETW configuration, and their interplay with the topological properties of the heterotic domain wall.

For instance, regarding the 10d fields, the gapping of the 10d chiral fields in the heterotic domain wall, c.f. section \ref{sec:spacetime-10dfields}, is associated to the gapping of the 10d chiral non-anomalous set of fields of the $SO(16)\times SO(16)$ theory at its ETW boundary in the capped heterotic junction. 

Similarly, let us consider  the behavior of branes in the heterotic domain wall realized in terms of a capped heterotic junction. Recall from section \ref{sec:spacetime-branes-nonsusy} that non-supersymmetric $p$-branes of the 10d supersymmetric theories end on the domain wall because they can escape into the $SO(16)\times SO(16)$ branch in the junction. In the capped version of the heterotic junction, this requires that those branes must end on the ETW brane of the $SO(16)\times SO(16)$ theory. This requires that this ETW brane supports the corresponding gauge fields, as discussed before. Alternatively, the ETW boundary may deflect such branes along its volume; such configurations, after shrinking the $SO(16)\times SO(16)$ interval so that the capped heterotic junction turns into the domain wall configuration, imply that the heterotic domain wall deflects those branes along its volume, as also discussed previously.

Although these relations may be viewed as straightforward, this direct link between ETW boundaries and domain walls via junctions is a powerful concept, which can lead to novel insights. In the next section we show that the link is actually a one-to-one correspondence. 

\subsection{The 10d $SO(16)\times SO(16)$ theory ETW boundary from the domain wall}
\label{sec:so16so16-branch-etw}

In the previous section we have shown that the structure of an ETW boundary for the $SO(16)\times SO(16)$ theory determines that of the domain wall between the two 10d supersymmetric heterotics. In this section we discuss the reverse relation.

%%%%%%%%%%%%
\begin{figure}[htb]
\begin{center}
\includegraphics[scale=.4]{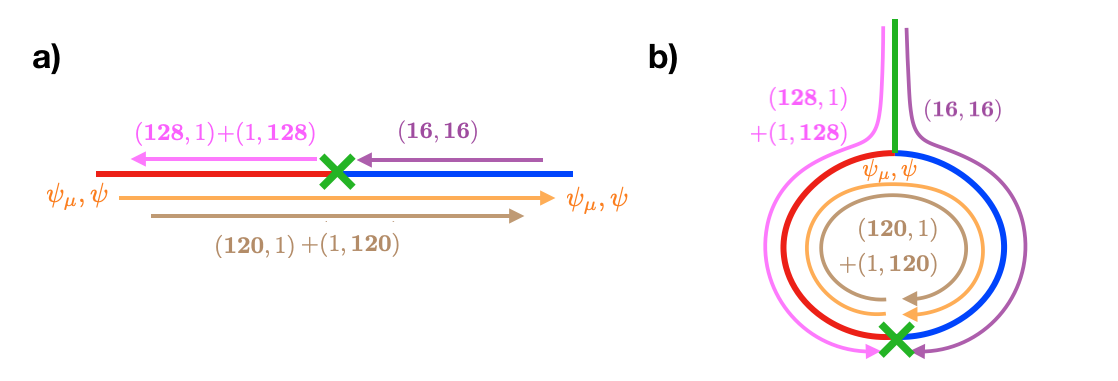}
\caption{\small (a) The domain wall between the two 10d supersymmetric heterotic theories. (b) By combining the two 10d supersymmetric theories into a trivalent heterotic junction, the configuration turns into an ETW boundary for the $SO(16)\times SO(16)$ theory.}
\label{fig:etw-junction}
\end{center}
\end{figure}
%%%%%%%%%%%%

This is pictorially depicted in Figure \ref{fig:etw-junction}. One may take a heterotic domain wall and combine the two 10d supersymmetric theories using a trivalent junction, to obtain a network with the $SO(16)\times SO(16)$ theory as the only non-compact branch. Equivalently, one may start with a trivalent heterotic junction and combine together the two supersymmetric heterotics with each other via a heterotic domain wall. These configurations provide an effective ETW boundary for the 10d $SO(16)\times SO(16)$ heterotic.

This effective ETW configuration for the $SO(16)\times SO(16)$ theory is determined by the existence of the domain wall configuration, so the topological properties of the latter determine those of the former. For instance, the gapping of 10d chiral fields of the $SO(16)\times SO(16)$ theory is directly related to that occurring for the mismatched chiral fields in the heterotic domain wall, c.f. section \ref{sec:spacetime-10dfields}. Also, we may consider the different $p$-branes of the $SO(16)\times SO(16)$ theory, built in section \ref{sec:spacetime-branes-nonsusy}. Upon reaching the junction, these branes turn into the corresponding non-supersymmetric $p$-branes in one or the other supersymmetric theory. When they reach the heterotic domain wall, these branes can either end there or be deflected in some direction along its 9d volume. Hence, the fate of these branes in the effective $SO(16)\times SO(16)$ ETW brane configuration is directly determined by their fate in the heterotic domain wall configuration.

This very direct relation between ETW branes, junctions and domain walls extends beyond this particular case of the 10d non-tachyonic heterotics, and leads to similar relations relating non-trivial cobordisms of other string theories. In fact we will see a particular application in the construction of domain walls between 10d tachyonic heterotics in section \ref{sec:walls-trivial-tmf}.

\section{Interfaces between two non-supersymmetric heterotics}
\label{sec:interface_non-susy}

In the previous sections, we characterized the $1d$ gauging interface interpolating between the two CFTs underlying the two supersymmetric heterotic theories. These theories are related to the non-supersymmetric ones through fermionization of their internal CFTs. From a CFT perspective, this suggests the existence of $1d$ topological interfaces implementing this fermionization procedure and describing the interpolation from the supersymmetric theories to the non-supersymmetric ones. In this section, we provide an explicit construction of such interfaces.

Moreover, in \cite{Altavista:2026aaa}, a classification of the $\Z_2$ symmetries of the fermionic theories arising from symmetries of their bosonic parent theories was provided. Orbifolding with respect to these symmetries allows to establish direct connections among different fermionic theories. These relations can also be implemented by $1d$ gauging interfaces, analogous to the one connecting the two supersymmetric theories. Together with the fermionization interfaces, they provide a broader network of topological interfaces relating the internal CFTs of the supersymmetric and non-supersymmetric heterotic theories.

\subsection{The fermionization interface}
\label{sec:fermionization-interface}

Let us consider a bosonic two-dimensional CFT $A$ admitting a non-anomalous $\Z_2$ global symmetry generated by an element $g$. Denoting by $\mathcal{H}^{A}$ and $\mathcal{H}^{A}_{g}$ the untwisted and $g$-twisted Hilbert spaces, respectively, we can decompose these spaces according to the eigenvalues of $g$ in the following way 
\begin{equation}
    \mathcal{H}^{A}=S\oplus T \, ,
    \qquad
    \mathcal{H}^{A}_{g}=U\oplus V \, ,
    \label{eq:bosonic_STUV}
\end{equation}
where $S$ and $U$ contain the states that are even under $g$, while $T$ and $V$ contain the states that are odd.

Since the $\Z_2$ symmetry is non-anomalous, it can be gauged, giving rise to the orbifold theory
\begin{equation}
    D=A/\langle g\rangle \, .
\end{equation}
The latter is equipped with a quantum $\Z_2$ symmetry generated by $\widehat g$, whose gauging reproduces the original theory $A$. The decomposition of the untwisted and twisted Hilbert spaces of $D$ is given by
\begin{equation}
    \mathcal{H}^{D}=S\oplus U \, ,
    \qquad
    \mathcal{H}^{D}_{\widehat g}=T\oplus V \, ,
\end{equation}
where $S$ and $T$ are even under $\widehat g$, while $U$ and $V$ are odd.

Besides the ordinary orbifold construction, the presence of a non-anomalous $\Z_2$ symmetry allows us to construct a fermionic theory starting from $A$. This is achieved by first placing the bosonic theory $A$ on a spin manifold $(\Sigma,\rho)$, then stacking it with a topological $\Z_2$-symmetric spin phase $q$ and subsequently gauging the diagonal combination of the original $\Z_2$ symmetry and the $\Z_2$ symmetry of the theory $q$\footnote{This invertible spin phase $q$ can be realized as
the stacking of two Arf theories, with its additional
$\Z_2$ symmetry acting as fermion parity on only one of
the two factors. This symmetry should be distinguished
from the total fermion parity of $q$, which acts
simultaneously on both Arf factors.}. We denote the resulting fermionic theory by
\begin{equation}
    F^A    =    \left( \, A\times q \, \right)  / \Z_2^{diag}   \, .
    \label{eq:general_fermionization_A}
\end{equation}
At the level of the partition functions, this fermionization prescription is implemented by summing over the common $\Z_2$ background gauge field of the two theories $A$ and $q$. The resulting spectrum can be decomposed into eigenvalues of the $\Z_2$ fermion parity symmetry as shown in Table \ref{tab:fermionization_spectra}.

\begin{table}[htbp]
    \centering
    \begin{tabular}{|*{3}{>{\centering\arraybackslash}m{1.2cm}|}}
        \hline
        & \multicolumn{2}{c|}{$F^A$} \\
        \hline
        $(-1)^F$ & NS & R \\
        \hline
        $+1$ & $S$ & $T$ \\
        \hline
        $-1$ & $V$ & $U$ \\
        \hline
    \end{tabular}
    \hspace{1.5cm}
    \begin{tabular}{|*{3}{>{\centering\arraybackslash}m{1.2cm}|}}
        \hline
        & \multicolumn{2}{c|}{$F^D$} \\
        \hline
        $(-1)^F$ & NS & R \\
        \hline
        $+1$ & $S$ & $U$ \\
        \hline
        $-1$ & $V$ & $T$ \\
        \hline
    \end{tabular}
    \caption{Organization of the NS and R sectors of the fermionic 
    theories obtained by fermionizing $A$ and $D$ through stacking 
    with the invertible spin phase $q$ and gauging the diagonal 
    $\Z_2$ symmetry.}
    \label{tab:fermionization_spectra}
\end{table}
An analogous construction can be performed starting from the theory $D$ and using its quantum $\Z_2$ symmetry:
\begin{equation}
    F^D    =    \left( \, D\times q \, \right)  / \hat{\Z}_2^{diag}   \, .
    \label{eq:general_fermionization_D}
\end{equation}
The two fermionic theories obtained through these constructions are related by the stacking of an additional Arf theory:
\begin{equation}
   F^D\simeq F^A\times T_{\mathrm{Arf}}     \, .
    \label{e:Arf_stack}
\end{equation}
As we can read from Table \ref{tab:fermionization_spectra}, the two fermionic theories have identical NS sectors and differ only by a reversal of the fermion parity on the states coming from the R sector. 

Notice that, in the convention adopted here, fermion parity in $F^A$ can be identified with the quantum $\hat{\Z}^{diag}_2$ symmetry arising from the gauging of the diagonal symmetry of $A \times q$. Consequently, by the gauging-regauging mechanism, gauging this quantum symmetry reproduces the intermediate theory
\begin{equation}
    F^A/\hat{\Z}^{diag}_2    \simeq A\times q \, .
\end{equation}
Since $q$ is an invertible spin phase of order two, the original bosonic theory $A$ can be recovered by stacking an additional copy of $q$, with both copies coupled to the same $\Z_2^{diag}$ background gauge field, so that their topological contributions cancel.

At this point, we would like to formulate the fermionization procedure in terms of a topological interface $\mathcal{I}_{A|F^A}$ interpolating between the bosonic theory $A$ and its fermionization $F^A$. Since the construction in \eqref{eq:general_fermionization_A} involves two consecutive operations, we can construct the corresponding interface in two steps. The first step is described by the elementary interface $\mathcal{K}_A^q$ that implements the stacking of the invertible spin phase $q$ giving rise to an intermediate region filled by the theory $A\times q$. The second step is described by the topological gauging interface $\mathcal{G}_{\Z_2}$, which implements the half-gauging of the diagonal $\Z^{diag}_2$ symmetry of the intermediate theory. The resulting configuration is schematically represented as
\begin{equation}
    A
    \xrightarrow{\ \mathcal{K}_A^q\ }
   \, \left(  A\times q \right) \, 
    \xrightarrow{\ \mathcal{G}_{\Z_2}\ }
    F^A \, .
    \label{e:fermionization_interface_two_steps}
\end{equation}
The fermionization interface is obtained by fusing together the two interfaces implementing the two single steps
\begin{equation}
    \mathcal{I}_{A|F^A}    =    \mathcal{K}_A^q\otimes\mathcal{G}_{\Z_2}    \, .
    \label{e:fermionization_q_interface}
\end{equation}
Let us first consider the interface $\mathcal{K}_A^q$ interpolating between the theories $A$ and $A\times q$. Since $q$ is purely topological, its stacking does not modify the local stress tensor of $A$. The interface can therefore be constructed as
\begin{equation}
    \mathcal{K}_A^q
    =
    \mathcal{I}_{A|A}\boxtimes\mathcal{K}^q \, ,
\end{equation}
where $\mathcal{K}^q$ denotes a topological boundary condition of the invertible spin phase $q$ and $\mathcal{I}_{A|A}$ is the trivial interface. The symbol $\boxtimes$ denotes the external tensor product, namely it combines two interfaces acting on different theories. Given the definition of $q$ in terms of two Arf theories, its boundary condition can support two Majorana zero modes. In particular, we can choose a boundary condition that gaps these fermionic degrees of freedom by breaking the additional $\Z_2$ symmetry of $q$ while preserving its total fermion parity \cite{Prakash:2020tmy}. The fusion of this interface with its orientation reversal reproduces the transparent interface of $A$,
\begin{equation}
    \mathcal{K}_A^q\otimes\overline{\mathcal{K}}_A^q
    \simeq \mathcal{I}_{A|A} \, .
\end{equation}
From this fusion rule, we extract the quantum dimension
\begin{equation}
    \langle \mathcal{K}_A^q \rangle 
    =
    \sqrt{\langle \mathcal{I}_{A|A} \rangle }
    =1 \, .
\end{equation}

Let us move now to the construction of the gauging interface $\mathcal{G}_{\Z_2}$ implementing the gauging of the diagonal $\Z_2^{diag}$ symmetry of $A \times q$. Let us denote by $gh$ the generator of this diagonal symmetry, where $g$ is the generator of the $\Z_2$ symmetry of $A$ and $h$ is the generator of the additional $\Z_2$ symmetry of $q$. In analogy with what we did in section \ref{sec:interface-topoalg-voa} to construct the gauging interface between the two bosonic theories $V^{D^+_{16}}$ and $V^{E_8 \oplus E_8}$, we can introduce the algebra object
\begin{equation}
    \mathcal{A}^{diag} = \mathcal{L}_e \oplus \mathcal{L}_{gh} \, ,
\end{equation}
and fill one half of spacetime with a sufficiently fine network of lines supporting the algebra object $\mathcal{A}^{diag}$. The interface $\mathcal{G}_{\Z_2}$ defines the boundary of the gauged region supporting the appropriate topological junctions at which the network can terminate.

The fusion of $\mathcal{G}_{\Z_2}$ with its orientation reversal gives
\begin{equation}
    \mathcal{G}_{\Z_2}
    \otimes
    \overline{\mathcal{G}}_{\Z_2}
    \simeq
    \mathcal{A}^{diag} \, .
\end{equation}
Since the two invertible lines contributing to $\mathcal{A}^{diag}$ have quantum dimension one, we obtain
\begin{equation}
    \langle \mathcal{G}_{\Z_2} \rangle \, =\sqrt{2} \, .
    \label{e:q_gauging_dimension}
\end{equation}
Combining this gauging interface with the one implementing the stacking of $q$ as in \eqref{e:fermionization_q_interface}, we obtain the following quantum dimension for the total interface $\mathcal{I}_{A \vert F^A}$:
\begin{equation}
    \langle\mathcal{I}_{A \vert F^A} \rangle \, = \, \langle \mathcal{K}_A^q  \rangle  \, \langle \mathcal{G}_{\Z_2} \rangle \, = \, \sqrt{2} \, . 
\end{equation}

The relation \eqref{e:Arf_stack} between the two fermionized theories, obtained from A and D, implies the existence of a further topological interface,
\begin{equation}
    \mathcal{K}^{\mathrm{Arf}}
    :
    F^A\longrightarrow F^D
    \simeq F^A\times T_{\mathrm{Arf}} \, .
\end{equation}
In contrast to the interface implementing the stacking of $q$, this interface implements the stacking of a single Arf theory, then it necessarily supports a single Majorana zero mode. Fusing it with the orientation reversal interface produces two Majorana modes, leading to
\begin{equation}
    \langle  \mathcal{K}^{\mathrm{Arf}} \rangle ^2 = 2 \, ,
\end{equation}
then the quantum dimension of $ \mathcal{K}^{\mathrm{Arf}}$ is $\sqrt{2}$. 

Notice that, since both the stacking of the invertible spin phase $q$
and the half-gauging of the diagonal $\Z_2$ symmetry
preserve the stress tensor, the resulting fermionization
interface $\mathcal{I}_{A|F^A}$ is topological. 

Let us now describe how the interface $\mathcal{I}_{A \vert F^A}$ acts in the Hilbert space to map the spectrum of the bosonic theory $A$ into the spectrum of $F^A$. Up to the fermionization procedure, the resulting theory possesses a global $\Z_2^F$ symmetry generated by fermion parity $(-1)^F$\footnote{With our choice of conventions for the fermionization procedure, this symmetry plays the role of the quantum symmetry, acting with a sign minus on states coming from the $g$-twisted sector of the parent bosonic theory A.}. Using this symmetry, the NS and R sectors can be understood as the Hilbert spaces obtained by quantizing the theory on a spatial circle in the presence of a trivial and a non-trivial background holonomy for $\Z_2^F$, respectively.  In this sense, the R sector can be regarded as the $(-1)^F$-twisted sector of the theory. Since the background gauge field is not dynamical, fermion parity remains a global symmetry. In the language of TDLs, while the states in the NS sector correspond to local operators, the states in the R sector correspond to twist operators attached to an outgoing topological defect line $\mathcal{L}_{(-1)^F}$. 

\begin{figure}[h!]
    \centering
    \includegraphics[width=0.8\linewidth]{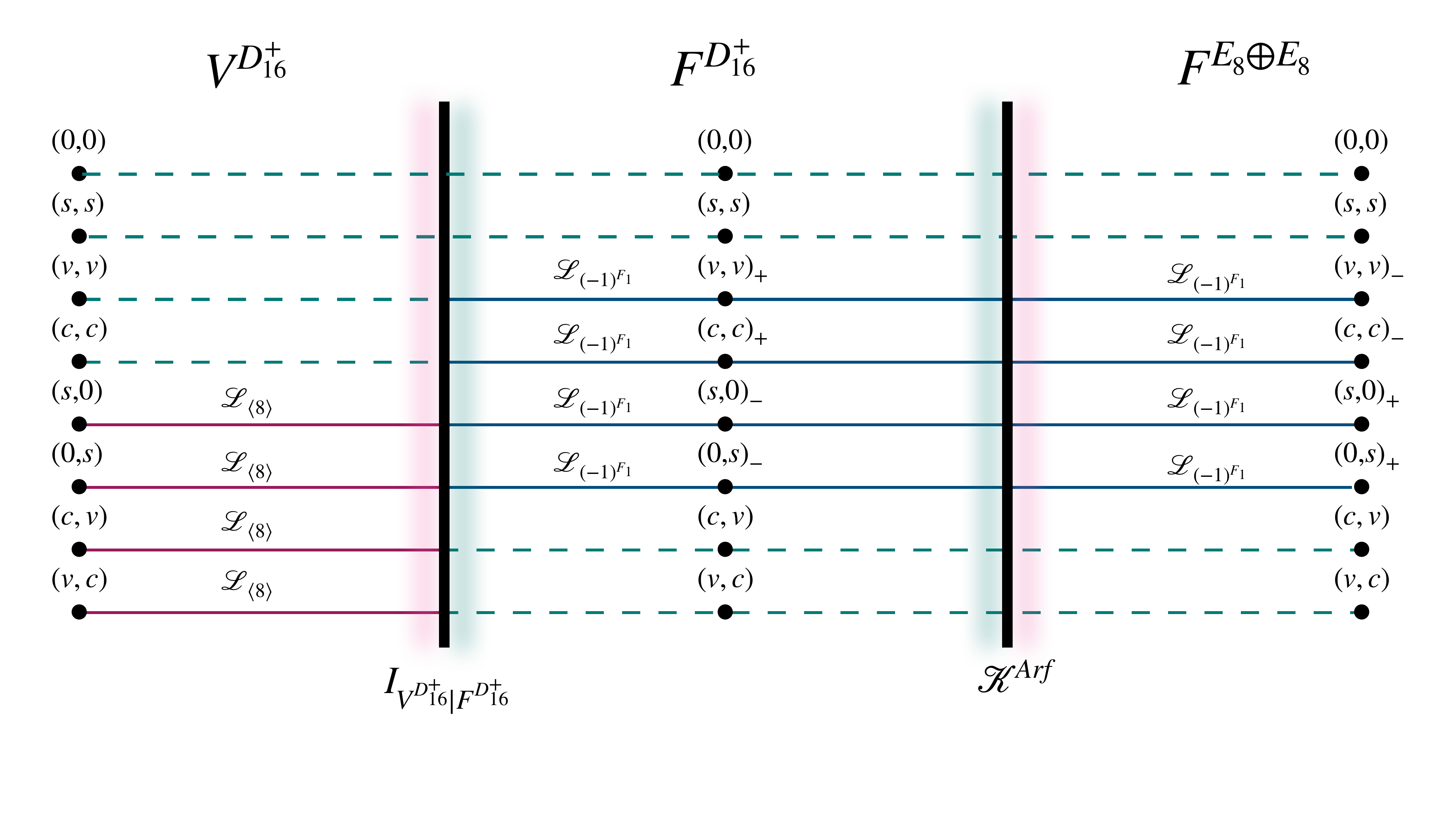}
    \caption{Reorganization of the spectrum of the bosonic theory $V^{D^+_{16}}$ across the fermionization interface $\mathcal{I}_{V^{D^+_{16}} \vert F^{D^+_{16}}}$. The subscript $\pm$ on the modules contributing to the R sector of $F^{D^+_{16}}$ indicates their eigenvalue under the fermion parity operator. Stacking the interface $\mathcal{K}^{\mathrm{Arf}}$ we obtain the fermionic theory $F^{E_8 \oplus E_8}$, which differs from $F^{D^+_{16}}$ only by a reversal of fermion parity in the R sector. }
    \label{fig:fermionization_interface}
\end{figure}

When an operator of the theory $A$ crosses the interface and passes to the fermionic theory $F^A$, it emerges attached either to the trivial line or to the fermion-parity defect line $\mathcal{L}_{(-1)^F}$, depending on the sector to which it belongs in the original bosonic theory. In particular, local operators that are even/odd under the bosonic $\Z_2$ symmetry generated by $g$ emerge attached to the trivial line and to the fermion-parity line, respectively, thus belonging to the NS and R sectors of $F^A$. Since $\Z_2^F$ plays the role of the quantum symmetry arising from the diagonal gauging, both sets of operators are even under fermion parity. On the other hand, even/odd operators belonging to the $g$-twisted sector of $A$ emerge attached to the fermion-parity line and to the trivial line, respectively, thus belonging to the R and NS sectors of $F^A$. Both sets of operators are odd under the quantum symmetry $\Z_2^F$.
Let us now apply this construction to the two bosonic theories $A \equiv V^{D^+_{16}}$ and $D \equiv V^{E_8\oplus E_8}$, whose gauging relation has been described in section \ref{sec:interface-topoalg-voa}. Using the fermionization prescription summarized in Table \ref{tab:fermionization_spectra}, we obtain
\begin{equation}
    F^A \equiv F^{D^+_{16}} \simeq \overline{(D_8)_1}^{\,2}\times T_{\mathrm{Arf}} \, \, ,
    \qquad F^D \equiv F^{E_8 \oplus E_8} \simeq \overline{(D_8)_1}^{\,2} \, .
\end{equation}
The corresponding fermionization interfaces have quantum dimension $\sqrt{2}$ and preserve the common affine subalgebra $\hat{so}(16)_1\oplus \hat{so}(16)_1$. As expected, the two resulting fermionic theories are connected by the interface $\mathcal{K}^{\mathrm{Arf}}$, also having quantum dimension $\sqrt{2}$.  In Figure \ref{fig:fermionization_interface}, we illustrate the reorganization of the spectrum of the bosonic theory $V^{D^+_{16}}$ upon crossing the fermionization interface, followed by the stacking of an additional Arf theory, implemented by the elementary interface $\mathcal{K}^{\mathrm{Arf}}$, which leads to the spectrum of the fermionic theory $F^{E_8\oplus E_8}$.

The same procedure can be used to construct the topological interfaces implementing fermionization with respect to any of the non-anomalous $\Z_2$ symmetries of the two bosonic theories $V^{D^+_{16}}$ and $V^{E_8\oplus E_8}$ classified in \cite{BoyleSmith:2023xkd}. For each bosonic theory, there are four distinct conjugacy classes of non-anomalous $\Z_2$ symmetries, whose corresponding fermionizations reproduce the entire set of internal sectors of the ten-dimensional non-supersymmetric heterotic string theories. In particular, the non-supersymmetric heterotic theories referred to in the literature as E-type theories \cite{Baykara:2026vdc,Altavista:2026brr}, namely those with gauge groups $E_8\times SO(16)$, $[E_7\times SU(2)]^2$, $(E_8)_2$ and $SO(16)\times SO(16)$, arise from fermionizations of $V^{E_8\oplus E_8}$, while the D-type theories, with gauge groups $SO(32)$, $SO(24)\times SO(8)$, $SU(16)\times U(1)$ and $SO(16)\times SO(16)$, arise from fermionizations of $V^{D^+_{16}}$. As we shown above, the tachyon-free $SO(16)\times SO(16)$ heterotic theory is special as it belongs to both classes. This is due to the fact that all the other fermionic theories underlying the internal sectors of the non-supersymmetric heterotics are self-dual under the stacking of the Arf, for the internal sector of $SO(16) \times SO(16)$, the two theories $F^{D^+_{16}}$ and $F^{E_8 \oplus E_8}$ are different.

\subsection{$\Z_2$-gauging interface between two fermionic theories}
\label{sec:interface-two-fermionic}

In the previous subsection, we described how we can connect the internal sectors, $32 \psi$, of the supersymmetric heterotic theories with the internal sectors of the non-supersymmetric ones through topological interfaces implementing fermionization. In this subsection, we will show how to connect the various non-supersymmetric theories through topological gauging interfaces implementing $\Z_2$ orbifolds, in analogy with the one connecting $V^{D^+_{16}}$ and $V^{E_8\oplus E_8}$. The $\Z_2$ symmetries that can be used to implement these connections are among those classified in \cite{Altavista:2026aaa}, obtained by lifting the $\Z_2$ symmetries of the two bosonic theories to the fermionic ones. 

Let us start with a concrete example and consider the internal sector of the non-supersymmetric $SO(32)$ heterotic theory, coming from the fermionization of the bosonic theory $V^{D^+_{16}}$ with respect to the representative symmetry denoted by $\langle 0 \rangle_1$ in \cite{BoyleSmith:2023xkd}. The spectrum of this theory decomposes in terms of affine modules of the current algebra $so(32)_1$ in the following way
\begin{equation}
    \mathcal{H}_{NS} = (0)_+ \oplus (v)_- \, ,
    \qquad
    \mathcal{H}_R = (s)_+ \oplus (c)_- \, ,
\end{equation}
where the subscript $\pm$ indicates the eigenvalue under fermion parity. 

This theory admits a $\Z_2$ symmetry generated by the element $\widehat{h}'_2$ (in the notation of \cite{Altavista:2026aaa}) that acts trivially on the $so(32)_1$ Cartan currents and by multiplication by the $U(1)$ phase $e^{2\pi i x\cdot k}$ on the vertex operators $\mathcal{V}_k$ with momenta in the lattice $D_{16}^{\ast}$, with $x= \frac{1}{2} (1,1,1,1,1,1,1,1,0,0,0,0,0,0,0,0) \in \IR^{16}$. This symmetry preserves a subalgebra isomorphic to $so(16)_1\oplus so(16)_1$. We can then decompose the untwisted and the $\widehat{h}'_2$-twisted sectors in terms of affine modules of this preserved algebra and determine the action of the symmetry itself also in the $\widehat{h}'_2$-twisted sector. Notice that, since we are dealing with a fermionic theory, both the untwisted and the $\widehat{h}'_2$-twisted sectors are further decomposed into NS and R sectors. While the states in the NS sector of the $\widehat{h}'_2$-twisted Hilbert space correspond to endpoint operators of the TDL $\mathcal{L}_{\hat{h}'_2}$, the states in its R sector correspond to endpoint operators of the composite TDL $\mathcal{L}_{(-1)^F \hat{h}'_2}= \mathcal{L}_{(-1)^F} \mathcal{L}_{\hat{h}'_2}$, given by the fusion of the two lines $\mathcal{L}_{(-1)^F}$ and $\mathcal{L}_{\hat{h}'_2}$. 

Upon implementing the orbifold projection, the states that are even under $\hat{h}'_2$,  both in the untwisted and in the twisted sector, contribute to the NS and R sectors of the orbifold theory $32\psi/\Z_2$. On the other hand, the states that are odd under $\hat{h}'_2$ emerge attached to the TDL supporting the non-trivial generator of the quantum $\Z_2$ symmetry in the NS sector, and to its fusion with the fermion-parity line in the R sector. The resulting theory reproduces the spectrum of the internal sector, $(E_8)_1 \times 16 \psi$, of the non-supersymmetric $E_8 \times SO(16)$ heterotic theory. We summarize in Table \ref{t:spectrum_32psi_e8_16psi} the distribution of the various irreducible modules of the $so(16)_1 \oplus so(16)_1$ subalgebra in the different sectors of the parent and the orbifold theory.

\begin{table}[h!]
    \centering
    \begin{tabular}{|c|c|c|c|c|}
\hline
\multicolumn{5}{|c|}{\textbf{Theory $32 \psi$} } \\
\hline
& \multicolumn{2}{|c|}{\textbf{Untwisted sector} } & \multicolumn{2}{|c|}{\textbf{$\hat{h}'_2$-twisted sector} }\\
\hline
$(-1)^F$ & NS & R   & NS & R \\ \hline
+1 & $(0,0)_+ \oplus (v,v)_-$ & $ (s,c)_+ \oplus (c,s)_-$ &  $(s,0)_{+} \oplus (c,v)_{-}$ & $ (0,c)_{+} \oplus (v,s)_{-}$ \\ \hline
-1 & $(v,0)_- \oplus (0,v)_+$ &  $(s,s)_+ \oplus (c,c)_-$ &  $(c,0)_{-} \oplus (s,v)_{+}$ &  $(0,s)_{+} \oplus (v,c)_{-}$  \\ \hline
\end{tabular}
\par\vspace{0.5cm}

 \begin{tabular}{|c|c|c|c|c|}
        \hline
        \multicolumn{5}{|c|}{\textbf{Theory $32 \psi/ \Z_2$}} \\
        \hline
        & \multicolumn{2}{c|}{\textbf{Untwisted sector}}
        & \multicolumn{2}{c|}{\textbf{$Q$-twisted sector}} \\
        \hline
        $(-1)^F$ & NS & R & NS & R \\
        \hline
        +1 & $(0,0)_+ \oplus (s,0)_-$ 
           & $(s,c)_+ \oplus (0,c)_-$ 
           & $(v,v)_+ \oplus (c,v)_-$ 
           & $(c,s)_+ \oplus (v,s)_-$ \\
        \hline
        -1 & $(0,v)_+ \oplus (s,v)_-$ 
           & $(s,s)_+ \oplus (0,s)_-$ 
           & $(v,0)_+ \oplus (c,0)_-$ 
           & $(c,c)_+ \oplus (v,c)_-$ \\
        \hline
    \end{tabular}
    \caption{Spectra of the fermionic theories $32 \psi$ and $32 \psi / \Z_2 \simeq (E_8)_1 \times 16 \psi$, decomposed into representations of the preserved subalgebra $so(16)_1 \oplus so(16)_1$. The subscripts $\pm$ denote the eigenvalues of $\hat{h}'_2$ in the theory $32 \psi$ and of the generator of the $\Z_2$ quantum symmetry in its orbifold $32 \psi / \Z_2$, respectively.}
    \label{t:spectrum_32psi_e8_16psi}
\end{table}

Let us now describe the gauging interface implementing this orbifold construction, in analogy with what we did for the two parent bosonic theories in section \ref{sec:interface-topoalg-voa}. We can introduce the algebra object
\begin{equation}
    \mathcal{A}=\mathcal{L}_e\oplus\mathcal{L}_{\hat{h}'_2} \, ,
\end{equation}
and fill one half of spacetime with a sufficiently fine network of lines supporting this object. The gauging interface $\mathcal{I}_{32\psi \vert E_{8,1} \times 16 \psi}$ defines the boundary of the gauged region supporting the appropriate topological junctions at which the network can terminate. 

\begin{figure}[h!]
    \centering
    \includegraphics[width=1.0\linewidth]{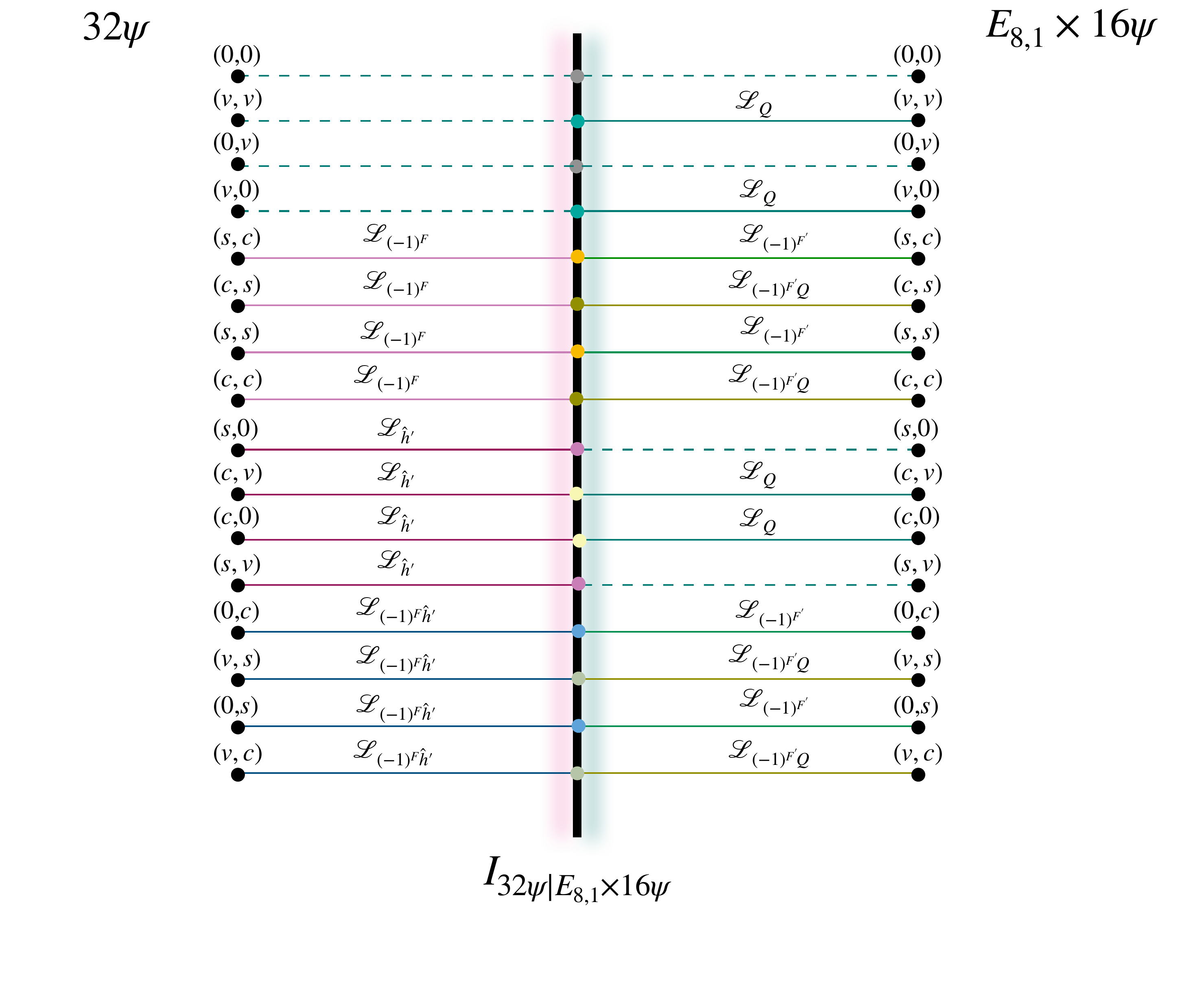}
    \caption{Reorganization of the spectra of the untwisted and twisted sectors of the two fermionic theories $32\psi$ and $E_{8,1}\times 16\psi$ across the topological gauging interface $\mathcal{I}_{32\psi \vert E_{8,1}\times 16\psi}$.}
    \label{fig:gaiging_fermionic}
\end{figure}

In contrast to the bosonic case, we now also have to take into account the TDLs supporting fermion parity on the two sides of the interface. Since the gauging preserves fermion parity, the interface admits a topological junction allowing the fermion-parity line to pass through it:
\begin{equation}
    \mathcal{L}_{(-1)^F } \, \mathcal{I}_{32\psi \vert E_{8,1} \times 16 \psi} \, = \, \mathcal{I}_{32\psi \vert E_{8,1} \times 16 \psi} \mathcal{L}_{(-1)^{F'} }\, ,
\end{equation}
where $(-1)^{F'}$ is the fermion parity operator in the orbifold theory. This junction must be compatible with the topological junctions implementing the gauging. By combining these junctions, we can also construct the junctions involving the composite TDLs obtained by fusing the fermion-parity line with $\mathcal{L}_{\hat{h}'_2}$ on the original side of the interface, and with the TDL supporting the non-trivial generator of the quantum $\Z_2$ symmetry on the orbifold side. The quantum dimension of the gauging interface is still equal to $\sqrt{2}$. A summary of these requirements for the interface $\mathcal{I}_{32\psi \vert E_{8,1} \times 16 \psi}$, with explicit indication of all the necessary junctions supported by the interface, is given in Figure  \ref{fig:gaiging_fermionic}. 

Analogous topological interfaces connecting pairs of non-supersymmetric heterotic theories and implementing $\Z_2$ gaugings in their internal sectors can be constructed for all the connections identified in \cite{Altavista:2026aaa}. Importantly, these topological interfaces can be fused together to construct new interfaces connecting theories that are not directly related by an orbifold procedure. This shows that the entire set of ten-dimensional heterotic theories can be connected through a network of topological interfaces that implement either $\Z_2$ gaugings or fermionization/bosonization procedures in their underlying worldsheet theory. Moreover, this suggests that, in order to construct the whole web of connections among heterotic theories, it is sufficient to consider the symmetry categories generated by the invertible TDLs supporting the non-anomalous $\Z_2$ symmetries of the two parent bosonic theories and their lifts to the corresponding fermionizations, together with the fermion-parity lines of the latter.

\subsection{Walls between tachyonic heterotics from TMF worldsheet cobordisms}
\label{sec:walls-trivial-tmf}

In the previous section we have considered the 1d interfaces between bosonic and fermionic CFTs, or between two fermionic CFTs, which are associated to domain walls between a 10d supersymmetric and a non-supersymmetric heterotic theories, or between two 10d non-supersymmetric heterotic theories, respectively. In this section we briefly discuss their realization in terms of dynamical models.

A general observation is that it should straightforward to extend the techniques employed in Section \ref{sec:interface-dynamics} to these other cases. In the 3d Abelian CS picture, one should consider the common lattice of the two (spin) lattice CS theories, and regard the latter as two different anyon condensation/proliferation phases of the former. Then the techniques in \cite{Cheng:2026qax} (suitably extended to spin CS theories) provide a systematic construction of the transition theories which provide the interpolation. From the 2d perspective, it should be similarly straightforward to translate the previous 3d construction to a description in terms of 2d cosine potential pinning the bosons in the appropriate patterns. As in the case of the interface between the two bosonic CFTs, the interpolation crosses a regime in which the extra degrees of freedom become gapless, and presumably drive the core of the 9d spacetime wall to strong coupling.

For reasons discussed at the beginning of Section \ref{sec:interface-dynamics}, this is actually unavoidable for any wall involving one of the non-tachyonic heterotics. This is because their corresponding 2d worldsheet theories are in non-trivial TMF classes, and this prevents the existence of a complete worldsheet cobordism relating them to any other 2d  heterotic CFTs (either bosonic or fermionic). On the other hand, for walls separating two tachyonic heterotics the story changes and this obstruction is absent. As derived in \cite{Altavista:2026aaauw} and reviewed in appendix \ref{app:tmf}, all the tachyonic heterotic theories are in the trivial TMF class. Hence, it should be possible to describe complete worldsheet cobordisms relating any two such theories. 

We now describe an explicit construction of such worldsheet cobordism connecting two 10d tachyonic heterotics whose worldsheet theories are related by a $\Z_2$ gauging, $T_2=T_1/\Z_2$ (see \cite{Altavista:2026aaa} for an extensive discussion). This will provide a dynamical model for the 1d interface described in section \ref{sec:interface-two-fermionic}.

The construction can be described in terms of the capped heterotic junction configuration in section \ref{sec:capped-junction}, and proceeds in two steps. The first step  is to construct a junction of the kind in appendix \ref{app:junction-construction}, in which one of the branches supports the 2d CFT $T$ of the tachyonic theory $T\equiv T_1$, and the two other branches support the 2d CFTs of same tachyonic theory $T/\Z_2\equiv T_2$ and $(T\times q)/\Z_2\equiv T_2$ (modulo an Arf). There are many such junctions, as recently discussed in \cite{Altavista:2026aaauw}, based on the $\Z_2$ symmetries of fermionic theories described in \cite{Altavista:2026aaa}. The second step is to cap of one of the $T_2$ branches (say the $(T\times q)/\Z_2$ branch) by introducing an ETW brane. Namely, a version of the spontaneous supersymmetry breaking by a tachyon condensation, described in appendix \ref{app:tmf}, but localized on that specific branch. The result is that the $(T\times q)/\Z_2$ branch is lifted (or equivalently, capped off), in analogy with Figure \ref{fig:junction-variant}, leaving a worldsheet cobordism between $T=T_1$ and $T/\Z_2=T_2$. Notice that this is possible only because the lifting of the capped off branch involves explicitly a tachyon, so it corresponds to removing a branch in a trivial TMF class.

Let us describe this construction quantitatively, and start with one such junction of three tachyonic theories, built following appendix \ref{app:junction-construction}. Consider one of the decoupled Fermi multiplet $\Lambda'$ of the theory $T_2=(T\times q)/\Z_2$. We deform the theory by the superpotential
\beqa
\int d^2x \, d\theta\,\Lambda' m f(X) ({\tilde X^2}-Z)\,,
\label{supo-capping-trivial-tmf}
\eeqa
where $f(X)$ is a smooth ${\cal C}^\infty$ step function $f(X)=0$ for $X\geq0$, and $f(X)=e^{1/X}$ for $X<0$. This is analogous to (\ref{supo-trivial-tmf}), with the coordinate dependent factors to have it active only on the $(T\times q)/\Z_2$ branch. Indeed, combining (\ref{supo-capping-trivial-tmf}) with (\ref{tachikawa-supo}) the vacuum equations read
\beqa
X{\tilde X}=0\quad ,\quad {\tilde X}^2-X^2=Z\quad ,\quad f(X) ({\tilde X^2}-Z)=0\,.
\eeqa
In the ${\tilde X}\neq 0$ branch, we have $X=0$, ${\tilde X}=\pm \sqrt{Z}$, which after the orbifold lead to one branch supporting the theory $T_1=T$. In the positive $X$-branch, we have ${\tilde X}=0$, $X=+\sqrt{-Z}$, which satisfies the last constraint because $f(X)=0$ there, so it leads to one branch supporting the theory $T_2=T/\Z_2$. The negative $X$-branch, ${\tilde X}=0$, $X=-\sqrt{-Z}$, is lifted because it does not satisfy the last constraint (we have $f(X)\neq 0$ there). 

As announced, this provides an explicit construction of a complete worldsheet cobordism interpolating between the theories $T_1=T$ and $T_2=T/\Z_2$, and in particular a concrete dynamical model for the 1d interface described in section \ref{sec:interface-two-fermionic}.

\section{Conclusions}
\label{sec:conclusions}

In this work we have studied walls between 10d heterotic string theories, both in terms of 1d interfaces separating the two worldsheet theories, and from the spacetime viewpoint. We have focused on the wall between the two 10d supersymmetric heterotic theories, and also explored the extension of the results to walls involving the non-supersymmetric heterotics, including the tachyonic ones.

From the worldsheet perspective we have used 2d VOA and CFT techniques to characterize the interface as a $\Z_2$ half-gauging defect, and studied the TDLs ending on it or crossing it. We have studied the same problem from the viewpoint of the 3d Abelian CS theory, and explained that the 1d non-invertible interface is the edge of a 2d invertible duality wall between two 3d CS theories. The 3d picture admits a description in terms of two anyon condensation patterns in a common underlying theory, and also provides a nice SymTFT picture of the interface. These constructions have allowed us to provide a dynamical realization of the interpolation in terms of 3d anyon proliferation transition, or in its 2d avatar as a boson pinning scalar potential. As expected from the fact that the two theories are in different TMF classes, the worldsheet interpolation involves crossing non-compact configurations. This is in analogy with the worldsheet interpolation approach to describe the IIA/IIB wall \cite{Anastasi:2026cus}.

From the spacetime perspective we have described the behavior of the 10d fields and heterotic branes at the 9d walls separating the two theories. We have related these properties to those of the junction of the three 10d non-tachyonic heterotics, with an extra $SO(16)\times SO(16)$ branch taken to be either non-compact or capped off by an ETW configuration. This has allowed us to derive the spectrum of heterotic branes in the $SO(16)\times SO(16)$ theory, in agreement with \cite{Altavista:2026aaauw}. 

We have finally explored the extension of these techniques to walls between the supersymmetric and non-supersymmetric heterotics, or between two of the latter. From the worldsheet perspective, in the first case we have characterized the system in terms of a 1d fermionization interface between the bosonic CFT and one of its fermionizations, which we constructed in detail. In the case of fermionic theories, we have focused on those related by $\Z_2$ symmetries, in which case the 1d interface is constructed as a half-gauging defect. We have moreover explained that, in the latter case, for walls between two tachyonic heterotics, the two 2d worldsheet theories are in the same TMF class. Hence they should admit a proper worldsheet cobordism interpolating between them, which we have constructed (for two $\Z_2$-related tachyonic theories) in terms of a capped off junction of tachyonic heterotics \cite{Altavista:2026aaauw}. 

Some open questions left for future work are:

\begin{itemize}

\item An immediate future direction is to continue our exploration of the walls involving non-supersymmetric heterotics. From the worldsheet perspective, it would be useful to carry out a systematic construction of the different kinds of 1d interfaces for all possible pairs of theories, and determine their properties under fusion.

\item Similarly, from the spacetime viewpoint, an exciting open question is the interplay of walls involving non-supersymmetric heterotics with recent proposals regarding their duality webs \cite{Baykara:2026gem,Altavista:2026evd,Baykara:2026vdc,Altavista:2026brr}, and their tachyon condensation dynamics \cite{Hellerman:2007zz, Kaidi_2021,Altavista:2026aaauw}.

\item We have admittedly not studied in detail the properties of the non-compact configuration involved in the interpolations between theories in different TMF classes. It would be interesting to carry out an analysis of the resulting physics, both on the worldsheet and in spacetime, to gain further understanding of the expected appearance of a strongly coupled core, and its possible resolution in a UV complete description.

\item We have focused on walls between 10d heterotics. A promising direction is to extend the techniques to other more general CFTs, describing compactifications, to achieve a systematic characterization of worldsheet cobordisms in lower dimensional heterotic vacua, and their interplay with 1d topological defects (see e.g. \cite{Angius:2024evd, Angius:2025zlm,Angius:2025ium,Angius:2026jpv} for some recent developments).

\item Our worldsheet techniques rely heavily on the lattice formalism, which is not available for the non-supersymmetric 10d $(E_8)_2$ heterotic theory, which arises from $(E_8)_1\times(E_8)_1$ by fermionizing with respect to the $\Z_2$ exchanging the two factors. Extending our constructions to non-lattice CFTs via coset and permutation-orbifold techniques, would possibly allow to connect them with lower rank toroidal compactifications and the recent active program on string islands (see e.g. \cite{Aldazabal:2025zht,Aldazabal:2026hix,DeFreitas:2026mog} for some recent developments).

\item Finally, the Cobordism Conjecture implies the existence of walls relating widely different 10d string theories, including those with different supersymmetry structure on their worldsheets. It would be fascinating to harness worldsheet cobordisms able to change the worldsheet superalgebra and unveil these new connections (in the spirit of e.g. the lightlike tachyon condensation wall between type 0 and bosonic strings in \cite{Hellerman:2006hf}).

\end{itemize}

We hope to come back to these and other interesting questions in the near future.

%\newpage

\section*{Acknowledgments}

We are pleased to thank Edo Anastasi for collaborations in related works, and Ivano Basile, Saskia Demulder, Markus Dierigl, Bernardo Fraiman,  I\~naki Garcia-Etxebarria, Miguel Montero, Salvatore Raucci, Ignacio Ruiz, Roberto Volpato and Hao Y. Zhang for useful discussions. This work is supported through the grants CEX2020-001007-S, PID2021-123017NB-I00 and  ATR2023-145703 funded by MCIN/AEI/10.13039/501100011033 and by ERDF A way of making Europe. The work by C. A. is supported by the fellowship LCF/BQ/DFI25/13000111 from ``La Caixa'' Foundation (ID 100010434). R.A. acknowledges support from the ERC Starting Grant QGuide- 101042568- StG 2021, the Deutsche Forschungsgemeinschaft through the Collaborative Research Center 1624 “Higher Structures, Moduli Spaces and Integrability” and the Deutsche Forschungsgemeinschaft under Germany’s Excellence Strategy EXC 2121 Quantum Universe 390833306. C.W. is supported by program PIPF-2024/TEC-34293 from Comunidad de Madrid.
 
\newpage

\appendix

\section{Review of 3d Abelian Chern-Simons theories and 2d lattice CFTs}
\label{app:cs}

In this Appendix we provide some background material for 3d Abelian Chern-Simons theories and their relation to 2d CFTs described by bosonic lattices. See e.g. \cite{Moore:2019, Moore:2025tmt} for reviews and additional references.

\subsection{Abelian Chern--Simons theories}
\label{app:cs-general}

\subsubsection{General structure}
\label{app-cs-general}

A 3d Abelian Chern-Simons (CS) theory of rank $N$ contains $U(1)^N$ gauge fields $A^I$, with action
\beqa
S = \frac{1}{4\pi} \int_{M_3} K_{IJ}\, A^I \wedge dA^J\, ,
\label{eq:app-cs-action}
\eeqa
where $K$ is a symmetric, non-degenerate integer Gram matrix. It is convenient to regard $K$ as the Gram matrix of a rank-$N$ integral lattice $\Lambda$ in a basis $\{\mathbf e_I\}$, $K_{IJ}=\mathbf e_I\cdot\mathbf e_J$. If $K$ has signature $(p,q)$, the theory has chiral central charge $c=p-q$, which enters through the framing anomaly, i.e.\ through the gravitational CS counterterm.

If $\Lambda$ is \emph{even}, the action is well defined on any oriented 3-manifold, and we call the theory bosonic, or standard. If $\Lambda$ is \emph{odd}, the action is well defined only after a choice of spin structure, and the theory is a spin CS theory \cite{Belov:2005ze}. Through the correspondence of appendix~\ref{app:cs-2d}, standard (respectively spin) CS theories are related to 2d CFTs that do not (respectively do) require a spin structure, i.e.\ to bosonic (respectively fermionic) CFTs in the sense of \cite{BoyleSmith:2023xkd}. 

The theory contains Wilson lines along closed curves $C\subset M_3$,
\beqa
W_\ell(C)=\exp\Big(i\,\ell_I\oint_C A^I\Big)\, ,\qquad \ell\in\Z^N\, ,
\eeqa
where the charge vector is integer by gauge invariance. Equivalently, a line is labelled by the vector $\lambda=K^{-1}\ell$, i.e.\ $\lambda\cdot\mathbf e_I=\ell_I$, which lies in the dual lattice $\Lambda^*$. These lines are the \emph{anyons} of the theory, named after the fractional statistics of the corresponding quasiparticles in condensed matter systems. In pure CS theory they are external probes. They are topological, i.e. correlation functions do not change under deformations of the lines that do not cross other insertions. Their topological spin and mutual braiding are
\beqa
h_\lambda=\tfrac12\,\lambda^2=\tfrac12\,\ell^TK^{-1}\ell \mod 1\, ,\qquad
B(\lambda,\lambda')=e^{2\pi i\,\lambda\cdot\lambda'}
=e^{2\pi i\,\ell^TK^{-1}\ell'}\, .
\label{eq:app-spin-braiding}
\eeqa
So a line picks up $\theta_\lambda=e^{2\pi i h_\lambda}$ under a $2\pi$ rotation, and $B(\lambda,\lambda')$ when one line encircles the other.

A line with $\lambda\in\Lambda$ (i.e.\ $\ell\in K\Z^N$) braids trivially with all lines and, for even $\Lambda$, has integer spin. It is equivalent to the trivial line, so the physically distinct anyons are therefore classified by the
\emph{discriminant group}
\beqa
\mathcal A=\Lambda^*/\Lambda\;\simeq\;\Z^N/K\Z^N\, ,\qquad |\mathcal A|=|\det K|\, .
\eeqa
Stacking two lines gives the fusion rule $W_\lambda\times W_{\lambda'}= W_{\lambda+\lambda'}$, providing the group law of $\mathcal A$. Under it every anyon has an inverse and fusion has a unique outcome (in contrast with the general fusion rules $a\times b=\sum_c N_{ab}{}^{c}\, c$ of a non-Abelian theory). The spin and braiding \eqref{eq:app-spin-braiding} descend to $\mathcal A$ as a quadratic form and its associated bilinear form,
\beqa
q(\lambda)=\tfrac12\lambda^2 \mod 1\, ,\qquad
b(\lambda,\lambda')=\lambda\cdot\lambda'\mod 1=q(\lambda+\lambda')-q(\lambda)-q(\lambda')\, ,\quad
\eeqa
both valued in $\IQ/\Z$. The pair $(\mathcal A,q)$, the discriminant form of $\Lambda$, is a non-degenerate quadratic form, i.e. no non-trivial anyon braids trivially with all others. Together with the fusion and braiding data it defines a (pointed) modular tensor category (MTC) (see e.g. \cite{Moore:1989vd,Kitaev:2005hzj} for introductions and further references). On a closed surface of genus $g$, the Hilbert space has dimension $|\mathcal A|^g$. In particular, the ground-state degeneracy on the torus is $|\det K|$.

For odd $\Lambda$, the vectors of $\Lambda$ with odd norm have half-integer spin. They correspond to a transparent fermion line $\psi$, which braids trivially with all lines but has spin $\tfrac12$. It is identified with the local fermion of the spin theory. The lines then form a super-modular category containing $\{1,\psi\}=\mathrm{sVec}$, and $q$ is defined on $\mathcal A$ only up to the shift by $\psi$ \cite{Belov:2005ze}.

Since Abelian anyon lines are topological and invertible, they generate a 1-form global symmetries \cite{Gaiotto:2014kfa}, which act on the other lines through their braiding. The full 1-form symmetry group is $\mathcal A$, and its 't~Hooft anomaly is encoded in $q$. A subgroup generated by an anyon of order $n$ is anomaly-free, and hence can be gauged, if and only if the anyon has $q=0$ (a boson). In the topological phase all lines are deconfined, and the 1-form symmetry is spontaneously broken.

If $\Lambda$ is unimodular, $\Lambda=\Lambda^*$ (i.e.\ $|\det K|=1$), then $\mathcal A$ is trivial. As is familiar, the even unimodular case requires $c\equiv0\bmod 8$. The basic example is the $E_8$ theory, with $c=8$. For $c=16$, we have the two $E_8\oplus E_8$ or $D_{16}^+$ theories, related to the left-moving sector of
the 10d supersymmetric heterotic strings. For odd unimodular $\Lambda$, the spin theory is invertible in the same sense, but with lines $\{1,\psi\}$. For $c=16$ they are associated to the 10d non-supersymmetric heterotics.

\medskip

Some examples of lattices, whose CS theories appear in the main text, are:

\begin{itemize}

\item The hyperbolic plane $\Lambda_{1,1}$, with $K_{\Lambda_{1,1}}=\sigma_x$, is a $(1,1)$ even unimodular lattice, associated to the trivial CS theory. Its odd analogue is $\mathrm I^{1,1}$, with $K=\mathrm{diag}(1,-1)$, which is trivial as a spin theory.

\item The toric code (TC), $K=2\sigma_x$ (the $\Z_2$ BF theory, or untwisted $\Z_2$ Dijkgraaf--Witten theory) is even and $(1,1)$. Here $\mathcal A=\Z_2\times\Z_2=\{1,e,m,f\}$ with $e=(1,0)$, $m=(0,1)$, $f=e\times m$. The spins are $h_e=h_m=0$ and $h_f=\tfrac12$, and any two of $e,m,f$ braid with $-1$.

\item $D_n$, with $\mathcal A=\{0,v,s,c\}$, which is $\Z_4$ for odd $n$ and $\Z_2\times\Z_2$ for even $n$. For $n=8$, $s$ and $c$ are bosons, $v$ is a fermion, and all three braid pairwise with $-1$. 
The discriminant form is therefore that of the toric code, so their CS theories are equivalent (up to the mismatched central charge), see appendix~\ref{app-cs-equiv}.

\end{itemize}

\subsubsection{Topological equivalence of CS theories}
\label{app-cs-equiv}

Different lattices can define the same topological CS theory TQFT, in the sense that there is an invertible topological interface between them.

Up to the gravitational counterterm, the CS theory for a lattice $\Lambda$ depends on the lattice only through the triple \cite{Belov:2005ze}
\beqa
(\mathcal A,\,q,\,c)\, ,
\eeqa
i.e.\ the discriminant form and the chiral central charge. Two theories are therefore equivalent if and only if their discriminant forms are isometric, $(\mathcal A_1,q_1)\simeq(\mathcal A_2,q_2)$, and $c_1=c_2$. The analysis extends to spin CS theories, where the quadratic refinement depends on the spin structure \cite{Belov:2005ze}. In lattice-theoretic terms this is equivalent to \emph{stable} isomorphism,
\beqa
\Lambda_1\oplus \Lambda_{1,1}\;\simeq\;\Lambda_2\oplus \Lambda_{1,1}\, .
\label{eq:stable-iso}
\eeqa
For odd lattices the analogous statement uses the odd stabilization $\mathrm I^{1,1}$.

The same criterion was obtained in \cite{Kapustin:2010hk} by studying topological boundary conditions and surface operators, related to interfaces by the folding trick. Equivalence of two theories occurs if the folded theory has central charge $c=0$ (i.e. the two theories before folding have equal central charge), and $\mathcal A$ contains a \emph{Lagrangian subgroup} $L$, i.e. $q|_L=0$ and
$|L|^2=|\mathcal A|$. The lines in $L$ are those that can end on the boundary. The boundary condition is specified by a Lagrangian sublattice of $\Lambda$ (after stabilization, if needed), i.e.\ a primitive, null sublattice of half rank, so that its image in $\mathcal A$ is $L$. 

A prototypical example appearing in the main text is that of the lattices $E_8\oplus E_8$ and $D_{16}^+$. They are not isomorphic, but both have $c=16$ and are even unimodular, so $\mathcal A$ is trivial for both. Hence they define topologically equivalent CS theories. 
The relation (\ref{eq:stable-iso}) between the two theories (which incidentally also encodes their T-duality upon $\IS^1$ compactification) is the reason stabilization by $\Lambda_{1,1,}$ appears in the dynamical models in section \ref{sec:interface-dynamics-cs}. The same holds for any two odd unimodular lattices of
rank 16, whose spin CS theories are all equivalent to the same invertible spin theory. 

\subsection{Relation to 2d CFTs and VOAs}
\label{app:cs-2d}

\subsubsection{General correspondence}
\label{app:cs-2d-general}

The bulk CS theory \eqref{eq:app-cs-action} has no local degrees of freedom, but a boundary changes the situation. On a manifold $M_3$ with boundary $\partial M_3$, the gauge variation of \eqref{eq:app-cs-action}  produces a boundary term, and the gauge degrees of freedom along $\partial M_3$ become physical \cite{Elitzur:1989nr}.
Concretely, take $M_3=\IR_t\times\Sigma$ with $\Sigma$ the half-plane $y\geq0$, and impose the boundary condition $A^I_t+V^I{}_J A^J_x=0$ at $y=0$, with $V$ a positive-definite (non-universal) velocity matrix. The bulk constraint $F=0$ is then solved by $A^I=d\phi^I$, and the action reduces to a  multicomponent chiral Luttinger liquid \cite{Wen:1995qn}
\beqa
S_{\partial}=\frac{1}{4\pi}\int_{\partial M_3}dt\,dx\,\Big(K_{IJ}\,
\partial_t\phi^I\partial_x\phi^J-V_{IJ}\,\partial_x\phi^I\partial_x\phi^J\Big)\, ,
\label{eq:app-edge-action}
\eeqa
with $\phi^I\sim\phi^I+2\pi n^I$, $n\in\Z^N$, and $V_{IJ}=K_{IK}V^K{}_J$. In CFT terminology, it is a theory of $N$ chiral bosons $X\equiv\phi^I\mathbf e_I\in \Lambda\otimes\IR$ compactified on torus defined by the lattice $\Lambda$. If $K$ has signature $(p,q)$, there are $p$ modes of one chirality and $q$ of the other, and the net chiral central charge $c=p-q$ of the boundary is exactly the bulk framing anomaly, thus realizing anomaly inflow. In particular, for positive-definite $K$ the boundary is a chiral CFT with $c=N$. The velocities $V$ are not universal, but the conformal fixed point, and everything below, depends only on $K$.

The operator content of the boundary theory is as follows. We have the $U(1)^N$ currents and stress-energy tensor, $J^I=i\partial X^I$ and $T=-\tfrac12\partial X\cdot\partial X$, respectively. There are vertex operators $\mathcal V_\lambda= e^{i\lambda\cdot X}=e^{i\ell_I\phi^I}$, with $\ell\in\Z^N$, and $\lambda=K^{-1}\ell \in\Lambda^*$, as in Section~\ref{app-cs-general}. The conformal weight $h=\tfrac12\lambda^2$ reproduces the topological spin \eqref{eq:app-spin-braiding} modulo 1. For $\lambda\in\Lambda$, the operator $\mathcal V_\lambda$ is local, while for $\lambda\in\Lambda^*\setminus\Lambda$, $\mathcal V_\lambda$ is a non-local operator creating a quasiparticle, i.e. it is the endpoint of a bulk Wilson line $W_\ell$ ending on the boundary.

The boundary states therefore organize into sectors labelled by $a\in\mathcal A$, the Fock modules built on the momenta $\Lambda+\lambda_a$. If $\Lambda$ is even unimodular, there is a single sector, as for the left-moving sector of the 10d supersymmetric heterotic strings on $E_8\oplus E_8$ or $D_{16}^+$.
If $\Lambda$ is odd unimodular, the vertex operators with odd $\lambda^2$ are fermions, and the boundary theory is a fermionic (spin) CFT. This is the boundary counterpart of the spin CS theories of Section~\ref{app-cs-general}.

The bulk TQFT depends only on $(\mathcal A,q,c)$ (Section~\ref{app-cs-equiv}), while the boundary theory \eqref{eq:app-edge-action} depends on the lattice $\Lambda$ itself. Topologically equivalent bulks can therefore support different chiral boundary CFTs, as discussed in the main text. 

\subsubsection{Relation to vertex operator algebras}
\label{app:cs-2d-VOAs}

A more algebraic formulation of the correspondence uses vertex operator algebras (VOAs) (see e.g. \cite{Dolan:1994st,Kac:1996wd,Frenkel:1998} for more detailed information). 

For a positive-definite even lattice $\Lambda$, the chiral algebra of the boundary theory of the corresponding 3d CS theory, i.e. the algebra of genuine local boundary operators together with their OPEs, is the lattice VOA
$\mathcal V_\Lambda$. Its modules are the sectors on which $\mathcal V_\Lambda$ acts, and physically they are created by the endpoints of bulk lines. The irreducible modules are $\mathcal V_{\Lambda+\lambda}$, with
$\lambda\in\Lambda^*/\Lambda=\mathcal A$ \cite{Dong:1993}, so each bulk anyon $a$ corresponds to a module $\mathcal V_{\Lambda+\lambda_a}$, with the trivial line corresponding to $\mathcal V_\Lambda$ itself. Their fusion product, defined by the OPE, is $\mathcal V_{\Lambda+\lambda}\boxtimes\mathcal V_{\Lambda+\mu}=
\mathcal V_{\Lambda+\lambda+\mu}$, reproducing the fusion of lines. Their conformal weights are $q(\lambda)$ modulo 1, reproducing the topological spins, and the monodromies of the intertwining operators are $e^{2\pi i\,b(\lambda,\mu)}$, reproducing the braiding. Hence $\mathrm{Rep}(\mathcal V_\Lambda)$ is the
pointed MTC of $(\mathcal A,q)$, i.e.\ it is equivalent to the category of lines of the 3d CS theory, with $c=\mathrm{rank}\,\Lambda$. Correspondingly, the Hilbert space of $\mathrm{CS}[\Lambda]$ on a closed surface of genus $g$ is the space of conformal blocks of $\mathcal V_\Lambda$, of dimension $|\mathcal A|^g$.

Two remarks are relevant for the main text:

\begin{itemize}

\item If $\Lambda$ is even unimodular, $\mathcal V_\Lambda$ is \emph{self-dual} (or\emph{holomorphic} in the VOA sense): its only module is itself, its conformal blocks are one-dimensional on every surface, and the bulk is invertible. Different even unimodular lattices of the same rank, such as $E_8\oplus E_8$ and $D_{16}^+$, give different VOAs but the same bulk: $\mathrm{Rep}(\mathcal V_\Lambda)$ determines the bulk TQFT, but not $\mathcal V_\Lambda$.
\item If $\Lambda$ is odd, $\mathcal V_\Lambda$ is a vertex operator superalgebra. Its modules split into Neveu--Schwarz and Ramond sectors, and the NS modules form a super-modular category containing $\mathrm{sVec}$, matching
the spin CS theories of Section~\ref{app-cs-general}. 

\end{itemize}

If $\Lambda\subset\Lambda'$ is an even overlattice, $\mathcal V_{\Lambda'}$ is an extension of $\mathcal V_\Lambda$ by the modules labelled by $\Lambda'/\Lambda\subset\mathcal A$. This is the VOA counterpart of 3d anyon
condensation, discussed next.

\subsection{Anyon condensation}
\label{app:cs-anyon-condensation}

In this section we discuss anyon condensation\footnote{As explained in footnote \ref{foot:proliferation}, we maintain the usual condensed matter term `condensation' to describe the topological aspects, and use `anyon proliferation' as in \cite{Cheng:2026qax} in dynamical models.}. See \cite{Bais:2008ni,Kong:2013aya} for general references and \cite{Burnell:2017otf,Long:2023rst} for reviews in the condensed-matter context, and \cite{Hsin:2018vcg,Cheng:2025ube,Cheng:2026qax} for the QFT-oriented perspective.

\subsubsection{General description}
\label{app:cs-anyon-condensation-general}

Anyon condensation relates different topological phases. It reorganizes the theory so that a set of bosonic lines becomes part of the vacuum sector. In the Abelian setting of appendix~\ref{app-cs-general}, it is specified by an isotropic subgroup $\mathcal L\subset\mathcal A$, namely its elements are bosons, $q(a)=0$ for all $a\in\mathcal L$. This implies that they are also mutual bosons, $b(a,a')=q(a+a')-q(a)-q(a')=0$. The condensed phase corresponds to the lines in $\mathcal L$ being able to end on local operators, so they become indistinguishable from the trivial line. Equivalently, we are gauging the 1-form symmetry generated by $\mathcal L$ (appendix~\ref{app-cs-general}), and the isotropy condition ensures that this symmetry is anomaly-free \cite{Gaiotto:2014kfa,Hsin:2018vcg}.

After condensation, the spectrum of lines changes in two ways. Lines with nontrivial braiding with $\mathcal L$ are confined, i.e. they no longer exist as deconfined excitations;  and the surviving lines are identified modulo fusion with $\mathcal L$. The deconfined lines are therefore
\beqa
\mathcal A_{\rm IR}=\mathcal L^\perp/\mathcal L\, ,\quad
\mathcal L^\perp=\{a\in\mathcal A\;|\;b(a,a')=0\ \ \forall a'\in\mathcal L\}\, ,
\label{eq:A-IR}
\eeqa
The order of the IR group is $|\mathcal A_{\rm IR}|=\frac{|\mathcal A|}{|\mathcal L|^2}$ as follows from the non-degeneracy of $b$, so $|\mathcal L^\perp|=|\mathcal A|/|\mathcal L|$. The quadratic form $q$ descends to $\mathcal A_{\rm IR}$, and the chiral central charge is unchanged. A \emph{Lagrangian} subgroup is an isotropic $\mathcal L$ with $\mathcal L^\perp=\mathcal L$, for which the condensed theory hence has no non-trivial anyons and is invertible. 

The condensation has a simple lattice description. Let $\Lambda'\subset\Lambda^*$ be the preimage of $\mathcal L$ under the quotient map $\Lambda^*\to\mathcal A=\Lambda^*/\Lambda$, so that $\Lambda'/\Lambda=
\mathcal L$. Since $q|_{\mathcal L}=0$, $\Lambda'$ is even, and this implies integrality (because $b|_{\mathcal L}=0$), then $\Lambda'$ is an even overlattice of $\Lambda$ of the same rank:
\beqa
\Lambda\subset\Lambda'\subset\Lambda'^*\subset\Lambda^*\, ,\qquad
\Lambda'/\Lambda=\mathcal L\, ,\qquad \Lambda'^*/\Lambda=\mathcal L^\perp\, .
\eeqa
Its discriminant group is therefore $\Lambda'^*/\Lambda'=\mathcal L^\perp/\mathcal L=\mathcal A_{\rm IR}$, with discriminant form the restriction of $q$, and its signature, hence $c$, is that of $\Lambda$. The condensed theory is thus again an Abelian CS theory, now with lattice $\Lambda'$, obtained by adding to $\Lambda$ the vectors that represent the condensed anyons. A Lagrangian $\mathcal L$ gives a unimodular $\Lambda'$. Finally note that condensations can be performed in stages: condensing $\mathcal L_1\subset\mathcal L_2$ first, and then $\mathcal L_2/\mathcal L_1\subset\mathcal L_1^\perp/\mathcal L_1$, is the same as condensing $\mathcal L_2$. This is used in the main text in the condensation chains $D_8\oplus D_8\to L_0$ (by condensation of $(s,s)$), followed by either $L_0\to E_8\oplus E_8$ (by condensation of $e=\{(s,1),(1,s)\}$) or  $L_0\to D_{16}^+$  (by condensation of $m=\{(c,c),(v,v)\}$).

If $\mathcal L$ contains fermions, $q(a)=\tfrac12$, the resulting overlattice is odd. The condensation is then only possible in a spin theory. The condensed fermion is bound to the transparent fermion $\psi$ of appendix~\ref{app-cs-general}, and the result is a spin CS theory (fermionic condensation).

\subsubsection{The SymTFT view}
\label{app:cs-anyon-condensation-symtft}

Anyon condensation also has a natural interpretation when the 3d CS theory is viewed as the Symmetry Topological Field Theory (SymTFT) \cite{Gaiotto:2014kfa,Gaiotto:2020iye,Ji:2019jhk,Apruzzi:2021nmk,Freed:2022qnc} of its 2d boundary CFT. This reflects the fact that the bulk encodes the topological lines
(symmetries) of the boundary theory.

In this picture the bulk is a 3d slab $\Sigma\times[0,1]$, with the physical boundary supporting the 2d chiral CFT, and the topological boundary supporting gapped boundary conditions, specified by the Lagrangian subgroup $\mathcal L$ in appendix~\ref{app-cs-equiv}. The lines in $\mathcal L$ can end on the topological boundary, and stretched across the slab to the physical boundary, where they give the genuine local operators (modules) of the 2d theory. The remaining lines, pushed onto the topological boundary, give its topological defect lines, i.e. its symmetries. Collapsing the slab produces the 2d theory, whose chiral algebra is the extension by $\mathcal L$ of the relative theory on the physical boundary. 

An important subtlety is that the 2d chiral CFT has a gravitational anomaly, $c\neq 0$. Hence, beyond the topological boundary we must include an invertibel anomaly theory $\alpha_c$ to induce anomaly inflow, which for instance can be a gravitational CS theory. The 2d theory is hence a relative QFT in the sense of \cite{Freed:2012bs}. The anomaly theory can be extended even to the 2d physical boundary, in which case the theory in the 3d slab splits as $\mathcal Z\boxtimes\alpha_c$, where $\mathcal Z$ has the same anyons but $c=0$.
The proper SymTFT is $\mathcal Z$, which has topological boundaries. 

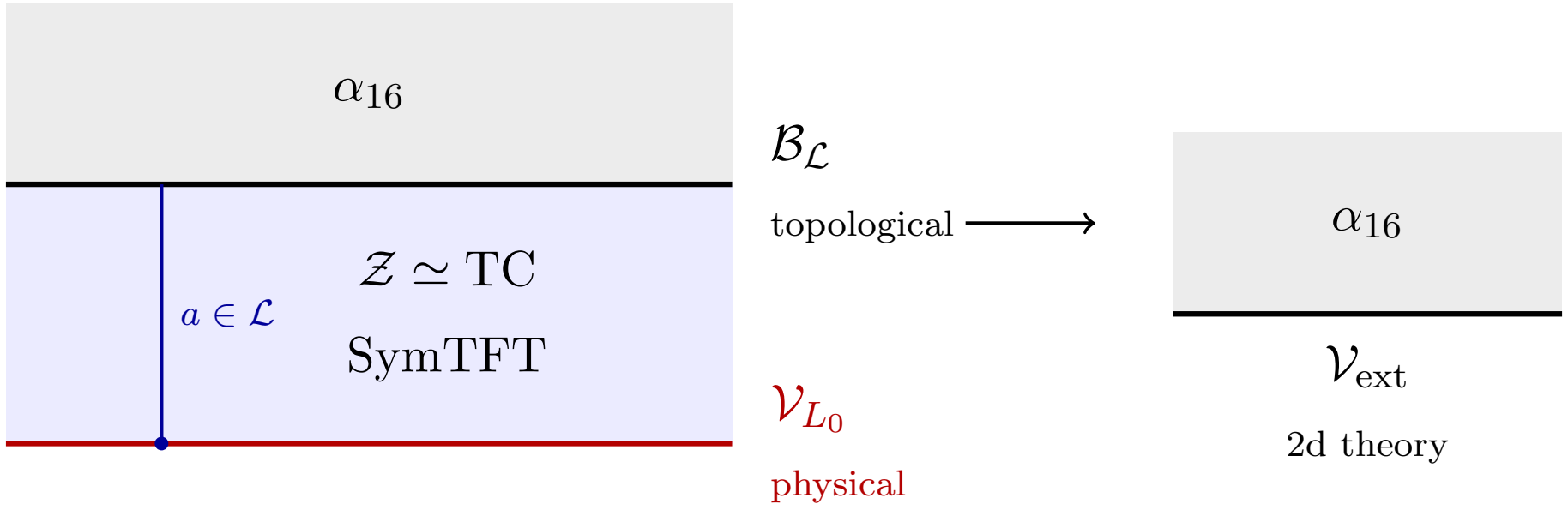
\begin{figure}[t]
\centering
\begin{tikzpicture}[x=1cm,y=1cm]
  % --- slab ---
  \fill[blue!8]  (0,0)   rectangle (5.6,2.0);
  \fill[gray!15] (0,2.0) rectangle (5.6,3.4);
  \draw[very thick,red!70!black] (0,0) -- (5.6,0);
  \draw[very thick] (0,2.0) -- (5.6,2.0);
  \node[font=\small] at (3.4,1.35) {$\mathcal Z\simeq\mathrm{TC}$};
  \node[font=\small] at (3.4,0.65) {SymTFT};
  \node[align=center,font=\small] at (2.8,2.7)
       {$\alpha_{16}$};
  % boundary labels
  \node[red!70!black,font=\small,anchor=west,align=left] at (5.75,0)
       {$\mathcal V_{L_0}$\\[-1pt]\scriptsize physical};
  \node[font=\small,anchor=west,align=left] at (5.75,2.0)
       {$\mathcal B_{\mathcal L}$\\[-1pt]\scriptsize topological};
  % line ending on the topological boundary
  \draw[thick,blue!60!black] (1.2,0) -- (1.2,2.0);
  \fill[blue!60!black] (1.2,0) circle (1.5pt);
  \node[right,font=\scriptsize,blue!60!black] at (1.2,1.0) {$a\in\mathcal L$};
  % --- collapse ---
  \draw[->,thick] (7.4,1.7) -- (8.4,1.7);
  \fill[gray!15] (9.0,1.0) rectangle (12.0,2.4);
  \draw[very thick] (9.0,1.0) -- (12.0,1.0);
  \node[font=\small] at (10.5,1.7) {$\alpha_{16}$};
  \node[font=\small,anchor=north,align=center] at (10.5,0.9)
       {$\mathcal V_{\rm ext}$\\[-1pt]\scriptsize 2d theory};
\end{tikzpicture}
\caption{SymTFT description of the $c=16$ theories. The slab of $\mathcal Z=\mathrm{TC}$ lies between the topological boundary $\mathcal B_{\mathcal L}$ and the physical boundary, which carries the relative theory $\mathcal V_{L_0}$. The whole system is a boundary of the invertible anomaly theory $\alpha_{16}$. Lines in $\mathcal L$ end on $\mathcal B_{\mathcal L}$. Collapsing the slab gives the extension of $\mathcal V_{L_0}$ by $\mathcal L$: $\mathcal V_{E_8\oplus E_8}$ for $\mathcal L=\{1,e\}$ and $\mathcal V_{D_{16}^+}$ for $\mathcal L=\{1,m\}$.}
\label{fig:app-symtft-slab}
\end{figure}

For the supersymmetric heterotic theories, the SymTFT of the $L_0$ theory is the toric code (Figure~\ref{fig:app-symtft-slab}). The two choices of lagrangian boundary conditions are $\mathcal B_e$ ($\mathcal L=\{1,e\}$) and $\mathcal B_m$ ($\mathcal L=\{1,m\}$), giving $E_8\oplus E_8$ and $D_{16}^+$, respectively.

\subsubsection{The 2d VOA perspective}
\label{app:cs-anyon-condensation-voa}

Anyon condensation has a direct translation in terms of the lattice VOA $\mathcal V_\Lambda$. As in appendix~\ref{app:cs-2d-VOAs}, the anyons correspond to the irreducible modules $\mathcal V_{\Lambda+\lambda}$, $\lambda\in\Lambda^*/\Lambda$, with fusion, spins and braiding encoded in $\mathrm{Rep}(\mathcal V_\Lambda)$. For a lattice VOA, every irreducible module is a \emph{simple current}: its fusion with any irreducible module has a single term, $\mathcal V_{\Lambda+\lambda}\boxtimes\mathcal V_{\Lambda+\mu}=\mathcal V_{\Lambda+\lambda+\mu}$. The simple currents therefore form the group $\mathcal A$, and the quadratic form $q$ gives their conformal weights modulo integers.

A condensable subgroup $\mathcal L$ is a set of simple currents with integer conformal weights, $q|_{\mathcal L}=0$, which hence also have trivial mutual monodromy. This ensures that their vertex operators can be added to the chiral algebra without introducing branch cuts. The result is a simple current extension \cite{Schellekens:1989am}:
\beqa
\mathcal V_{\rm ext}=\bigoplus_{a\in\mathcal L}\mathcal V_{\Lambda+\lambda_a}
=\mathcal V_{\Lambda'}\, ,
\eeqa
the lattice VOA of the overlattice $\Lambda'$. The modules of $\mathcal V_{\rm ext}$
reproduce \eqref{eq:A-IR}. Namely, for $a\in\mathcal L^\perp$, the orbit $\bigoplus_{a'\in\mathcal L}\mathcal V_{\Lambda+\lambda_{a+a'}}$ is a $\mathcal V_{\rm ext}$-module, and modules differing by $\mathcal L$ are identified. Modules with nontrivial monodromy with $\mathcal L$ do not lift to $\mathcal V_{\rm ext}$-modules, but only to twisted modules, which are the counterpart of confined lines.

For a Lagrangian $\mathcal L$, the extension is holomorphic, it produces a self-dual VOA. In the example above,
\beqa
\begin{aligned}
\mathcal V_{E_8\oplus E_8}&=\mathcal V_{L_0}\oplus\mathcal V_{L_0+e}\, , &
\mathcal V_{D_{16}^+}&=\mathcal V_{L_0}\oplus\mathcal V_{L_0+m}\, . & &
\end{aligned}
\eeqa
If $\mathcal L$ contains currents of half-integer weight, the extension is a
vertex operator superalgebra. This is the VOA counterpart of fermionic
condensation, and it implements fermionization.

\section{Bonus: The 1d interface from localized boson-pinning potentials}
\label{app:boson-pinning}

In this appendix now describe the 1d interface directly in the 2d edge theory, describing the junction conditions in terms of localized pinning potentials for the 16 chiral bosons. This is interesting by itself, but also relates to the 2d dynamical model in section \ref{sec:interface-dynamics-bosons}, where this localized boson-pinning potential is proliferated to the 2d bulk and provides the 2d version of anyon proliferation. In this section we again work with both the $D_8\oplus D_8$ and the $L_0$ pictures, see (\ref{decomp-e8e8-d8d8}), (\ref{decomp-d16-d8d8}), and (\ref{lzero}). 

In our discussion we will use the folding trick. We place the $E_8\oplus E_8$ theory on $x<0$ and the $D_{16}^+$ theory on $x>0$, and we fold $x\to-x$. The interface becomes a boundary condition at $x=0$. The folded theory lives on the half-line $x<0$ and is described by left-movers $\phi_L^I$ of $E_8\oplus E_8$ together with 16 right-movers $\phi_R^I(x)\equiv\phi^I_{D_{16}^+}(-x)$. The theory is described by a non-chiral signature (16,16) CFT based on the even unimodular Lorentzian lattice
\beqa
    \Gamma_{\rm fold}=(E_8\oplus E_8)\oplus (-{D_{16}^+})\,,
    \label{folded-lattice}
\eeqa
where the sign indicates the signature flip. The bulk of the folded theory can be regarded an ordinary 2d non-chiral CFT of 16 compact bosons. We can introduce the coordinates and T-dual coordinates
\begin{equation}
    X^I(z,\bar z)=\phi_L^I(z)+\phi_R^I(\bar z)\,,\qquad
    \tilde X^I(z,\bar z)=\phi_L^I(z)-\phi_R^I(\bar z)\,.
\end{equation}
The action is the standard one (in conventions with $\alpha'=2$),
\begin{equation}
\label{eq:covariant-action}
    S=\frac{1}{8\pi}\int d^2\sigma\;\partial_a X\cdot\partial^a X\,,
\end{equation}
and can be rewritten in terms of the T-dual variables using $\partial_a\tilde X=i\epsilon_{ab}\partial^b X$. 
The left- and right-moving momenta $(p_L,p_R)$ of the vertex operators run over the lattice (\ref{folded-lattice}). This can be regarded as a point in the Narain moduli space of $\IT^{16}$. In condensed matter terms, it is a multicomponent chiral Luttinger liquid \cite{Wen:1995qn}. 

Its local operators are the vertex operators
\beqa
\mathcal V_{\boldsymbol\ell}=e^{i\boldsymbol\ell\cdot\Phi}=
e^{i(\ell_L\cdot\phi_L+\ell_R\cdot\phi_R)}\, ,\qquad
\boldsymbol\ell=(\ell_L,\ell_R)\in\Gamma_{\rm fold}\, ,
\eeqa
with weights $(h,\bar h)=(\tfrac12\ell_L^2,\tfrac12\ell_R^2)$.

Boundary conditions for this system have been studied in the condensed matter literature \cite{Haldane_1995,Wang:2012am,Levin_2013}, and in the CFT and string theory literature in e.g. \cite{Gaberdiel:2001zq,Bachas:2001vj,Fuchs:2007tx,Bachas:2007td,Bachas:2012bj,Bachas:2013nxa} and \cite{Recknagel:2013uja} for a review. We will exploit the former viewpoint, which emphasizes the dynamical realization (see \cite{Callan:1994ub,Polchinski:1994my} for discussions in a similar spirit in the CFT context).

We are interested in boundary conditions pinning the bosons, i.e. gapping the left- and right-moving bosons at the boundary. This is done by turning on the associated vertex operator (plus hermitian conjugate, so we get a cosine) as boundary terms
\begin{equation}
    \delta S_{\rm int} = -\sum_{\boldsymbol\ell}g_{\boldsymbol\ell}\int_{\partial \Sigma} dt\;
    \cos(\boldsymbol\ell\cdot\Phi)\,,
\end{equation}
When $g_{\boldsymbol\ell}$ flows to strong coupling, the combination $\boldsymbol\ell\cdot\Phi$ is pinned at a minimum, $\boldsymbol\ell\cdot\Phi=2\pi n$, $n\in\Z$, and its fluctuations are gapped. We are interested in pinning several fields simultaneously, which is possible if and only if
\beqa
\boldsymbol\ell\circ\boldsymbol\ell'\equiv\ell_L\cdot\ell'_L-\ell_R\cdot\ell'_R=0
\qquad\text{for all pinned }\boldsymbol\ell,\boldsymbol\ell'\, ,
\label{eq:null-criterion}
\eeqa
including $\boldsymbol\ell=\boldsymbol\ell'$. For $\boldsymbol\ell=\boldsymbol\ell'$ this states that $\mathcal V_{\boldsymbol\ell}$ has spin $h-\bar h=0$; for $\boldsymbol\ell\neq\boldsymbol\ell'$, that the pinned fields commute.

Whether a given cosine is relevant is not universal, but it is a good template for a universal boundary condition, which is determined only by the sublattice $N\subset\Gamma_{\rm fold}$ generated by the pinned vectors. 

A fully gapped, simple boundary requires $N$ to be null, of maximal rank 16, and primitive (if $k\boldsymbol\ell\in N$ with $\boldsymbol\ell\in\Gamma_{\rm fold}$, then $\boldsymbol\ell\in N$). Equivalently, $N=N^\perp$ is a Lagrangian sublattice, and the boundary state is supported on $N$. If primitivity fails, $\mathcal V_{\boldsymbol\ell}$ commutes with all the pinned fields without
being pinned itself, so its expectation value can be any $k$-th root of unity, and the interface admits a decomposition as a direct sum of $k$ simple ones.

Let us describe the pinning vectors for our system, starting in the  $D_8\oplus D_8$ frame. Namely we regard $\Gamma_{fold}$ as an overlattice of $(D_8\oplus D_8)\oplus (-1)(D_8\oplus D_8)$ using (\ref{decomp-e8e8-d8d8}), (\ref{decomp-d16-d8d8}). The natural first attempt is to glue the common $D_8\oplus D_8$ bosons, namely one can propose the sublattice
\beqa
N_0=\{(d_1,d_2;-d_1,-d_2)\,|\,d_1,d_2\in D_8\}\, .
\label{eq:diag-d8d8}
\eeqa
This is null and of maximal rank, but not primitive, as its orthogonal complement is $N_0^\perp=\{(x;-x)\,|\,x\in L_0\}\supsetneq N_0$. For instance, $\boldsymbol\ell_s=(s,s;-s,-s)\notin N_0$ but $2\boldsymbol\ell_s\in N_0$. Explicitly, $\tilde X$ is pinned to $2\pi(D_8\oplus D_8)^*$ modulo $\tilde X\sim\tilde X+2\pi(\lambda_L-\lambda_R)$, with $\lambda_L\in E_8\oplus E_8$ and $\lambda_R\in D_{16}^+$. These identifications generate only the subgroup $\{(0,0),(s,0),(0,s),(s,s)\}+\{(0,0),(v,v),(s,s),(c,c)\}$, which is only 8 of the 16 classes of $(D_8\oplus D_8)^*/(D_8\oplus D_8)$. There are therefore two vacua, e.g.\ $\tilde X=0$ and $\tilde X=2\pi(c,0)$, distinguished by
$\langle e^{i(s,s)\cdot\tilde X}\rangle=\pm1$. They differ by the $\Z_2$ line $e^{2\pi i(c,0)\cdot p}$ common to both theories. In 3d terms (and multiplicative notation) this is the line $m_2=(c,1)$ of the spectator toric code, whose anyon $e_2=(s,s)$ is condensed on both sides. The $D_8\oplus D_8$ gluing thus produces the non-simple interface $\mathcal I\oplus m_2\mathcal I$.

The fix is to add the missing cosine, with the null, spin-0 pinning vector $\boldsymbol\ell_s$, which selects one of the two vacua. The pinned lattice becomes
\beqa
N=\{(x;-x)\,|\,x\in L_0\}=N^\perp\, ,
\label{eq:diag-L0}
\eeqa
which is Lagrangian. This is morally a 1d localized analogue of  proliferating $(s,s)$, i.e. of passing from the $D_8\oplus D_8$ to the $L_0$ frame. In the $L_0$ language the construction is immediate: the interface glues the 16 common $L_0$ bosons.

The resulting boundary condition, unfolded back into an interface, has the following properties. Vertex operators with $x\in L_0$ pass through the interface unchanged, so the common chiral algebra $V_{L_0}$ is transmitted. On the other hand, vertex operators with $x\in L_0+e$ in $E_8\oplus E_8$, or $x\in L_0+m$ in $D_{16}^+$, have no partner on the other side, and end on the interface. There are no localized gapless modes, because all 16 combinations of bosons are pinned, and the boundary condition is conformal. The interface is the $\Z_2$ gauging interface of quantum dimension $d=\sqrt2$ in  section \ref{sec:interface-topoalg-voa}. 

Since the pinned fields are purely internal, and the right-moving $\mathcal N=(0,1)$ supercharge acts trivially on them, these localized pinning terms preserve worldsheet supersymmetry. The full interface is
$\mathcal I\otimes\mathbf 1$, the identity on the superconformal sector.

\section{Junctions of 10d  heterotic theories}
\label{app:junctions}

This Appendix reviews the junction of three 10d heterotic string theories, including the junction of the three 10d non-tachyonic heterotics \cite{Altavista:2026edv,Tachikawa:2026jaj}, as well as other recent examples involving tachyonic theories \cite{Altavista:2026aaauw}. Our presentation follows the $(0,1)$ heterotic worldsheet construction of the junction given in \cite{Tachikawa:2026jaj}.

\subsection{Construction of the junctions}
\label{app:junction-construction}

The key ingredient of \cite{Tachikawa:2026jaj} is the construction of a branched interpolation among three CFTs $T$, $T/\Z_2$ and $(T\times q)/\Z_2$. Here $T$ is a theory with a non-anomalous $\IZ_2$ symmetry, used to build the quotient $T/\Z_2$, and $q$ denotes a suitable $\IZ_2$-symmetric spin invertible theory, so the $\Z_2$ in the quotient $(T\times q)/\Z_2$ is the diagonal combination of both $\Z_2$'s. When the theory $T$ is a bosonic CFT in the sense of \cite{BoyleSmith:2023xkd}, $(T\times q)/\Z_2$ corresponds to its fermionization with respect to the $\Z_2$, as described in section \ref{sec:fermionization-interface}. The main example in \cite{Tachikawa:2026jaj} corresponds to the three theories (the left-moving sector of) of the three 10d non-tachyonic heterotics, the $E_8\times E_8$, the $Spin(32)/\Z_2$, and the $SO(16)\times SO(16)$ theories. The construction is, however, general for an arbitrary $T$ with an arbitrary $\IZ_2$ symmetry, providing a large set of junctions of 10d heterotic theories, supersymmetric or not, tachyonic or not \cite{Altavista:2026aaauw}.

Let us now construct the junction. To build it, one adds to the worldsheet theory two $(0,1)$ chiral multiplets $X$, ${\tilde X}$ and two Fermi multiplets $\Lambda,\,\tilde{\Lambda}$. Fields without a tilde are even under the $\IZ_2$ symmetry introduced above, while tilded fields are odd; this $\IZ_2$ is moreover gauged. The fields interact through the $\IZ_2$-invariant $(0,1)$ superpotential
\beqa
\int d\theta \Lambda({\tilde X}^2-X^2-Z)+\int d\theta {\tilde \Lambda} X{\tilde X}\, ,
\label{tachikawa-supo}
\eeqa
in which $Z$ is the 2d $(0,1)$ chiral multiplet associated with one of the 10d spacetime coordinates. This superpotential gives rise to the scalar potential
\beqa
V=({\tilde X}^2-X^2-Z)^2+(X{\tilde X})^2.
\eeqa
Its minima are therefore characterized by the conditions
\beqa
X{\tilde X}=0\quad ,\quad {\tilde X}^2-X^2=Z.
\eeqa
According to the first condition, no more than one of the two fields $X,{\tilde X}$ can acquire a non-vanishing vev. Solving the second condition then leads to two distinct regimes:

$\bullet$ For $Z\gg 0$, one needs ${\tilde X}\neq 0$, and consequently $X=0$. Although there are two solutions ${\tilde X}=\pm \sqrt{Z}$, they are interchanged by the $\IZ_2$ action (since $\tilde{X}$ is $\IZ_2$-odd); hence it suffices to retain one of them, and no projection has to be imposed. The field $X$, as well as the combination of ${\tilde X}$ and $Z$ transverse to the vacuum manifold, become massive, together with their fermionic partners. These massive fermions all acquire the same mass, through the fermion couplings $\lambda\psi_{\tilde{X}}\langle \tilde{X}\rangle+\tilde{\lambda}\psi_{X}\langle \tilde{X}\rangle$ (in self-explanatory notation). As a result, this branch carries a single copy of the theory $T$.

$\bullet$ For $Z\ll 0$, one needs instead $X\neq 0$, and consequently ${\tilde X}=0$. The two solutions $X=\pm \sqrt{-Z}$ are now each invariant under the $\IZ_2$ action (as $X$ is $\IZ_2$-even). Naively, each of the two branches would then host a copy of $T/\IZ_2$, but this conclusion misses a subtle point. The relevant fermion couplings are $\lambda\psi_X\langle X\rangle+\tilde{\lambda}\psi_{\tilde{X}}\langle X\rangle$, so that the Majorana fermion built from ${\tilde \Lambda}$ and ${\tilde X}$ has a mass of opposite sign on the $X>0$ and on the $X<0$ branches. Once the fermions are integrated out, this sign flip produces a relative Arf-like term between the two branches, which reproduces exactly the theory $q$ (see \cite{Tachikawa:2026jaj} for a detailed discussion). Therefore, the branch $X=+\sqrt{-Z}$ supports the theory $T/\IZ_2$, while the branch $X=-\sqrt{-Z}$ supports the theory $(T\times q)/\IZ_2$.

\subsection{Worldsheet cobordisms, TMF, and all that}
\label{app:tmf}

The above construction admits a natural interpretation in terms of topological modular forms (TMF). According to the Segal-Stolz-Teichner proposal \cite{Segal89,Segal07,Stolz:2004,Stolz:2011zj}, see also \cite{Gaiotto:2019asa}, 2d $(0,1)$ SQFTs can be organized into classes, where two theories are regarded as equivalent if they can be continuously connected by deformations (including changes of the couplings, and moving up and down the RG flow). The resulting deformation classes of 2d $(0,1)$ SQFTs, graded by their gravitational anomaly $\nu=-2(c_L-c_R)$, are conjectured to be captured by the groups $\mathrm{TMF}_{\nu}$. In this sense, TMF provides a characterization of 2d $(0,1)$ SQFTs that is insensitive to all the details of the theory, except for those which are invariant under arbitrary deformations.

From the perspective of string theory, this structure can be regarded as a worldsheet counterpart of cobordism in spacetime \cite{McNamara:2019rup}. In particular, the trivial TMF class corresponds to 2d SQFTs which can be deformed into a theory where 2d supersymmetry is spontaneously broken. When the deformation is realized in a spacetime-dependent way, namely by letting the couplings depend on one of the target space coordinates (as $Z$ above), the disappearance of the supersymmetric vacuum beyond a certain point in that coordinate signals a boundary of spacetime, an ETW configuration, hence a worldsheet realization of a cobordism to nothing.

In this language, the junction described above encodes a relation among the TMF classes of the three theories 
\beqa
[T]=[T/\IZ_2]+[(T\times q)/\IZ_2]\, .
\label{tmf-relation}
\eeqa
In the particular case of the junction of the three 10d non-tachyonic heterotics, this relation between the TMF classes of these theories reads $[T^{E8\times E_8}]-[T^{Spin(32)/\Z_2}]=[T^{SO(16)\times SO(16)}]$ \cite{Tachikawa:2024ucm,Tachikawa:2026jaj}. Since the two supersymmetric heterotics are in different TMF classes, there is no complete worldsheet cobordism between them, unless the interpolation travels beyond the deformations allowed in TMF (such as non-compactness).

Using other junctions, \cite{Altavista:2026aaauw} extracted that for tachyonic heterotic theories, the TMF class is trivial. The triviality was also directly confirmed by deforming the corresponding theories by adding a superpotential 
\beqa
\Delta S=\int d^2x \, d\theta\,\Lambda' m\, .
\label{supo-trivial-tmf}
\eeqa
with $\Lambda'$ corresponding to a decoupled fermion, invariant under all $\Z_2$ gauge symmetries in the free fermion realization, and $m$ is a constant. This term leads to an extra contribution $m^2$ to the (already positive definite) original scalar potential, which hence breaks supersymmetry spontaneously. A related deformation will be used in section \ref{sec:walls-trivial-tmf} to remove some branch from a junction to turn it into a domain wall configuration, described as a worldsheet cobordism with standard deformations preserving the TMF class.

\bibliographystyle{JHEP}
\bibliography{refs}

\end{document}